\documentclass[aps,prd,onecolumn,11pt,notitlepage,tightenlines,amsmath,amssymb,nofootinbib]{revtex4-2}
\usepackage[T1]{fontenc}
\usepackage{lmodern,graphicx,booktabs,microtype}
\usepackage{placeins}
\usepackage[hidelinks]{hyperref}
\usepackage{needspace}
\hypersetup{pdftitle={Lattice corrections and the determination of critical couplings in two- and three-dimensional φ⁴ theories},pdfauthor={Takuya Okuda}}
\makeatletter
\newcommand{\papercontents}{%
  \begingroup
  \small
  \let\l@subsection\@gobbletwo
  \let\l@subsubsection\@gobbletwo
  \def\l@f@section{\addvspace{.33em}}%
  \tableofcontents
  \endgroup}
\makeatother

\newcommand{\fc}{F_{\mathrm c}}
\newcommand{\noo}[1]{\mathopen{:}#1\mathclose{:}_{\mu}}

\begin{document}
\title{Lattice corrections and the determination of critical couplings\texorpdfstring{\\}{ }in two- and three-dimensional \texorpdfstring{$\phi^4$}{φ⁴} theories}
\author{Takuya Okuda}
\affiliation{Graduate School of Arts and Sciences, University of Tokyo, Komaba, Meguro-ku, Tokyo 153-8902, Japan}
\date{December 31, 2026}
\begin{abstract}
We use Symanzik effective theory and new lattice measurements to resolve discrepancies among earlier estimates of critical couplings in three-dimensional $\phi^4$ theories and to substantially reduce a discrepancy in two dimensions. For the two-component model in three dimensions, the pseudocritical masses we measure on finer lattices lie below the linear extrapolation from coarser lattices. Accounting for this curvature brings the lattice estimate of the critical mass into agreement with the earlier result from resummed perturbation theory. We also compare the pseudocritical masses for two lattice Laplacians at fixed volume. The slope of their difference at zero lattice spacing agrees with our three-loop prediction to within a few percent. For the one-component model, the leading lattice corrections have opposite signs for the two Laplacians used in earlier simulations. Including the calculated corrections and new measurements brings the two extrapolations into agreement. In both models the lattice estimates are consistent with our ten-loop resummations of continuum perturbation theory. In two dimensions, we use the response of the critical coupling to a sextic interaction on a Hamiltonian chain to predict how this interaction changes the leading lattice correction on a square lattice. Including the calculated lattice corrections in a fit to the published Monte Carlo data removes most of the discrepancy with the published tensor-network estimate.
\end{abstract}
\maketitle
\raggedbottom
\papercontents
\clearpage

\section{Introduction}\label{sec:intro}
Near a second-order phase transition, the correlation length diverges as a coupling approaches its critical value. On the lattice, this value depends on the lattice spacing $a$ and on the choice of action. How accurately can we determine the continuum critical coupling from simulations at a few nonzero lattice spacings?

\looseness=-1
We study three $\phi^4$ models for which published estimates disagree. In three dimensions, a lattice estimate of the critical mass in the two-component model~\cite{AM} differs from a resummation of continuum perturbation theory~\cite{PV}. For the one-component model, two lattice calculations disagree~\cite{Sun,DK3}. In the two-dimensional $\phi^4$ model, Monte Carlo simulations~\cite{DK} and tensor networks~\cite{VVA} give different results for the same lattice action. {How sensitive are these comparisons to the form of the continuum extrapolation?} {Table~\ref{tab:scope} summarizes our recommended values of the three critical couplings and their uncertainties.}

\begin{figure}[htbp]
\centering
% The top two panels of the archived figure. The comparison of fits to the mass difference is in Table \ref{tab:pairs}.
\includegraphics[width=.99\linewidth]{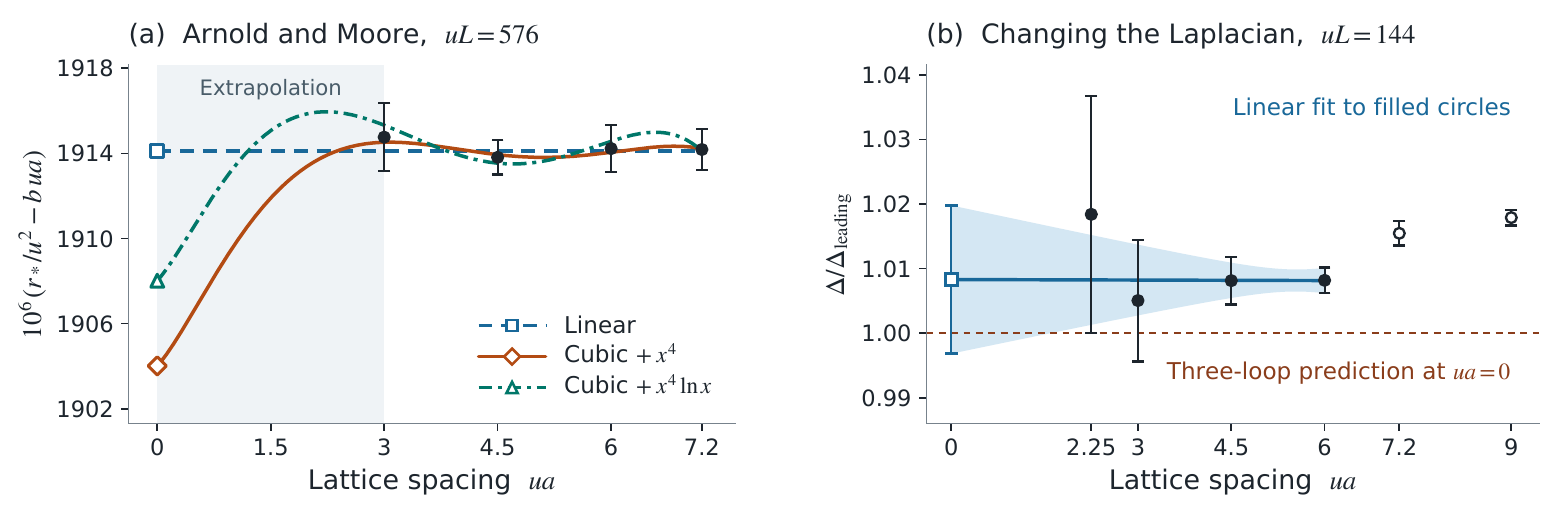}
\caption{(a) The points and curves show $10^6(r_*/u^2-b\,ua)$, where $b$ is the slope of the linear fit to $r_*/u^2$ versus $ua$. Open symbols mark the intercepts. Each curve includes the logarithms through cubic order in $x=ua/6$ and one free fourth-order term. We omit $x^4\ln^2x$ and $x^4\ln^3x$, known only in infinite volume (Appendix~\ref{app:prd-o2-am-refit}). (b) The mass difference $\Delta=(r_{*,19}-r_{*,13})/u^2$ in units of the three-loop prediction $\Delta_{\rm leading}=-8.705\times10^{-5}\,ua$. The band shows the statistical uncertainty of the linear fit to the four filled circles.}
\label{fig:opening}
\end{figure}

Consider the four measurements in Fig.~\ref{fig:opening}(a). Arnold and Moore~\cite{AM} simulated three-dimensional $O(2)$ theory in a periodic cube of side $L$. We write the potential as $r\boldsymbol\phi^2/2+u(\boldsymbol\phi^2)^2/24$ where $\boldsymbol\phi$ has two real components, $r$ has mass dimension two and $u$ is the quartic coupling. At each spacing they tuned $r$ to a fixed Binder ratio $\langle(\boldsymbol M^2)^2\rangle/\langle\boldsymbol M^2\rangle^2$, where $\boldsymbol M$ is the volume average of $\boldsymbol\phi$. This pseudocritical mass $r_*$ depends on $L$ even at $a=0$.

At $uL=576$ the straight line and both curves in Fig.~\ref{fig:opening}(a) pass through all four error bars. At $a=0$ the gap between the straight line and the lower curve is nearly five times the statistical uncertainty of the linear extrapolation. How can we test the leading lattice correction without knowing the continuum value?

We repeat the measurement with 13-site and 19-site Laplacians at the same $a$, $L$ and Binder ratio. Subtracting the two pseudocritical masses cancels their common continuum limit, including the finite-volume shift.

We match the lattice vertices at small momenta to those of the Symanzik effective theory~\cite{Symanzik}. At three loops we obtain the term linear in $a$ in the mass difference. The ratio in Fig.~\ref{fig:opening}(b) should approach one as $a\to0$. A fit to all six spacings gives $1.020(23)$ with the calculated quadratic term and cubic logarithms and two free fourth-order terms (Sec.~\ref{sec:prd-o2-difference}).

\Needspace{3\baselineskip}
To determine the bulk critical mass $r_{\rm c}$, we fit the spacing and volume dependence of the individual masses. Following Arnold and Moore~\cite{AM}, we use the modified minimal subtraction scheme ($\overline{\rm MS}$) at scale $u/3$. They obtained $10^6r_{\rm c}/u^2=1920.1(21)$, compared with $1904(5)$ from the resummation of Pelissetto and Vicari~\cite{PV}. Our 38 measurements in six boxes give $1902(5)$ [Fig.~\ref{fig:vols}(b)]. At fixed volume, a straight line through the coarser lattices passes above the new measurements at finer spacings.

For the three-dimensional one-component model, Sun~\cite{Sun} found $\lambda^2/r_{\rm c}=18.216(57)$ with an improved 13-site Laplacian, where $\lambda=u/6$. D\"urr and Kiel~\cite{DK3} found $18.808(78)$ with the nearest-neighbor 7-site Laplacian. We calculate slopes of opposite sign for $r_*/\lambda^2$ at $a=0$. We also find that the change in $r_*$ on doubling the box depends on the lattice spacing. Taking both effects into account and adding 31 new measurements reduces the difference between the two extrapolations from $0.592$ to $0.012$ [Fig.~\ref{fig:n1}(d)]. Our measurements alone give $\lambda^2/r_{\rm c}=18.46(1)$ under the assumptions in Table~\ref{tab:scope}.

We also determine both critical masses in the continuum. We resum the ten-loop renormalization group functions calculated by Ribeca~\cite{Ribeca} and use the crossover susceptibility of Pelissetto, Rossi, and Vicari~\cite{PRV} and the conversion of Pelissetto and Vicari~\cite{PV}. We find $10^6r_{\rm c}/u^2\simeq1904$ for the two-component model and $\lambda^2/r_{\rm c}\simeq18.455$ for the one-component model. Figure~\ref{fig:resum} shows the dependence on loop order. The agreement with the lattice estimates does not determine the size of the uncalculated terms.

The two-component critical mass enters the critical chemical potential of a dilute Bose gas at second order in the scattering length~\cite{AT,AMT}. In Gould's analysis of thermal transitions~\cite{Gould}, the critical mass of the one-component theory fixes the endpoint of the first-order line.

In the two-dimensional $\phi^4$ model, Monte Carlo simulations by D\"urr and Kiel~\cite{DK} and tensor-network calculations by Vanhecke \textit{et al.}~\cite{VVA} on the same square lattice give $11.1097(22)$ and $11.09698(31)$ for the critical ratio $\lambda/\mu^2$, with $\lambda\phi^4/4$ normal ordered at mass $\mu$. D\"urr and Kiel suggested that the discrepancy might come from the continuum extrapolation. We discretize space alone and follow the excitation energy of a particle in the symmetric phase and of a kink in the broken phase. Both vanish at the transition. Extrapolating their common zero gives $\lambda/\mu^2=11.099\,70(5)$.

On the square lattice, the dispersion relation induces a sextic interaction in the effective theory. We measure the response of the critical ratio to this interaction on the chain and use it to predict the slope that remains after matching the mass and quartic coupling. Imposing this slope in a fit to the Monte Carlo data of Ref.~\cite{DK} gives $11.0991(13)$, close to the chain result. The plots in Ref.~\cite{VVA} allow a less direct comparison. We cannot reproduce the full analysis from the plots alone.

We test the prediction by varying the sextic coupling on the square lattice. Comparing critical ratios at the same spacing isolates the change in slope even when the slope at zero sextic coupling is poorly determined (Fig.~\ref{fig:source}).

\begin{table}[htbp]
\centering
\caption{Notation for the three extrapolations. A star denotes tuning at nonzero spacing or in a finite box. In three dimensions $\lambda=u/6$ and $R=r/\lambda^2$. We write $R_{\rm c}(x)$ for the bulk critical mass at spacing $x$ and $R_{\rm c}$ for its continuum limit. In two dimensions $R_6$ denotes the response of $\fc$ to a sextic interaction.}
\label{tab:notation}
\begin{tabular}{@{}llll@{}}
\toprule
Theory & Spacing & Tuned quantity & Reported limit\\
\midrule
Three-dimensional two-component $\phi^4$ & $x=\lambda a$ & $R_*=r_*/\lambda^2$ & $R_{\rm c}/36=r_{\rm c}/u^2$\\
Three-dimensional one-component $\phi^4$ & $x=\lambda a$ & $R_*=r_*/\lambda^2$ & $f_{\rm c}=1/R_{\rm c}$\\
Two-dimensional one-component $\phi^4$ & $s=\mu a$ & $f_*=\lambda/\mu^2$ & $\fc$\\
\bottomrule
\end{tabular}
\end{table}
Sections~\ref{sec:prd-response} and~\ref{sec:prd-3d-actions} introduce the method and lattice actions. Sections~\ref{sec:prd-o2}--\ref{sec:resum} treat the three-dimensional models and Sec.~\ref{sec:prd-2d} the two-dimensional model.

\section{Lattice shifts of critical and pseudocritical couplings}\label{sec:prd-response}
\subsection{Response to a perturbation of the continuum action}
Let $q$ be the coupling we vary to locate a phase transition. We ask how its critical value depends on the lattice spacing $a$. In $d$ spacetime dimensions the long-distance behavior of the bulk lattice theory is described by the Symanzik effective action with continuum limit $S_{\rm cont}(q)$~\cite{Symanzik}
\begin{equation}
 S_{\rm eff}(q,a)=S_{\rm cont}(q)
   +\sum_i h_i(q,a)\!\int d^d x\,\mathcal O_i(x)+\cdots .
 \label{eq:prd-symanzik}
\end{equation}
We assume that the bulk lattice theory is invariant under translations by whole unit cells. The coefficients $h_i$ are then independent of position, so the effective action is invariant under continuous translations at each order in $a$. The local operators $\mathcal O_i$ are constrained by the remaining lattice symmetries, which need not include continuous rotations. We renormalize these operators in a common continuum scheme to compare their coefficients across lattice actions. Each $h_i$ vanishes as $a\to0$ and may contain logarithms of the spacing~\cite{BNW,HMS}. When only space is discrete, the effective Hamiltonian has the same expansion~\cite{SteffensUrbach}.

To separate the effect of an operator from the size of its coefficient, we first regard the $h_i$ as independent sources. Let $q_\star(\boldsymbol h)$ be the coupling at which a tuning condition $\mathcal F(q,\boldsymbol h)=0$ is satisfied. In the bulk, if only one relevant scaling field remains to be tuned, we may take $\mathcal F$ to be that field. Its zero defines the critical surface. In a finite box the same construction defines a pseudocritical coupling. For example, to tune the moment ratio $C$ of the magnetization (the Binder ratio) to a prescribed value $C_\star$ in a box of side $L$, we set $\mathcal F=C(q,\boldsymbol h;L)-C_\star$ and hold $L$ fixed~\cite{Toldin}.

In either case the unperturbed continuum value is $q_0=q_\star(\boldsymbol 0)$. We assume that $\mathcal F$ is smooth near $(q_0,\boldsymbol 0)$ and that $\partial_q\mathcal F\ne0$ there. Any two such functions with the same zero surface give the same $q_\star(\boldsymbol h)$ and hence the same response to the sources.

At first order the effects of changing $q$ and adding the perturbations must cancel, so $\delta q\,\partial_q\mathcal F+h_i\,\partial_{h_i}\mathcal F=0$. We evaluate the derivatives at the unperturbed tuning point $(q_0,\boldsymbol 0)$ and sum over the repeated operator index $i$. Solving for the shift gives
\begin{equation}
 R_i=\left.\frac{\partial q_\star}{\partial h_i}\right|_{\boldsymbol h=0}
 =-\frac{\partial_{h_i}\mathcal F}{\partial_q\mathcal F},\qquad
 q_\star(\boldsymbol h)-q_0=R_i h_i+O(|\boldsymbol h|^2).
 \label{eq:prd-linear-response}
\end{equation}

The two factors in Eq.~\eqref{eq:prd-linear-response} come from different length scales. We determine the $h_i$ by matching one-particle-irreducible vertices of the lattice theory and its Symanzik effective theory at small external momenta. The response $R_i$ measures how far we must retune $q$ per unit change in $h_i$. We can measure $R_i$ with one discretization and use it with another if we impose the same tuning condition and use the same operator normalization and subtraction prescription, including the finite parts.

The difference between two pseudocritical masses at fixed $a$ and $L$ cancels any common shift from matching. Likewise, comparing changes of slope under a source can miss a common shift from the zero-source data or the extrapolation in volume. We therefore compare the absolute values as well as the differences.

Husung, Marquard, and Sommer~\cite{HMS} expressed the leading lattice correction to an energy level as a sum of products of matching coefficients and continuum matrix elements. Each matrix element describes the response of the energy level to the corresponding perturbation, just as $R_i$ describes the response of the critical coupling.

For a bulk transition the $R_i$ specify the tangent plane to the critical surface. Earlier studies of Ising models obtained such slopes by perturbation theory~\cite{HermanDorfman}, exact methods~\cite{Burkhardt,Murthy}, and Monte Carlo renormalization~\cite{WuCar}. The last method also gives the curvature. Those studies varied the couplings of a single lattice model. Here a common continuum definition of the perturbation lets us use the slope across different discretizations.
{In the Schwinger model, the finite part of the density response measured with staggered fermions was used to predict the leading lattice correction to the subtracted critical mass with Wilson fermions~\cite{OkudaStaggeredWilson}.}

For couplings $q_j$ tuned by conditions $\mathcal F_\alpha=0$, we obtain $\sum_j(\partial_{q_j}\mathcal F_\alpha)\,\delta q_j=-\sum_i(\partial_{h_i}\mathcal F_\alpha)\,\delta h_i$. An invertible Jacobian fixes the shifts of all the $q_j$.

We denote the second derivatives by $R^{(2)}_{ij}=\left.\partial_{h_i}\partial_{h_j}q_\star\right|_{\boldsymbol h=0}$. Expanding the critical coupling gives
\begin{equation}
 q_\star(\boldsymbol h)-q_0=R_i h_i+\tfrac12 R^{(2)}_{ij}h_i h_j+O(|\boldsymbol h|^3).
 \label{eq:prd-quadratic-response}
\end{equation}
To expand in the lattice spacing, we must account for the dependence of the matched coefficients on $q$. The lattice value $q_{\rm lat}$ solves the implicit equation $q_{\rm lat}=q_\star(\boldsymbol h(q_{\rm lat},a))$. For example, let $\epsilon=(a/\ell_0)^p$, where $p>0$ is the leading power and $\ell_0$ is a fixed physical length, and suppose $h_i(q,a)=\epsilon v_i(q)+\epsilon^2 w_i(q)+\cdots$. The coefficients at each order may contain logarithms of $\epsilon$. Substituting $q_{\rm lat}=q_0+d_1\epsilon+d_2\epsilon^2+\cdots$ into Eq.~\eqref{eq:prd-quadratic-response} gives
\begin{equation}
 d_1=R_i v_i,\qquad
 d_2=R_i w_i+\tfrac12 R^{(2)}_{ij}v_i v_j+d_1 R_i v_i'.
 \label{eq:prd-spacing-response}
\end{equation}
All functions on the right are evaluated at $q_0$. The three terms in $d_2$ arise from the next order in matching, the curvature of the critical surface, and the change in the leading coefficient as we retune $q$. In the last term $v_i'$ denotes differentiation with respect to $q$ at fixed $a$.

Coincident insertions can generate local contact terms, as can the use of the equations of motion to reduce composite operators. We subtract these terms consistently in the matching calculation and in the definition of the continuum responses. The two-dimensional $\phi^4$ example following Eq.~\eqref{eq:prd-scalar-dispersion} shows how a contact term cancels the change in the Wick subtraction.

Rotational symmetry simplifies the linear response. For a scalar tuning observable in the bulk, only the rotationally invariant part of the perturbation contributes at first order. At second order two nonscalar insertions can combine into a scalar. The periodic cube used for the Binder ratios in Secs.~\ref{sec:prd-o2} and~\ref{sec:prd-n1} preserves only cubic rotations. A spin-four perturbation invariant under this smaller group can already contribute at first order.

\subsection{Fixed-volume comparisons and volume extrapolation}
Consider two lattice actions matched to the same continuum theory. If we use the same physical box, boundary conditions, and tuning condition, both pseudocritical couplings approach $q_0(L)$ as $a\to0$. This gives two ways to compare the actions. At a common spacing $a$ and box size $L$, subtracting the tuned couplings cancels $q_0(L)$ and any lattice corrections common to both actions. If the spacings differ, we can extrapolate each action independently to $a=0$ at fixed $L$ and compare the two intercepts.

The two improved actions in the three-dimensional $O(2)$ theory illustrate the first comparison. To leading order the lattice perturbation shifts the renormalized mass parameter $r$ of Sec.~\ref{sec:prd-3d-actions} by $\Delta r$. The Binder ratio then satisfies $C(r,\Delta r;L)=C(r+\Delta r,0;L)$. Its derivatives with respect to $r$ and $\Delta r$ are therefore equal. Taking $q=r$, $h=\Delta r$, and $\mathcal F=C-C_\star$ in Eq.~\eqref{eq:prd-linear-response} at fixed $L$, we obtain
\begin{equation}
 R_{\Delta r}=-\frac{\partial_{\Delta r}C}{\partial_r C}=-1,
 \qquad \delta r_*=-\Delta r.
\end{equation}
Thus the leading difference of the two pseudocritical masses is the negative of the difference of the two additive corrections $\Delta r$. We calculate these corrections for the $O(2)$ theory in Appendix~\ref{app:prd-coeff}. In two dimensions we will instead need to determine the response to a sextic perturbation.

The continuum limit at fixed $L$ still leaves a finite-volume shift. To find how $q_0(L)$ approaches the bulk critical coupling $q_{\rm c}$, consider a dimensionless continuum observable $Y(q,L)$ at fixed box shape and boundary conditions. Near its critical limiting value $Y_\infty$, we expand in the small variables $(q-q_{\rm c})\ell^{1/\nu}$ and $\ell^{-\omega}$, where $\ell=L/\ell_0$. To first order we have~\cite{CampostriniXY}
\begin{equation}
 Y(q,L)=Y_\infty+a_t(q-q_{\rm c})\ell^{1/\nu}
          +a_\omega\ell^{-\omega}+\cdots,\qquad \ell=L/\ell_0 .
 \label{eq:prd-volume-scaling}
\end{equation}
Here $a_t$ and $a_\omega$ are amplitudes, $\nu$ is the correlation-length exponent and $\omega$ is the leading correction exponent for this observable and geometry. For $a_t\ne0$ and a target $Y_\star$ close to $Y_\infty$, we solve $Y(q_0(L),L)=Y_\star$ for $q_0(L)$ to this order and obtain
\begin{equation}
 q_0(L)-q_{\rm c}=\frac{Y_\star-Y_\infty}{a_t}\ell^{-1/\nu}
 -\frac{a_\omega}{a_t}\ell^{-1/\nu-\omega}+\cdots .
\label{eq:finite-volume-shift}\end{equation}
For $Y_\star=Y_\infty$ the leading shift is of order $\ell^{-1/\nu-\omega}$~\cite{HasenbuschFixedFSS}. At nonzero $a$ the amplitudes can also depend on the lattice spacing.

\subsection{Averaging over fit forms and ranges}\label{sec:prd-fit-average}
We fit several functions over several ranges of lattice spacings. Unless stated otherwise, we retain fits with positive residual degrees of freedom ($\mathrm{dof}$) and $\chi^2/{\rm dof}\leq2$. For Monte Carlo data with Gaussian fluctuations we use the Akaike information criterion (AIC) with the prescription of Jay and Neil~\cite{JayNeil} for fits to different subsets of the data~\cite{Subset}. A fit with $k$ free parameters that omits $N_{\rm cut}$ measurements receives a weight proportional to $\exp[-(\chi^2+2k+2N_{\rm cut})/2]$. The last term counts one parameter per omitted measurement, as if we had fitted each omitted value exactly.

Let $f_j$ and $\sigma_j$ denote the estimate and its uncertainty from fit $j$. With weights $w_j$ normalized to sum to one, we report
\begin{equation}
 \bar f=\sum_j w_j f_j,\qquad
 \sigma^2=\sum_j w_j\sigma_j^2+\sum_j w_j(f_j-\bar f)^2 .
\end{equation}
The first term averages the individual fit variances. The second measures the spread of the intercepts. Both terms use the observed weights and omit their sampling fluctuations.

For tensor networks we estimate uncertainties from convergence tests. We use the same formula to summarize the fits. To compute $\chi^2$, we divide each residual by its assigned uncertainty and sum the squares of the resulting ratios. Here the cut is a numerical selection rule, the weights describe a choice of averaging procedure, and the quoted uncertainty combines the propagated uncertainties of the numerical data with the spread among fits. We assume no sampling distribution for the numerical deviations and assign no posterior probabilities to the fit forms.

We call $\sigma$ the conditional fit width. It depends on the data, matching coefficients and fit forms. A truncation error common to the fits can leave their spread small. For Table~\ref{tab:scope} we compare $\sigma$ with the root mean square (RMS) error in recovering a known input from each set of simulated data. For the three-dimensional two-component model we also compute the RMS displacement from our estimate on resampling the Monte Carlo chains. We use the largest of these widths under the assumptions in the table. We repeat the selection and weighting for each sample and compute the RMS over samples with at least one accepted fit. We chose the tests after examining the data. We also report the range spanned by $\bar f\pm\sigma$ over wider variations, rounded outwards. We assign no coverage probability to either the recommended uncertainty or this range.

\section{Lattice actions and pseudocritical masses in three-dimensional \texorpdfstring{$N$}{N}-component \texorpdfstring{$\phi^4$}{φ⁴} theory}\label{sec:prd-3d-actions}
Let $\boldsymbol\phi$ be a real $N$-component field in a periodic cube of side $L$. Its continuum action is
\begin{equation}
 S=\int_{[0,L]^3}d^3y\left[\frac12(\nabla\boldsymbol\phi)^2+
 \frac r2\boldsymbol\phi^2+\frac{u}{4!}(\boldsymbol\phi^2)^2\right],
 \qquad \lambda=u/6,\quad \bar\mu=u/3=2\lambda .
 \label{eq:prd-action}
\end{equation}
We use dimensional regularization in $d=3-\epsilon$ dimensions with quartic coupling $\mu^\epsilon u$. Denoting the Euler--Mascheroni constant by $\gamma_{\rm E}$, we obtain in the $\overline{\rm MS}$ scheme~\cite{AM,Kastening3D}
\begin{equation*}
 r_{\rm bare}=r
 +\frac{(N+2)u^2}{36(4\pi)^2\epsilon},
 \qquad
 r\equiv r_{\overline{\rm MS}}(\bar\mu),\qquad
 \mu=\frac{e^{\gamma_{\rm E}/2}}{\sqrt{4\pi}}\,\bar\mu .
\end{equation*}
The pole comes from the two-loop sunset diagram. Following Arnold and Moore~\cite{AM}, we set $\bar\mu=u/3$.

Since $u$ has dimensions of inverse length, $x=\lambda a$ and $R=r/\lambda^2=36r/u^2$ are dimensionless. We denote the pseudocritical mass by $R_*(x,L)$, the bulk critical mass by $R_{\rm c}(x)$ and its continuum limit by $R_{\rm c}$. We quote $f_{\rm c}=1/R_{\rm c}$ for $N=1$ and $r_{\rm c}/u^2=R_{\rm c}/36$ for $N=2$.

At each $a$ and $L$, we tune $r$ to $r_*$ by fixing the Binder ratio~\cite{Binder} of the spatial average $\boldsymbol M$,
\begin{equation}
 \boldsymbol M=\begin{cases}
  L^{-3}\int_{[0,L]^3}d^3y\,\boldsymbol\phi(y) & \text{(continuum)},\\
  (a/L)^3\sum_y\boldsymbol\phi_y & \text{(lattice)},
 \end{cases}
 \qquad
 C=\frac{\langle(\boldsymbol M^2)^2\rangle}{\langle\boldsymbol M^2\rangle^2}
  =\begin{cases}1.243 & (N=2),\\1.60356 & (N=1).\end{cases}
 \label{eq:prd-binder}
\end{equation}
For $N=2$ we follow Arnold and Moore~\cite{AM} (see Appendix~\ref{app:prd-o2-binder} for their earlier choice). For $N=1$ we follow D\"urr and Kiel~\cite{DK3} and use the central value of the critical Binder cumulant $1-C/3=0.46548(5)$ measured by Ferrenberg \textit{et al.}~\cite{FerrenbergIsing}.

Any multiplicative normalization of the field cancels in $C$. In the symmetric phase, many nearly independent regions contribute to $\boldsymbol M$ when the correlation length is much shorter than $L$. Its distribution approaches an $N$-component Gaussian, giving $C=1+2/N$. Deep in the ordered phase the magnitude of $\boldsymbol M$ stays nearly constant, giving $C\simeq1$.

At criticality the limiting value $C_\infty$ depends on the universality class, the shape of the box, and the boundary conditions. The targets in Eq.~\eqref{eq:prd-binder} are close to the values for periodic cubes in the $XY$ ($N=2$)~\cite{CampostriniXY} and Ising ($N=1$)~\cite{FerrenbergIsing} universality classes. Since $C_\star$ is close to $C_\infty$, the coefficient of $L^{-1/\nu}$ in Eq.~\eqref{eq:finite-volume-shift} is small. Even a small mismatch matters at large $L$, where this term decays more slowly than the next one.

To discretize the continuum action in Eq.~\eqref{eq:prd-action}, we consider three lattice Laplacians. Coupling a site to its nearest neighbors along each axis gives a seven-site stencil, counting the central site. Extending the range to two or three spacings gives the 13- and 19-site stencils. Let $p_j$ be the momentum along axis $j$ and $\hat p_j^2=4\sin^2(p_j a/2)$. The corresponding contributions to the dimensionless kinetic operators are
\begin{equation}
 \hat p_j^2,\qquad \hat p_j^2+\frac{\hat p_j^4}{12},\qquad
 \hat p_j^2+\frac{\hat p_j^4}{12}+\frac{\hat p_j^6}{90}.
 \label{eq:prd-kinetic}
\end{equation}
The small-momentum expansion $\hat p_j^2=q_j^2-q_j^4/12+q_j^6/360+O(q_j^8)$, with $q_j=ap_j$, shows that $\hat p_j^4/12$ cancels the $q_j^4$ term in both extended stencils and $\hat p_j^6/90$ cancels the remaining $-q_j^6/90$ term in the 19-site stencil. Interactions still generate an additive shift in the mass parameter.

We implement the improvement prescription of Arnold and Moore~\cite{AM} with the constants for each stencil. In lattice units we denote the field and mass renormalization factors by $Z_\phi$ and $Z_r$, the additive correction to $ra^2$ by $\delta r$, and the bare quartic coupling before field rescaling by $u_0$.

\Needspace{9\baselineskip}
We obtain the Fourier symbol of $K$ by summing the chosen expression in Eq.~\eqref{eq:prd-kinetic} over $j$. With the canonically normalized field $\boldsymbol{\varphi}_y=\sqrt{Z_\phi}\,\boldsymbol\phi_y$, the lattice action reads
\begin{equation}
 \begin{gathered}
 S_{\rm lat}=\sum_y\left[
 \frac12\boldsymbol{\varphi}_y\cdot(K\boldsymbol{\varphi})_y
 +\frac{r_0}{2}\boldsymbol{\varphi}_y^2
 +\frac{g}{4}(\boldsymbol{\varphi}_y^2)^2
 \right],\\[3pt]
 r_0=\frac{Z_r}{Z_\phi}(ra^2+\delta r),\qquad
 g=\frac{u_0}{6Z_\phi^2}.
 \end{gathered}
 \label{eq:prd-lattice-action}
\end{equation}
For the 7-site action we use the one-loop multiplicative factors and the two-loop additive mass subtraction. Appendix~\ref{app:prd-coeff} gives the leading matching coefficients.

\section{Critical mass in three-dimensional \texorpdfstring{$O(2)$}{O(2)} theory}\label{sec:prd-o2}
We tune the 13- and 19-site actions to the same Binder ratio $C=1.243$. We first compare the pseudocritical masses in the smaller box of Fig.~\ref{fig:opening}(b), where we have the largest range of lattice spacings. For the bulk extrapolation we use six volumes, four of which have data for both actions.

\subsection{Pseudocritical mass difference between improved actions}\label{sec:prd-o2-difference}
Arnold and Moore~\cite{AM} pointed out that removing the $O(a)$ shift in the critical mass requires the three-loop additive mass counterterm. The three-loop counterterm they evaluated in their Appendix~B corrects the composite operator $\boldsymbol\phi^2$. In the pure $O(8)$ scalar limit of electrostatic QCD, Moore and Schlusser~\cite{MooreSchlusser} determined the linear correction to the pseudocritical mass numerically by varying $a$ at fixed physical volume and Binder ratio. Here we calculate the three-loop correction for each of two $O(2)$ actions and test their difference against simulations.

At fixed $uL$ we write the pseudocritical mass for stencil $\sigma$ as $R_{*,\sigma}(x,L)=R_0(uL)+M_\sigma x+\cdots$. For a given Binder target, $R_0(uL)=\lim_{a\to0}r_*(a,L)/\lambda^2$ is common to both actions. Its infinite-volume limit is $R_{\rm c}$. The linear coefficient $M_\sigma$ comes from short distances and depends on the stencil. To extract the short-distance contribution, we use the same infrared regulator in the lattice and continuum loop integrals (Appendix~\ref{app:prd-coeff}). Equation~\eqref{eq:prd-leading} and Table~\ref{tab:coeff} give the subtracted loop integrals that determine $M_\sigma$. Since $r_*/u^2=R_*/36$ and $x=ua/6$, we divide $M_{19}-M_{13}$ by $36\times6=216$ to obtain the coefficient of $ua$ in $\Delta$. We predict
\begin{equation}
 \Delta(a,L)=\frac{r_{*,19}-r_{*,13}}{u^2},
 \qquad \lim_{a\to0}\frac{\Delta}{ua}
 =\frac{M_{19}-M_{13}}{216}=-8.705\times10^{-5}.
 \label{eq:prd-pred}
\end{equation}

We compare the two Laplacians at six spacings in a box of side $uL=144$. We obtained the three-loop prediction in Eq.~\eqref{eq:prd-pred} without using Monte Carlo data. The analysis archive~\cite{AnalysisArchive} gives the individual pseudocritical masses and their differences.

For both actions we combined local Gaussian proposals accepted according to the quartic interaction, over-relaxation sweeps and a fixed number of Wolff single-cluster reflections~\cite{Wolff}. We determined the value of $r$ at which $C=1.243$ by reweighting with $\sum_y\boldsymbol\phi_y^2$~\cite{AM,FSReweight} and estimated its uncertainty by repeating the analysis with one block of Monte Carlo samples omitted at a time (blocked jackknife).

\begin{table}[htbp]
\centering
\caption{Pseudocritical mass differences at $uL=144$ and extrapolations of $\Delta/\Delta_{\rm leading}$ to $a=0$, with $\Delta_{\rm leading}=-(0.0188023/216)\,ua$. The dashed line marks the three-loop prediction. The linear fit uses the four finest spacings. The other fits use all six. The powers of $x=ua/6$ refer to $\Delta$ before division. The last fit varies the coefficient $d_{19}-d_{13}$ of $x^3\ln x$ in $36\Delta$ [Eq.~\eqref{eq:prd-expand}]. The bars show statistical uncertainties. All fits share the four finest points.}
\label{tab:pairs}
\begin{minipage}[c]{.407\linewidth}
\centering\small
\setlength{\tabcolsep}{4pt}
\begin{tabular}{@{}rrr@{}}
\toprule
$ua$ & $10^6\Delta$ & $\Delta/\Delta_{\rm leading}$\\
\midrule
2.25 & $-199.46\pm3.59$ & 1.0184\\
3.00 & $-262.46\pm2.46$ & 1.0050\\
4.50 & $-394.90\pm1.44$ & 1.0081\\
6.00 & $-526.56\pm1.04$ & 1.0082\\
7.20 & $-636.43\pm1.17$ & 1.0155\\
9.00 & $-797.45\pm0.96$ & 1.0179\\
\bottomrule
\end{tabular}
\end{minipage}\hfill
\begin{minipage}[c]{.568\linewidth}
\includegraphics[width=\linewidth]{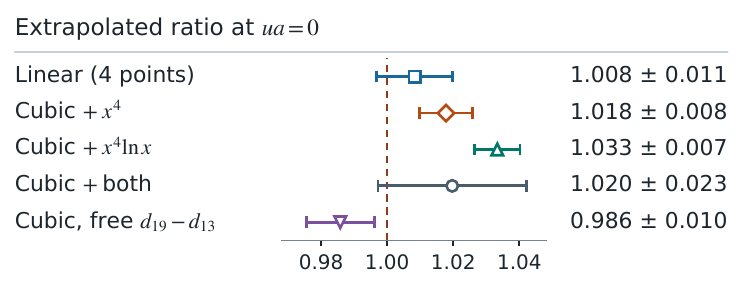}
\end{minipage}
\end{table}

We fit all six differences in Table~\ref{tab:pairs}, fixing the quadratic term and the cubic logarithms in Eq.~\eqref{eq:prd-expand}. With free coefficients of $x$, $x^3$, $x^4$ and $x^4\ln x$, the limiting ratio in Fig.~\ref{fig:opening}(b) is $1.020(23)$. Fixing the ratio to unity gives $\chi^2=1.99$ for three degrees of freedom. Omitting the finite three-loop integrals $h_*$ and $j_*$ in Eq.~\eqref{eq:prd-leading} would give a coefficient of $-11.29\times10^{-5}$ for $ua$ in $\Delta$. Fixing only the leading coefficient to this alternative value and retaining the same higher-order corrections raises $\chi^2$ to about $153$ for the same three degrees of freedom.

Keeping only $x^4$ or only $x^4\ln x$ at fourth order gives $1.018(8)$ or $1.033(7)$, respectively. In the latter fit, fixing the ratio to unity gives $\chi^2=24.76$ for four degrees of freedom. If we omit both fourth-order terms and fit the coefficient of $x^3\ln x$, we find $0.986(10)$. The spread among these extrapolations exceeds the statistical widths of the more restrictive fits.

For comparison, fitting $\Delta/(ua)$ to a straight line at $ua=2.25,3,4.5,6$ gives an intercept of $-8.78(10)\times10^{-5}$, or a ratio of $1.008(11)$. A quadratic fit to all six points gives $-8.72(15)\times10^{-5}$. In the linear fit the predicted intercept gives $\chi^2=0.94$ for three degrees of freedom, whereas the conversion term alone gives $-11.77\times10^{-5}$ and $\chi^2=898$.

{The quartic terms in these comparisons illustrate the dependence on the extrapolation. The double and triple logarithms calculated below apply in infinite volume. Including them at $uL=144$ as a test, with both remaining quartic coefficients free and the bulk value in Eq.~\eqref{eq:prd-rc}, gives $1.025(23)$, or $0.998(37)$ without the coarsest point. The fixed-volume test constrains the difference of the slopes and leaves their individual values undetermined.}

At $ua=9$ the $1.8\%$ departure from unity in Table~\ref{tab:pairs} amounts to about 15 standard uncertainties. The fitted slope of $(R_{*,19}-R_{*,13})/x$ against $x$ for the finest four points is $0.000\,003\pm0.000\,231$, far from the difference $A_{19}-A_{13}=-0.00439$ of the quadratic coefficients in Eq.~\eqref{eq:prd-expand}. At $ua=2.25$ the quadratic term and the cubic logarithms contribute $+8.75\%$ and $-6.66\%$ of the linear difference, respectively. Their partial cancellation hides the size of the individual corrections. At $ua=7.2$ and $9$ the two contributions have the same sign, so other terms must compensate them. The higher-order coefficients were calculated after the measurements. The linear and quadratic fits above use only the leading power predicted for $\Delta$.

\begin{figure}[htbp]
\centering
\includegraphics[width=\linewidth]{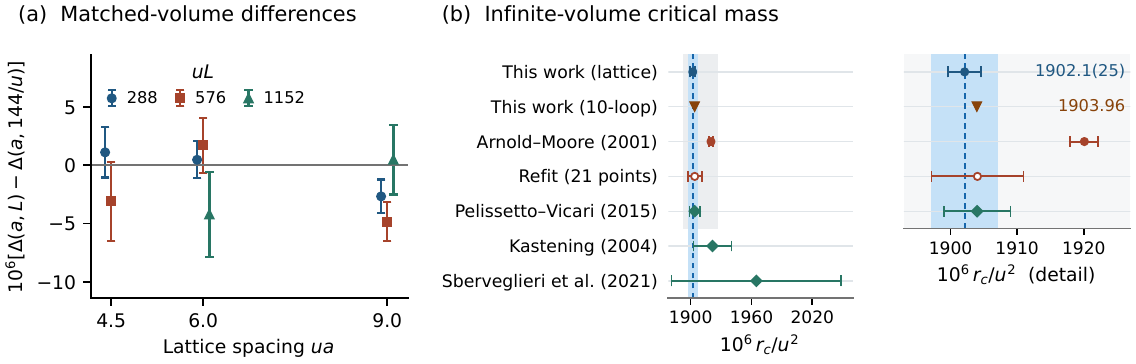}
\caption{Two-component model. (a) Change in the mass difference $\Delta$ on increasing the box size from $144/u$ to $L$ at fixed spacing. Symbols are offset for clarity. (b) Bulk critical mass. The top row shows our fit to 38 measurements in six boxes. The open circle shows our refit of 21 measurements of Arnold and Moore~\cite{AM}, omitting one point with an uncertain Binder target (Appendix~\ref{app:prd-o2-am-refit}). Both bars give conditional fit widths. The blue band shows our recommendation $10^6r_{\rm c}/u^2=1902(5)$ (Table~\ref{tab:scope}). The triangle shows our ten-loop estimate (Sec.~\ref{sec:resum}). Diamonds show earlier continuum estimates~\cite{PV,Kastening3D,SSS3D}. The right panel enlarges the gray region.}
\label{fig:vols}
\end{figure}

We also tested the volume dependence in boxes with sides two, four, and eight times as long. Figure~\ref{fig:vols}(a) shows how $\Delta$ changes relative to the smallest box at each spacing. The eight additional differences are consistent with no volume dependence ($\chi^2=9.9$ for eight degrees of freedom), even though the continuum pseudocritical mass $r_*/u^2$ changes by about $121\times10^{-6}$ over the same volumes.

Fitting $36\Delta/x$ to a quadratic in $x$ common to all four volumes gives $-8.81(13)\times10^{-5}$ for the coefficient of $ua$ in $\Delta$. In the same fit to $36\Delta/x$, allowing separate intercepts at $uL=144,288,576,1152$ gives $-0.01896(29)$, $-0.01898(29)$, $-0.01903(29)$ and $-0.01896(30)$, respectively. The common coefficients of $x$ and $x^2$ correlate these estimates strongly. Allowing the four intercepts lowers $\chi^2$ from $17.3$ to $13.3$ for three extra parameters. For the nine pairs with $ua\leq6$ we also fit $36\Delta$ with common coefficients of $x$, $x^2$, $x^3$ and $x^3\ln x$, fixing only the coefficient of $x^3\ln^2 x$. This gives $M_{19}-M_{13}=-0.0233(73)$, or $-1.08(34)\times10^{-4}$ in the same normalization [Eq.~\eqref{eq:prd-pred}], with a much larger relative uncertainty. The band in Fig.~\ref{fig:opening}(b) does not include this fit dependence.

\subsection{Infinite-volume critical mass}\label{sec:prd-o2-bulk}
The curvature of the individual masses is visible at fixed volume without any input from matching. At $uL=144$ a straight line fits the four 13-site measurements at $4.5\leq ua\leq9$ with $\chi^2=0.73$ for two degrees of freedom. At $ua=3$, $2.25$ and $1.5$ it lies above the measured $10^6r_*/u^2$ by $5.5\pm2.0$, $9.8\pm2.2$ and $13.5\pm1.9$, respectively. The growing discrepancy shows why an extrapolation from the coarse lattices can overestimate the critical mass.

For both improved actions, matching the relevant parameters and the field through two loops leaves additive shifts in the pseudocritical mass at orders $x$ and $x^2$, with no $x^2\ln x$ term. Sextic and derivative interactions first contribute at order $x^3$. Through this order we obtain
\begin{equation}
 R_{*,\sigma}=R_0(uL)+M_\sigma x+A_\sigma x^2+
 x^3\bigl[c_\sigma+d_\sigma\ln x+e_\sigma\ln^2 x\bigr]+\cdots .
 \label{eq:prd-expand}
\end{equation}
Matching gives $A_\sigma>0$ for both actions [Eqs.~\eqref{eq:prd-quadratic-polynomial} and~\eqref{eq:prd-quadratic-conversion}]. The quadratic and cubic terms partly cancel over the measured range. The comparison at fixed volume tests $M_{19}-M_{13}$, but cannot establish the individual quadratic and logarithmic coefficients. We use the calculated values of $A_\sigma$ and $e_\sigma$ throughout the main fits and vary the treatment of $d_\sigma$ [Eqs.~\eqref{eq:prd-double-log} and~\eqref{eq:prd-single-log}].

Our sample comprises 38 pseudocritical masses in six boxes. After observing slow relaxation in the largest box, we discarded early measurements for $L/a\geq128$ and omitted chains with too few remaining measurements (Appendix~\ref{app:prd-o2-fit-details}).

{We supplement Eq.~\eqref{eq:prd-expand} with the fourth-order terms in the infinite-volume critical mass. Writing $R_{\rm c}=36r_{\rm c}/u^2$ and $L_x=\ln x$, we add}
{
\begin{equation}
 x^4\bigl[r_{40,\sigma}+r_{41,\sigma}L_x+
 r_{42,\sigma}(R_{\rm c})L_x^2+r_{43,\sigma}L_x^3\bigr].
 \label{eq:o2-bulk-fourth}
\end{equation}
}
{Matching fixes $r_{42,\sigma}$ and $r_{43,\sigma}$ (Appendix~\ref{app:prd-coeff}). Only $r_{42,13}$ depends on $R_{\rm c}$, and this dependence is linear. We fit the constant and single logarithm at fourth order separately for each action. In the main fits we neglect the volume dependence of the fourth-order terms.}

{
We determine the volume dependence of the single logarithm together with the continuum extrapolation. Write $v_L=uL/144$, $R_0=R_{\rm c}+\delta R$ and $R_0^\prime=dR_0/d\ln v_L$. We collect the terms proportional to $\delta R$ and $R_0^\prime$ in Eq.~\eqref{eq:prd-single-log} and denote their coefficients by $\eta_{R,\sigma}$ and $\eta_{L,\sigma}$, respectively. This gives
\begin{equation}
 d_\sigma(uL)=d_\sigma(\infty)+\eta_{R,\sigma}\delta R
                 +\eta_{L,\sigma}R_0^\prime .
 \label{eq:volume-log-rev}
\end{equation}
For a term $b_p v_L^{-p}$ in $\delta R$, the corresponding contribution through cubic order to $R_{*,\sigma}$ is
\begin{equation}
 v_L^{-p}\left\{b_p[1+(\eta_{R,\sigma}-p\eta_{L,\sigma})x^3\ln x]
                 +c_{\sigma p}x^3\right\}.
 \label{eq:volume-analytic-rev}
\end{equation}
The continuum amplitudes $b_p$ are common to both actions. The nonlogarithmic coefficients $c_{\sigma p}$ can differ. We allow both $p=2.278$ and $1.4888$ in the nonlogarithmic term for each action in all three descriptions of $R_0$ (Appendix~\ref{app:prd-o2-fit-details}). The fourth-order logarithms multiply only bulk quantities.

We fix $M_\sigma$ and fit $c_\sigma$. In half the fits we fix $d_\sigma(\infty)$ by matching. In the others we fit it to allow for higher powers. Both choices retain the volume dependence in Eq.~\eqref{eq:volume-log-rev}. For each we use three spacing cuts and three descriptions of $R_0$. All 18 fits pass the cut of Sec.~\ref{sec:prd-fit-average}. Averaging them and using the uncertainty from resampling the Monte Carlo chains, we obtain at $\bar\mu=u/3$
\par}
\begin{equation}
 10^6r_{\rm c}/u^2=1902(5) \qquad (N=2).
 \label{eq:prd-rc}
\end{equation}
In these units the fit average is $1902.13$. The within-fit width $2.14$ and spread $1.19$ give $2.45$ in quadrature. Scaling each propagated width by $\max(1,\sqrt{\chi^2_{\rm vol}/{\rm dof}_{\rm vol}})$ before averaging gives a conditional width of $2.51$ (Appendix~\ref{app:prd-o2-fit-details}). Resampling the chains and repeating the selection and weighting gives an RMS displacement of $5.05$ among samples that retain a fit. In a few samples the fits restricted to finer lattices carry large weights and give much higher intercepts.

{The volume dependence changes which spacings constrain the result. If we keep the cubic logarithm independent of volume and omit the $c_{\sigma p}$ terms, fits using all 38 points carry only $0.29\%$ of the weight. With both contributions in Eq.~\eqref{eq:volume-analytic-rev}, the weight of the full sample rises to $97.69\%$. Omitting the largest box raises $10^6r_{\rm c}/u^2$ by $0.14$.}

{For example, with both volume powers in $R_0$, free bulk logarithms and all 38 measurements, $\chi^2$ increases from $40.74$ to $65.30$ for 27 degrees of freedom on adding the volume dependence of the logarithm alone. Fitting the four $c_{\sigma p}$ then gives $16.75$ for 23 degrees of freedom. The two powers have strongly correlated amplitudes. Either power alone in the analytic correction also describes the data (Table~\ref{tab:o2-sensitivity}).}

{Fixing $d_\sigma(\infty)$ at its calculated value gives $1904.3(22)$ and accounts for $5.27\%$ of the weight. When we fit $d_\sigma(\infty)$, we obtain $1902.0(25)$ (Table~\ref{tab:weight}). In the nine fits with free cubic logarithms we can instead fix both logarithms and add a separate $x^5$ term for each action. Repeating the average over all 18 fits then gives $1902.5(23)$, or $1902.6(22)$ with $x^5\ln x$ in place of $x^5$. Thus the data give similar intercepts with different descriptions of the higher orders (Appendix~\ref{app:prd-o2-fit-details}).}

{Removing the cut for slow relaxation restores three measurements and changes five of the original 38 pseudocritical masses. Refitting all 41 gives $1901.1(24)$. Equal weights for the 18 fits to the original sample give $1904.6(56)$.}

{If we fit the two slopes $M_\sigma$ and keep the quadratic terms fixed, all 15 eligible fits pass and give $1901.5\pm7.6$ (Table~\ref{tab:o2-sensitivity}). The conditional width is about three times as large as with the calculated slopes.}

\subsection{Comparison with previous determinations}\label{sec:prd-o2-am-comparison}

With the linear and quadratic terms fixed by matching, our result agrees with the resummed estimate $0.001\,904(5)$ of Pelissetto and Vicari~\cite{PV}. The seven-loop variational calculation of Kastening~\cite{Kastening3D} gives $0.001\,922(19)$, and the Borel resummation of Sberveglieri, Serone, and Spada~\cite{SSS3D} gives $0.001\,965(84)$. These two estimates have uncertainties comparable to or larger than the difference between our result and that of Arnold and Moore. Appendix~\ref{app:prd-continuum-comparison} gives the conversions to our conventions. In Sec.~\ref{sec:resum} we repeat the continuum calculation of Ref.~\cite{PV} using perturbation theory through ten loops.

Our central value lies $18.0\times10^{-6}$ below the estimate $0.001\,920\,1(21)$ of Arnold and Moore~\cite{AM} [Fig.~\ref{fig:vols}(b)]. The difference is $3.3$ times the two uncertainties combined in quadrature. The sensitivity to the extrapolation precludes interpreting this ratio as a Gaussian significance.

For the 17 combinations of $a$ and $L$ in our original comparison, our 13-site pseudocritical masses agree with those of Arnold and Moore~\cite{AM}, with a weighted mean difference of $+0.04(29)\times10^{-6}$ and $\chi^2=22.8$ for 17 points (Table~\ref{tab:bench}). At one additional pair of $a$ and $L$, the published observables agree more closely with results obtained using their earlier Binder target (Appendix~\ref{app:prd-o2-binder}).

We return to the four pseudocritical masses in Fig.~\ref{fig:opening}(a). Keeping the finite-volume correction of Arnold and Moore and fitting their data through cubic order gives $r_{\rm c}/u^2=0.001\,904\,2(26)$. This value is close to ours, but the fitted coefficient of $x^3\ln x$ is $d_{13}=0.00806(37)$, compared with $0.012\,778$ from matching. Fixing $d_{13}$ to the calculated value gives $\chi^2=166.93$ for two degrees of freedom. Adding $x^4$ or $x^4\ln x$ gives $10^6 r_{\rm c}/u^2=1910.1(21)$ or $1914.1(19)$, respectively (Table~\ref{tab:am-four}). Including the bulk fourth-order logarithms moves both intercepts by more than three fit widths (Appendix~\ref{app:prd-o2-am-refit}). These four points alone cannot determine the higher-order corrections.

{Of the 22 published masses with $uL\geq144$ and $ua\leq9$, the point at $(uL,ua)=(288,3)$ is consistent with an earlier Binder target. Only two of the 18 fits to all 22 points pass our cut. They give $10^6r_{\rm c}/u^2=1907.0(43)$ and rely on compensating volume terms. Omitting this point gives $1904.0(69)$, with all 18 fits retained. Both estimates agree with the resummation. We cannot determine the target used for the omitted point from the published tables alone.}

For a homogeneous dilute Bose gas~\cite{AT,AMT}, replacing the critical mass of Arnold and Moore by ours raises the nonlogarithmic second-order coefficient in the dimensionless critical chemical potential $\mu_{\rm c}/(k_BT)$ from $386.71(15)$ to $387.99(36)$ (Appendix~\ref{app:prd-o2-bose}). Here $T$ is the temperature and $k_B$ is Boltzmann's constant.

\section{Critical coupling in three-dimensional one-component \texorpdfstring{$\phi^4$}{φ⁴} theory}\label{sec:prd-n1}
In our convention Sun's improved 13-site result~\cite{Sun} is $f_{\rm c}=\lambda^2/r_{\rm c}=18.216(57)$. D\"urr and Kiel~\cite{DK3} found $18.808(78)$ with the nearest-neighbor 7-site action. The difference, $0.592(97)$, is 6.1 times the combined quoted uncertainty. We compare the actions in one box, test the shift on doubling its side, and then extrapolate to infinite volume.

\subsection{Comparison at fixed physical volume}\label{sec:prd-n1-volume}
We compare the 13-site and 7-site actions at $\lambda L=25$ and $C=1.60356$. For this comparison we use the first set of 13-site measurements of the pseudocritical mass $R_*$ at eight lattice spacings with $16\leq L/a\leq100$. For the 7-site action we interpolated the published Binder crossings of Ref.~\cite{DK3} to the same volume at eight bare couplings between $g=0.07$ and $0.5$. Here the quartic term is $g\varphi_y^4/4$ per site [Eq.~\eqref{eq:prd-lattice-action}]. Matching converts the bare couplings of the two actions to a common spacing variable $x=\lambda a=ua/6$.

\begin{figure}[htbp]
\centering
\includegraphics[width=\linewidth]{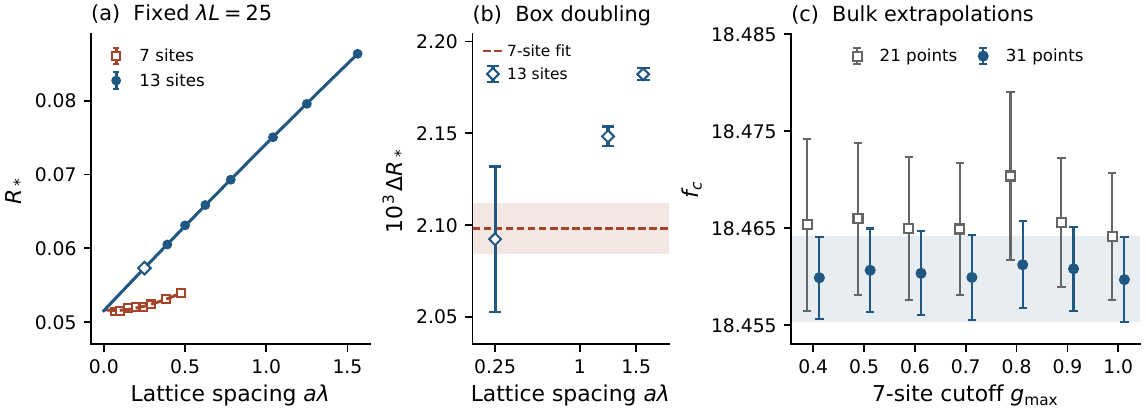}\par\medskip
\includegraphics[width=\linewidth]{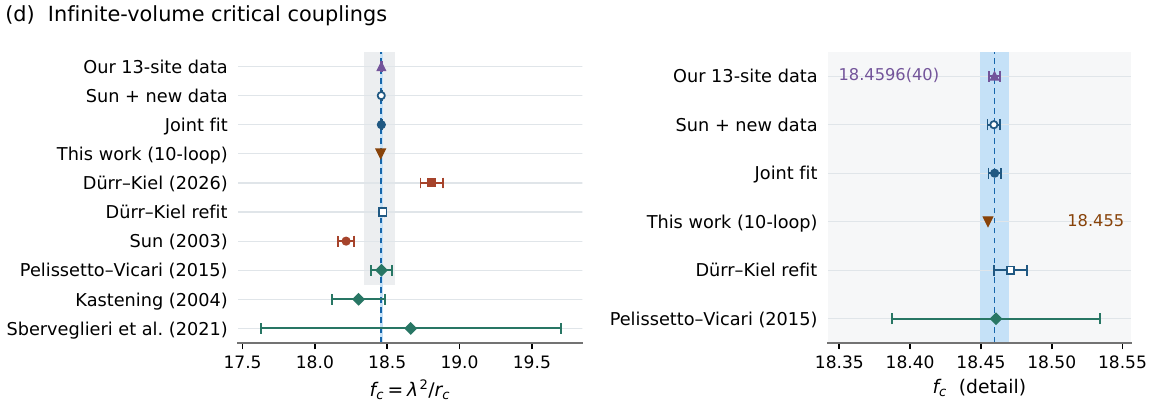}
\caption{One-component model. (a) First measurements at $\lambda L=25$ and fits with the calculated slopes. The open diamond marks the 13-site measurement at $x=0.25$. (b) Change in $R_*$ on doubling $\lambda L$ from 25 to 50 for the 13-site action. The band gives the 7-site estimate with constant volume amplitudes. (c) Joint fits up to bare coupling $g_{\max}$ for the 7-site action, with 21 or 31 new 13-site measurements. The band gives the average over ranges for the larger sample. (d) The upward triangle shows the fit to our 31 measurements alone. The blue band shows our estimate $f_{\rm c}=18.46(1)$ under the assumptions in Table~\ref{tab:scope}. The open square and circle give the separate fits to D\"urr and Kiel~\cite{DK3} and to Sun~\cite{Sun} plus our data. The filled circle gives the joint fit. Bars on all four fits give conditional widths. The downward triangle shows the ten-loop estimate without an error bar. Diamonds show earlier continuum estimates~\cite{PV,Kastening3D,SSS3D}. The right panel enlarges the gray region.}
\label{fig:n1}
\end{figure}

The calculated slopes at $x=0$ are $M_{13}=+0.023\,216\,6$ and $M_7=-0.005\,704\,7$ (Appendix~\ref{app:prd-n1-matching}). Thus, as $x\to0$ at fixed $\lambda L$, the 13-site mass approaches $R_*(0,L)$ from above and the 7-site mass from below. The curves in Fig.~\ref{fig:n1}(a) illustrate these opposite slopes. We fix the slopes and fit the two data sets separately. For the 7-site action the tree-level correction to the dispersion requires a remainder of the form $x^2(A+B\ln x+0.002\,382\,0\ln^2 x)$, with $A$ and $B$ free.

For the 13-site action a quadratic remainder fits the initial eight points with $\chi^2=3.08$ for six degrees of freedom. The effective coefficient of $x^2$ is $-0.00061(2)$, whereas matching gives $A_{13}=+0.00443$. The quadratic fit fails when we include all 17 measurements at this volume ($\chi^2=268.1$ for 15 degrees of freedom).

We fitted the other 23 points to the form with $x^5$ in Sec.~\ref{sec:prd-n1-bulk}. Including the prediction covariance gives $\chi^2=3.08$ for the eight omitted points. The fit gives $R_*(0,L)=0.051465$. A quadratic fit to the eight predictions gives $0.051570$, close to the intercept from the data $0.051553(24)$, and a coefficient $-0.00063$. The quadratic misses the curvature near $x=0$.

\subsection{Testing the finite-volume correction}\label{sec:prd-n1-step}
In the simulations of D\"urr and Kiel~\cite{DK3} the finest lattices cover the smallest physical volumes. To extrapolate these data to infinite volume we need to know whether we can infer the volume dependence at one spacing from measurements at another. We first assume that we can. We fit a separate bulk critical mass $R_{\rm c}(x)$ at each of the eight spacings and take the finite-volume amplitudes $b_0$ and $b_1$ to be independent of $x$.

At fixed $x$, we apply the finite-size scaling form in Eq.~\eqref{eq:prd-volume-scaling} with $Y=C$, $q=R$, $q_{\rm c}=R_{\rm c}(x)$, and $\ell=\lambda L$. We approximate the target $C_\star=1.60356$ by $C_\infty$. This removes the $\ell^{-1/\nu}$ term in Eq.~\eqref{eq:finite-volume-shift}. We retain the next correction to $C$, proportional to $\ell^{-2\omega}$. Solving $C=C_\star$ for $R_*(x,L)$ then gives
\begin{equation}
 R_*(x,L)=R_{\rm c}(x)-\sum_{j=0}^1 b_j
 \left(\frac{25}{\lambda L}\right)^{1/\nu+(1+j)\omega},
 \quad \nu=0.629\,912,\quad\omega=0.8303 .
 \label{eq:one-volume}
\end{equation}
Following Ref.~\cite{DK3}, we use the Monte Carlo estimate of $\nu$~\cite{FerrenbergIsing} and the conformal bootstrap estimate of $\omega$~\cite{ElShowkIsing}. Fitting the 56 pseudocritical masses for the 7-site action with $g\leq0.5$ and $\lambda L\geq16$ gives $\chi^2=44.5$ for 46 degrees of freedom.

We can test the fitted volume dependence without knowing $R_{\rm c}(x)$. At fixed $x$, the pseudocritical mass difference $\Delta R_*=R_*(x,2L)-R_*(x,L)$ cancels $R_{\rm c}(x)$ and hence every volume-independent cutoff effect. For the change from $\lambda L=25$ to 50 the 7-site fit gives $\Delta R_*=0.002\,098(14)$. Two new 13-site simulations at $x=0.25$ give $0.002\,092(40)$ (Table~\ref{tab:n1-predictions}). The ratio of the measured shift to the 7-site estimate is $0.997(20)$. This comparison tests the volume correction at $x=0.25$ over one doubling. It cannot detect an offset common to the two boxes.

\begin{table}[htbp]
\centering
\caption{One-component pseudocritical masses $R_*=r_*/\lambda^2$ at $a\lambda=0.25$ with the 13-site action, in $\overline{\rm MS}$ at $\bar\mu=2\lambda$. Both predictions use earlier data from both actions. We specify the polynomial degree and coupling range for the 7-site action. The new measurements use a Binder ratio of $1.60356$.}
\label{tab:n1-predictions}
\setlength{\tabcolsep}{8pt}
\begin{tabular}{@{}ccccc@{}}\toprule
$\lambda L$ & $L/a$ & Quartic, $g\leq1$ & Cubic, $g\leq0.4$ & Measured \\\midrule
25 & 100 & $0.057\,295(20)$ & $0.057\,336(36)$ & $0.057\,314(28)$ \\
50 & 200 & $0.059\,410(20)$ & $0.059\,473(36)$ & $0.059\,407(28)$ \\\bottomrule
\end{tabular}
\end{table}

To test for such an offset, we compare each measured pseudocritical mass with its prediction. We fitted the published 7-site and 13-site data alone with a common bulk critical mass and common continuum amplitudes for the volume corrections. We used two forms for the spacing corrections. Each fit predicted the 13-site pseudocritical mass $R_*$ at $x=0.25$ for both $\lambda L=25$ and $\lambda L=50$ (Table~\ref{tab:n1-predictions}). The archive~\cite{AnalysisArchive} gives both predictions in the published-input block of \texttt{forecast.txt}. Both fits used Eq.~\eqref{eq:one-volume} and the same 13-site corrections, with free coefficients of $x^3$, $x^4$, and $x^4\ln x$ {in addition to the terms then known through the cubic logarithms. These predictions predate the calculation of the fourth-order logarithms.} They differed in the 7-site extrapolation. One fitted the 7-site data with a quartic polynomial using $g\leq1$, and the other used a cubic polynomial with $g\leq0.4$.

We reweighted the magnetization moments to the Binder target and estimated the uncertainties from 328 independent Monte Carlo chains on the $100^3$ lattice and 1504 on the $200^3$ lattice. Including the covariance of the two predictions within each fit and the independent measurement uncertainties gives $\chi^2=0.42$ for the quartic fit and $2.31$ for the cubic fit, each for two degrees of freedom. The measurements are consistent with both extrapolations.

\subsection{Infinite-volume critical coupling}\label{sec:prd-n1-bulk}
If $b_0$ and $b_1$ in Eq.~\eqref{eq:one-volume} are independent of $x$, doubling $\lambda L$ from 25 to 50 must give the same $\Delta R_*$ at every spacing. We repeated the measurement with the 13-site action at $x=1.25$ and $1.5625$ [Fig.~\ref{fig:n1}(b)]. Combining independent runs at the same geometry by inverse variance, we find
\begin{equation}
 10^3\Delta R_* =
 \begin{cases}
 2.1483(54) & (x=1.25),\\
 2.1822(33) & (x=1.5625).
 \end{cases}
 \label{eq:coarse-doubling}
\end{equation}
The two shifts differ by $(33.9\pm6.3)\times10^{-6}$ in $R_*$, or $5.4$ times their combined uncertainty. Neither the bulk critical mass nor any volume-independent spacing correction enters this comparison. The finite-volume amplitudes in Eq.~\eqref{eq:one-volume} cannot be constant over this range.

For each volume power we include $x^3\ln x$ and $x^3$ in the improved-action amplitude. Matching fixes the logarithm in terms of the continuum amplitude and the exponent. We fit the analytic term (Appendix~\ref{app:prd-n1-fit-details}). For the leading power of the 13-site action the logarithm alone changes the amplitude by $-0.01885\,x^3\ln x$, or $-3.2\%$ at $x=1.5625$. This has the opposite sign to the observed growth in Eq.~\eqref{eq:coarse-doubling}. As a diagnostic, keep only the leading volume power and write its relative amplitude as $1-0.01885\,x^3\ln x+c_V x^3$. Dividing the two shifts by $\Delta R_*=0.002092(40)$ at $x=0.25$ gives $c_V=0.018(10)$ and $0.0199(52)$, respectively. Propagating the statistical uncertainties gives a correlation of $0.99$ from the common denominator. In the fits we retain both volume powers. For the 7-site action we also test a quadratic term in the leading amplitude.

For the 13-site action we use the calculated quadratic and logarithmic terms, including the fourth-order logarithms in Eq.~\eqref{eq:n1-fourth}. Our data cannot test these coefficients individually. The two main fits to our 31 measurements differ by a bulk $x^5$ term. With this term we obtain $\chi^2=17.42$ for 22 degrees of freedom, compared with $45.43$ for 23 without it. The former fit carries more than $99.99\%$ of the weight. The average is $18.4596(40)$, with essentially the conditional width of a single fit.

The extrapolation relies on the coarser lattices. At $x\leq0.5$ our largest box has $\lambda L=50$. At $x=1.5625$ the fitted bulk terms beyond those fixed by matching sum to $-0.0261$, about half of $R_{\rm c}$ in magnitude. Restricting the expanded set of fits to $x\leq1.05$ gives $18.477(29)$, and restricting it to $x\leq0.8$ gives $18.505(36)$ (Table~\ref{tab:n1-sensitivity}). Adding both $x^5\ln x$ and $x^6$ over the full range gives $18.490(35)$, with strongly cancelling terms (Appendix~\ref{app:prd-n1-fit-details}).

We compare the two actions by allowing independent bulk limits and volume amplitudes. For the 7-site action we use the 91 measurements of D\"urr and Kiel~\cite{DK3}. For the 13-site action we combine our 31 measurements with the four of Sun~\cite{Sun}. The results with conditional fit widths are
\begin{equation}
 f_{{\rm c},7}=18.471(12),\qquad f_{{\rm c},13}={18.4592(45)}.
\end{equation}
The difference is $0.012(13)$. The 13-site result averages eight fits to the combined sample.

From our 31 measurements alone, at $\bar\mu=u/3$, we recommend
\begin{equation}
 f_{\rm c}=\lambda^2/r_{\rm c}=18.46(1) \qquad (N=1).
 \label{eq:prd-fc}
\end{equation}
The uncertainty of $0.01$ assumes that both volume amplitudes in Eq.~\eqref{eq:amplitude-13} can be truncated at cubic order in $x$. Adding $x^4$ and $x^4\ln x$ to the leading amplitude in the fit with $x^5$ gives $18.463(11)$. The central value shifts by $0.003$ and the fit width more than doubles.

At the coarsest spacing the fitted $x^5$ term contributes $-0.31R_{\rm c}$. Allowing up to $|R_{\rm c}|$ for each of two further bulk terms, $x^5\ln x$ and $x^6$, gives a maximum RMS error of $0.00962$. When we include fourth-order terms in both volume amplitudes, the RMS error reaches $0.025$ even with bounds on the lower orders (Appendix~\ref{app:prd-n1-fit-details}).

As a check we impose a common bulk limit and common continuum amplitudes for the two actions. Of 336 joint fits chosen after examining the volume dependence, 330 pass our cuts. Their average is $18.4597(44)$ [Fig.~\ref{fig:n1}(c),(d)]. Allowing a common offset of the Binder target gives $18.4555(58)$. The joint and separate fits share measurements, so their agreement provides no independent check of the uncertainty.

Both fits used to predict the masses in Table~\ref{tab:n1-predictions} assumed constant volume amplitudes. With the enlarged sample they give $\chi^2=338.7$ and $244.7$ for 117 and 74 degrees of freedom, respectively. Equation~\eqref{eq:coarse-doubling} tests this assumption independently of the bulk extrapolation.

\subsection{Comparison with previous determinations}\label{sec:prd-n1-comparison}

The two published estimates differ by $0.592(97)$. Our refit of the 7-site data uses the published measurements alone, whereas for the 13-site action we add smaller volumes and finer spacings. Omitting Sun's four measurements from the joint analysis gives $18.4585(44)$.

{Sun's four points have $\lambda L=128$. A weighted straight line in $x$ for $R_*$ gives an inverse intercept $1/R_0=18.196(17)$, close to the published $18.216(57)$, but with $\chi^2=9.56$ for two degrees of freedom. We next substitute the finite-volume intercept $R_0$ for $R_{\rm c}$ in the bulk expansion, including its logarithms. This neglects the volume derivative in the cubic logarithm and any further box dependence at fourth order. Fitting $R_0$ and the coefficients of $x^3$ and $x^4$ gives $1/R_0=18.660(17)$ with $\chi^2=4.40$ for one degree of freedom. Adding $x^4\ln x$ gives $18.501(77)$ with no degrees of freedom left. The first fit fails our cut and the second interpolates the data. To gauge the volume shift we subtract the finite-volume corrections from the fit with $x^5$ to our 31 measurements, holding the amplitudes fixed. The two inverse intercepts then become $18.637(17)$ and $18.477(77)$. Neither procedure determines the bulk limit from Sun's data alone.}

Both our 31-point result and the joint fit agree with the earlier resummed estimate $18.461(74)$ of Pelissetto and Vicari~\cite{PV}. The continuum estimates of Kastening~\cite{Kastening3D} and Sberveglieri, Serone, and Spada~\cite{SSS3D} are $18.30(18)$ and $18.7(10)$, respectively, in the same convention (Appendix~\ref{app:prd-continuum-comparison}).

For the 7-site action we fit the 91 pseudocritical masses with two constant volume amplitudes. Even a cubic polynomial gives a value $0.146$ below the published $18.808(78)$ of D\"urr and Kiel~\cite{DK3}, before we introduce the calculated logarithms. Replacing a cubic polynomial by a cubic expansion with the matched logarithms changes the estimate from $18.662(17)$ to $18.427(17)$ with the slope free. Fixing the slope as well gives $18.5051(47)$. Varying the order and range gives the results in Appendix~\ref{app:prd-n1-fit-details}. With the matched expansion, joint fits with constant volume amplitudes or a quadratic correction to the leading amplitude give {$18.4624(35)$, although only 40 of 189 pass the cut.} Several choices enter the change from the published estimates, so we cannot assign the full reduction in their difference to the matched terms.

Gould~\cite{Gould} used Sun's critical mass for the one-component theory to locate the endpoint of a line of first-order thermal transitions. In the three-dimensional effective theory, a shift of the field removes the cubic term. At the temperature where the linear term vanishes, the system undergoes a first-order transition for $r<r_{\rm c}$ and a crossover for $r>r_{\rm c}$. At $r=r_{\rm c}$ the transition is second order. At $\bar\mu=u/3$, Eq.~\eqref{eq:prd-fc} gives $r_{\rm c}/u^2=1/(36f_{\rm c})=0.001\,504\,79(82)$, $1.32\%$ below Sun's $0.001\,524\,9(48)$. The range $18.442$--$18.542$ from varying the fits gives $r_{\rm c}/u^2=0.001498$--$0.001506$.

\FloatBarrier
\section{Critical masses from ten-loop resummation in three dimensions}\label{sec:resum}
Comparing pseudocritical masses at fixed volume tests how the matching coefficients change with the lattice action. A shift common to both actions would escape this test. We can check the absolute normalization by computing the critical mass directly in the continuum, without using any of the pseudocritical masses or the lattice matching coefficients.

We use the critical crossover expansion of Refs.~\cite{PRV,PV}. In the symmetric phase the susceptibility crosses over from weak coupling to critical scaling as the renormalized mass decreases. Integrating the renormalization group (RG) equations from weak coupling to the infrared fixed point fixes a constant in the expansion of the susceptibility. Matching this constant to the perturbative expansion in $\overline{\rm MS}$ determines $r_{\rm c}$. The integral samples the entire flow, so the critical exponents alone cannot determine the critical mass.

We reevaluate this integral using Ribeca's ten-loop RG functions~\cite{Ribeca}. At loop order $\ell$ we retain the beta function through $g^{\ell+1}$ and the two anomalous dimensions through $g^\ell$, where $g$ is the dimensionless renormalized coupling defined in Appendix~\ref{app:resum}. We resum the three series by a Borel--Leroy transform and a conformal map. We keep the resummation parameters fixed as we increase $\ell$ and repeat the calculation choosing them at each order for local stability. Neither prescription uses the lattice results.

\begin{figure}[htbp]
\centering
\includegraphics[width=.98\linewidth]{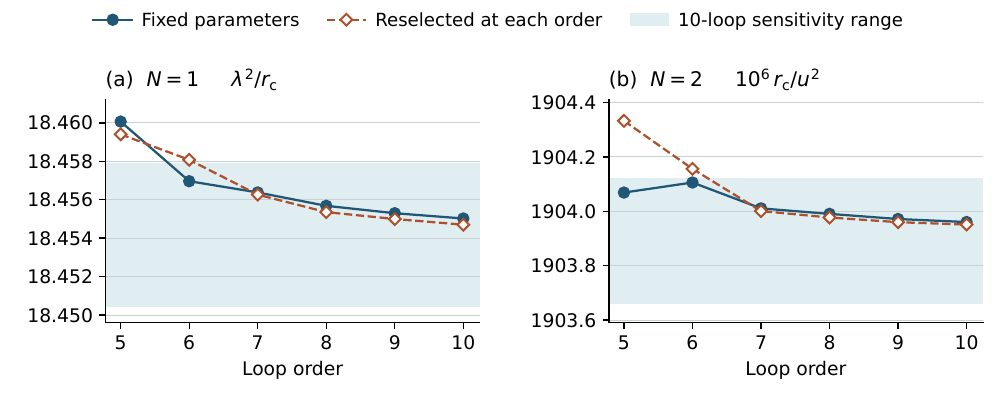}
\caption{Critical couplings from the continuum RG functions of Ref.~\cite{Ribeca}, truncated at successive loop orders. Circles use the same Borel--Leroy and conformal-map parameters at every order for a given $N$. Diamonds use the parameters selected from the last three orders available at each point. The shading spans the ten-loop variations in Appendix~\ref{app:resum}, including changes to the flow between its endpoints. It carries no confidence level.}
\label{fig:resum}
\end{figure}

In Fig.~\ref{fig:resum} both estimates for $N=1$ decrease at each order from five to ten loops. With fixed parameters $f_{\rm c}$ changes by $-0.00027$ in the last step and by $-0.00136$ from seven to ten loops. For $N=2$ the last step changes $r_{\rm c}/u^2$ by $-1.1\times10^{-8}$. The input file of Ref.~\cite{Ribeca} marks the RG coefficients from five loops onwards as provisional. The quoted coefficient errors exclude possible revisions and contribute standard uncertainties of $4.8\times10^{-6}$ in $f_{\rm c}$ and $6.4\times10^{-10}$ in $r_{\rm c}/u^2$.

To probe higher orders we vary the approach to the fixed point, the flow at intermediate coupling and the extrapolation of the last few increments. With fixed parameters we obtain
\begin{equation}
 \frac{\lambda^2}{r_{\rm c}}\simeq18.455\quad(N=1),\qquad
 \frac{r_{\rm c}}{u^2}\simeq0.001\,904\,0\quad(N=2).
 \label{eq:ten-loop}
\end{equation}
The largest shifts in the tests of Appendix~\ref{app:resum} round upwards to $0.005$ and $4\times10^{-7}$, respectively. These variations do not bound the uncalculated terms. We therefore show the ten-loop estimates without error bars in Figs.~\ref{fig:vols}(b) and~\ref{fig:n1}(d).

Using unrounded central values, our ten-loop estimate for $N=2$ lies $1.83\times10^{-6}$ above our lattice result and $16.1\times10^{-6}$ below that of Arnold and Moore~\cite{AM}. For $N=1$ the ten-loop estimate lies $0.0046$ below our lattice result. Both differences from our lattice estimates are smaller than the uncertainties in Table~\ref{tab:scope}.

The seven-loop results of Pelissetto and Vicari~\cite{PV}, $18.461(74)$ and $0.001\,904(5)$, also agree with our lattice estimates. In both theories our ten-loop values of the mass conversion constant $\widehat C$ in Eq.~\eqref{eq:resum-conversion} round to the values in Eq.~(25) of Ref.~\cite{PV} (Appendix~\ref{app:prd-continuum-comparison}). We keep the lattice and continuum determinations separate.

\FloatBarrier
\section{Critical coupling in two-dimensional \texorpdfstring{$\phi^4$}{φ⁴} theory}\label{sec:prd-2d}
In two spacetime dimensions we study the one-component $\phi^4$ theory with Euclidean action
\begin{equation}
 S_{\rm E}[\phi]=\int d^2x\left[\frac12(\partial_\nu\phi)^2+
 \frac{\mu^2}{2}\noo{\phi^2}+\frac{\lambda}{4}\noo{\phi^4}\right].
 \label{eq:continuum-scalar-action}
\end{equation}
The colons denote normal ordering with respect to the free field of mass $\mu>0$~\cite{Chang}. In two dimensions $\lambda$ has mass dimension two. We write $f=\lambda/\mu^2$ and denote its continuum critical value by $\fc$. Increasing $f$ at fixed $\mu$ takes the theory from the symmetric phase to a phase with spontaneously broken $\mathbb Z_2$ symmetry.

This theory also describes a thermal Ising transition. In the quantum $\phi^4$ theory in two spatial dimensions, Sachdev~\cite{Sachdev} integrated out the nonzero Matsubara modes to obtain an effective theory for the static field $\Phi$. He defined the Ginzburg parameter $\mathcal G=TU/R$ in terms of the temperature $T$, the quartic coupling $U$ and the renormalized mass squared $R$. With $\Phi=\sqrt{T}\,\phi$, the interaction $U\Phi^4/(4!\,T)$ gives $\lambda=TU/6$. The tadpole subtraction at mass $\sqrt R$ corresponds to normal ordering at $\mu=\sqrt R$. Thus the transition occurs at $\mathcal G_{\rm c}=6\fc$.

One way to determine $\fc$ is to follow the mass gap to zero. Examples include Hamiltonian truncation in a finite box~\cite{RychkovVitale,HTET} and resummation of the perturbation series for the gap in the symmetric phase~\cite{Serone,GapResum}. On the square lattice, Monte Carlo calculations~\cite{LW,Schaich,Bosetti,Bronzin} and tensor-network calculations~\cite{Kadoh,DT,VanheckeScaling} require a further extrapolation in the lattice spacing.

D\"urr and Kiel~\cite{DK} found $\fc=11.1097(22)$ by Monte Carlo simulation. Vanhecke \textit{et al.}~\cite{VVA} obtained $11.09698(31)$ with tensor networks. The difference is 5.7 times their combined quoted uncertainty. On a Hamiltonian chain we discretize only space, leaving time continuous. The extrapolation of the resulting spectrum provides an independent determination of $\fc$.

A second measurement on the chain, the response $R_6$ of the critical coupling to a sextic perturbation, fixes the $a^2$ term on the square lattice after matching. This lets us test the square-lattice extrapolation with the intercept left free.

\subsection{Critical coupling from particle and kink gaps}\label{sec:prd-2d-gaps}
We use an infinite chain with couplings extending over $P$ lattice spacings. Let $\phi_j$ and $p_j$ be the field and its conjugate momentum at site $j$, with $[\phi_j,p_l]=i\delta_{jl}$. In terms of $s=\mu a$ the Hamiltonian is
\begin{equation}
 aH=\sum_{j\in\mathbb Z}\left[
 \frac{p_j^2}{2}+\frac12\sum_{r=1}^P c_r(\phi_{j+r}-\phi_j)^2
 +s^2\left(\frac{\phi_j^2}{2}+\frac f4\noo{\phi_j^4}+w\noo{\phi_j^6}\right)\right].
 \label{eq:scalar-chain-hamiltonian}
\end{equation}
For the improved chain we choose $P=8$ and tune the $c_r$ to match the free continuum dispersion through order $(ka)^{16}$ in the spatial momentum $k$ [Eq.~\eqref{eq:scalar-chain-stencil}]. The nearest-neighbor chain has $P=1$ and $c_1=1$. On each chain we normal order with the free propagator of that chain at mass $\mu$. The sextic term has coefficient $\mu^2w$ in the Hamiltonian density. We denote the critical value of $f$ by $f_*(s,w)$.

On the improved chain at $w=0$ we measure the gap to the lightest odd particle in the symmetric phase and the energy of a kink joining the two vacua in the broken phase~\cite{Milsted}. Pufu, S{\o}gaard, and Terlemes~\cite{RQP} recently computed both excitation energies directly in the continuum using relativistic continuous matrix product states. We follow the common zero of these gaps as we vary $a$.

In the two-dimensional Ising scaling theory at zero magnetic field, the particle and the kink are both described by a free Majorana fermion~\cite{FonsecaZamolodchikov}. In either phase the gap is the absolute value of the Majorana mass parameter. This parameter is proportional to the thermal scaling field, which changes sign at the transition. At fixed $s$ we assume that this field has a nonzero slope at $f=f_*(s,0)$.

The particle gap and the negative of the kink gap therefore approach zero with the same slope. We fit these two branches as a single signed gap [Eq.~\eqref{eq:scalar-signed-gap}]. Its zero gives $f_*(s,0)$.

We retain 17 oscillator states per site. We compute the ground state with the variational uniform matrix product state algorithm~\cite{VUMPS}. We then obtain the particle and kink gaps with the quasiparticle ansatz of Haegeman \textit{et al.}~\cite{HaegemanExc}. Table~\ref{tab:fd8-estimators} gives the critical couplings at seven lattice spacings.

\begin{table}[htbp]
\centering
\caption{{Bare critical ratios $f_*(s,0)$ on the improved Hamiltonian chain. We use the common zero of the particle and kink gaps at each spacing in the continuum extrapolation. Parentheses give the estimated uncertainties at fixed spacing. The open chains provide separate checks at two spacings. We have no estimate of their total uncertainty.}}
\label{tab:fd8-estimators}
\begin{tabular}{@{}r@{\qquad}c@{\qquad}c@{}}\toprule
$s$ & Particle and kink & {Open chain}\\\midrule
0.200 & $11.448\,513\,5(12)$ & $11.448\,511$\\
0.140 & $11.291\,898\,1(23)$ & ---\\
0.120 & $11.247\,866\,0(8)$  & ---\\
0.100 & $11.208\,421\,8(21)$ & ---\\
0.085 & $11.182\,078\,5(18)$ & ---\\
0.070 & $11.158\,730\,4(36)$ & {$11.158\,728$}\\
0.050 & $11.132\,686\,0(47)$ & ---\\\bottomrule
\end{tabular}
\end{table}

The gap zeros in Table~\ref{tab:fd8-estimators} still include the shifts of the mass and quartic coupling due to modes near the cutoff. After matching the two- and four-point vertices, we normal order the potential at the shifted mass $\mu_1$. The ratio $f_1$ is the quartic coupling in this convention divided by $\mu_1^2$ [Eqs.~\eqref{eq:chain-ordering-mass} and~\eqref{eq:chain-matched-ratio} in Appendix~\ref{sec:prd-methods-sextic}]. For a nearest-neighbor chain the lattice dispersion would still give an $s^2$ term in $f_1$. The improved chain eliminates this term, so we extrapolate with
\begin{equation}
 f_1^{\rm fit}(s)=\fc+a_4s^4+Q(s).
 \label{eq:fd8-continuum-fit}
\end{equation}
We fit $a_4$ and the intercept $\fc$, varying the matching prescription, the higher powers and logarithms in $Q(s)$, and the coarsest spacing retained (Appendix~\ref{sec:prd-chain-gap}).

Of 53 fits, 25 pass our cut and give $\fc=11.099\,705(10)$, with the conditional fit width in parentheses. To allow for a bias shared by the seven gap zeros, we recommend
\begin{equation}
 \fc=11.099\,70(5).
 \label{eq:prd-2d-fc}
\end{equation}
Omitting the largest bond dimension $D$ at each coupling shifts $\fc$ by less than $10^{-6}$. To test for a bias that could survive this check, we displace the seven zeros by up to $34\times10^{-6}$ each, the change we found on omitting the energy-variance extrapolation in a calculation on two open chains at $s=0.070$. The largest RMS error in recovering $\fc$ is $49\times10^{-6}$. This estimate assumes that the bias of the infinite-chain zeros stays within that range down to $s=0.050$. Allowing it to grow as $1/s$ from $s=0.070$ raises the RMS error to $66\times10^{-6}$ (Appendix~\ref{sec:prd-chain-gap}).

At $s=0.070$ we also studied open chains, setting the field to zero outside. {For $N=384$, 512 and 640 sites we tuned $f$ until the ratio of the second odd excitation gap to the first reached three, the Ising value for free boundaries~\cite{CardyBoundary}. We extrapolated to zero energy variance at each length and fitted the three pseudocritical couplings linearly in $N^{-3}$. The intercept is $11.158\,728$ (\hyperref[par:prd-open-chain]{Appendix~\ref*{sec:prd-chain-gap}}), compared with $11.158\,730\,4(36)$ on the infinite chain.}

Replacing the gap zeros by estimates from three odd transfer-matrix levels raises $\fc$ by $93\times10^{-6}$, more than our recommended uncertainty (Appendix~\ref{app:chain-transfer}). At $s=0.070$ the three-level estimate lies $56\times10^{-6}$ above the gap zero, whereas the open-chain result differs from it by only $2\times10^{-6}$. We have no open-chain check at the finest spacing, $s=0.050$.

To check the effect of truncating the local oscillator basis, we repeated four open-chain calculations with 21 states per site in place of 17. At $s=0.070$, $0.085$, and $0.100$, we divided the change in the gap ratio by its local slope with respect to $f$. The resulting shifts in $f$ ranged in magnitude from $4.5\times10^{-8}$ to $2.0\times10^{-7}$.

\subsection{Leading lattice correction on the square lattice and the nearest-neighbor chain}\label{sec:prd-2d-corrections}
We now discretize both directions with nearest-neighbor couplings. On the square lattice the action at zero sextic coupling is
\begin{equation}
 S_{\rm lat}=a^2\sum_{x\in a\mathbb Z^2}\left[
 \frac12\sum_{\nu=1}^2
 \left(\frac{\phi_{x+a\hat e_\nu}-\phi_x}{a}\right)^2
 +\underbrace{\frac{\mu^2}{2}\noo{\phi_x^2}
 +\frac{\lambda}{4}\noo{\phi_x^4}}_{U(\phi_x)}\right].
 \label{eq:square-lattice-action}
\end{equation}
Here $\hat e_1,\hat e_2$ are unit vectors along the two lattice axes. With $s=\mu a$, the quartic coupling in lattice units is $\widehat\lambda=\lambda a^2=fs^2$. At fixed $s$, $f_*(s)$ is the critical ratio on the lattice, with $\lim_{s\to0}f_*(s)=\fc$. The colons denote normal ordering with the free square-lattice propagator (Appendix~\ref{app:scalar}).

Matching the mass and quartic coupling removes the leading logarithms but leaves a correction proportional to $s^2$. We define $\delta\mu^2$ and $\delta\lambda$ as the shifts in the continuum mass squared and quartic coupling that reproduce the lattice two- and four-point vertices at zero momentum through order $\lambda^2$ [Eqs.~\eqref{eq:scalar-matching-terms} and~\eqref{eq:scalar-vertex-shifts}]. We incorporate them into $F_{\rm nl}=(\lambda+\delta\lambda)/\mu'^2$, choosing the new normal-ordering mass $\mu'$ so that the coefficient of the reordered quadratic term is $\mu'^2/2$. We also use $F_{\rm lin}$, the expansion of this ratio to first order in the shifts [Eqs.~\eqref{eq:prd-scalar-map-linear} and \eqref{eq:prd-scalar-map-nonlinear}]. Both prescriptions remove the $s^2\ln^2(1/s)$ and $s^2\ln(1/s)$ terms. For either choice of $F$, we find
\begin{equation}
 F(f_*(s),s)=\fc+\rho s^2+o(s^2).
 \label{eq:prd-2d-matched-slope}
\end{equation}

The coefficient $\rho$ of the residual $s^2$ shift comes from the lattice dispersion. The nearest-neighbor dispersion contains an $a^2k^4$ correction. Its rotationally invariant part is equivalent, for the shift of the critical coupling, to a sum of quadratic, quartic, and sextic perturbations (Appendix~\ref{app:scalar}). The sextic term on the square lattice is $\mu^2 h_6\noo{\phi^6}$ with $h_6=-f^2s^2/32$ at leading order [Eq.~\eqref{eq:prd-scalar-local-shifts}]. Taking $q=f$ and $\mathcal O_6=\mu^2\noo{\phi^6}$ in Eq.~\eqref{eq:prd-linear-response}, we obtain a shift $R_6 h_6$, where
\begin{equation}
 R_6=\left.\frac{d\fc(w)}{dw}\right|_{0^+},\qquad \delta\mathcal L=\mu^2w\noo{\phi^6}.
\end{equation}
Here $\fc(w)$ is the critical ratio of the perturbed continuum theory. The continuum potential is unbounded below for $w<0$, so we take the derivative from the right. The negative coefficient $h_6$ in the square-lattice expansion multiplies a single insertion of $\mu^2\noo{\phi^6}$ in the theory at $w=0$. Computing this term requires no continuum limit at fixed negative $w$.

On the improved chain we retain 17 oscillator levels per site. In this basis the local potential is bounded below for either sign of $w$. At fixed spacing $s$, let $t_s(f,w)$ be the Ising thermal scaling field of the truncated chain. As in Sec.~\ref{sec:prd-response}, we assume that $t_s$ is smooth near $(f_*(s,0),0)$ and that $\partial_f t_s\ne0$ there. Differentiating $t_s(f_*(s,w),w)=0$ gives
\begin{equation}
 \left.\frac{\partial f_*(s,w)}{\partial w}\right|_{w=0}
 =-\left.\frac{\partial_w t_s}{\partial_f t_s}\right|_{f=f_*(s,0),\,w=0}.
\end{equation}
The left and right derivatives at $w=0$ therefore agree at fixed truncation. For each sign of $w$ we start from the same state at $w=0$ and optimize it with the perturbed Hamiltonian. We express each pair of couplings on the critical line in terms of the matched couplings $(w_1,f_1)$ of Eq.~\eqref{eq:chain-matched-ratio} and extrapolate the centered difference $\Delta f_1/\Delta w_1$ to zero source at fixed spacing and basis. Extrapolating these slopes to zero spacing gives $R_6=-0.7954(15)$ (Appendix~\ref{sec:prd-methods-sextic}). With equal weights we find $-0.7944(17)$.

To check the use of negative sources, we also estimate the slope using only $w=0$ and positive $w$. At bond dimension $D=64$ the two estimates differ by at most $5.6\times10^{-4}$ over the five spacings. The continuum extrapolation using nonnegative sources gives $-0.7946(27)$ (\hyperref[par:prd-positive-sources]{Appendix~\ref*{sec:prd-methods-sextic}}). Both estimates use the same 17 levels, so their agreement cannot exclude a common truncation bias. The zero-source checks in Sec.~\ref{sec:prd-2d-gaps} do not bound this bias in the derivative.

Adding the quadratic and quartic contributions to $-\fc^2R_6/32$ gives $\rho_{\rm square}\simeq11.2613$. On the nearest-neighbor Hamiltonian chain only space is discrete. This halves the dispersion correction, giving \mbox{$\rho_{\rm chain}=\rho_{\rm square}/2\simeq5.63$} [Eq.~\eqref{eq:residual-slope}].

On the nearest-neighbor chain we constrain the intercept with the conditional width of the improved-chain gap fit. Locating the transition from the two leading odd transfer-matrix eigenvalues at eight spacings gives $\rho_{\rm chain}=6.045(126)$. The particle and kink gap zeros at the same spacings with the same weights give $5.721(126)$. The two-level estimate exceeds the prediction by $3.3$ fit widths. With a free intercept it gives $5.59(46)$. The sensitivity to the choice of transfer-matrix levels on the improved chain favors the gap estimate. Higher powers of $s$ also affect the slope (Appendix~\ref{app:chain-transfer}).

Square-lattice simulations usually fix $\widehat\lambda=\lambda a^2$ and tune the mass parameter to criticality. To give the prediction for the ratio measured in these simulations, we substitute $s^2=\widehat\lambda/f_*$ in Eq.~\eqref{eq:prd-2d-matched-slope} and undo the matching of the mass and quartic coupling. To first order in $\widehat\lambda$, the sextic contribution is $-\widehat\lambda\,\fc R_6/32$. Writing the critical ratio as a function of $\widehat\lambda$ and setting $\ell_\lambda=\ln\widehat\lambda$, we obtain
\begin{equation}
 f_*(\widehat\lambda)=\fc
 +\widehat\lambda\bigl[-0.83877(52)+1.590\,338\,\ell_\lambda-0.240\,480\,3\,\ell_\lambda^2\bigr]
 +O(\widehat\lambda^2 \ell_\lambda^4).
 \label{eq:prd-2d-fixed-coupling-leading}
\end{equation}
Thus $R_6$ affects only the constant in brackets at this order. The expansion in Eq.~\eqref{eq:prd-critical-ratio-expansion} of Appendix~\ref{sec:prd-critical-ratio-coefficients} includes the $\widehat\lambda^2 \ell_\lambda^4$ term. Table~\ref{tab:prd-critical-ratio-coefficients} gives the higher-order coefficients known for the square lattice and the nearest-neighbor chain.

\subsection{Changing the sextic coupling on the square lattice}\label{sec:prd-square-sextic-test}
The value of $R_6$ measured on the chain suggests a test that does not require an accurate estimate of $\fc$. We add a sextic interaction to the square-lattice action and choose its strength so that the matched sextic coupling $W$ vanishes as $W=\kappa s^2+o(s^2)$. We denote the corresponding matched critical ratio in infinite volume by $F_\kappa(s)$ [Eq.~\eqref{eq:source-reorder}]. Equation~\eqref{eq:prd-linear-response} gives
\begin{equation}
 F_\kappa(s)=\fc+S_\kappa s^2+o(s^2),\qquad
 S_\kappa=\rho_{\rm square}+\kappa R_6 .
 \label{eq:source-slopes}
\end{equation}
Subtracting the slope at $\kappa=0$ isolates the change $\kappa R_6$. Since $R_6<0$, a positive sextic coupling should reduce the slope. We chose $\kappa=0,7.08,14.16$ to leave the original slope, halve it, and cancel it, respectively. Comparing the three critical ratios at the same spacing removes the common intercept $\fc$. The absolute slope at each coupling also depends on how we extrapolate the zero-source data. The spacings $s\simeq0.0682,0.0526,0.0429,0.0302$ correspond to the four values $\widehat\lambda=0.05,0.03,0.02,0.01$ of Ref.~\cite{DK} at zero source.

At each spacing and source strength we simulate periodic square boxes of physical side $L_{\rm box}$ with $\mu L_{\rm box}\simeq32,64,128$. Let $M$ be the spatial average of $\phi$ over the square. At fixed $s$ and bare sextic coupling $w$, we tune $f$ until the Binder cumulant $1-\langle M^4\rangle/(3\langle M^2\rangle^2)$ reaches $0.610\,690\,1$, the value obtained from the square-torus Ising moment ratio $1.167\,929\,6(14)$ of Kamieniarz and Bl\"ote~\cite{KamieniarzBlote} as quoted by Salas and Sokal~\cite{SalasSokal}. We interpolate the cumulant by multihistogram reweighting~\cite{FSMulti} and estimate its uncertainty by a blocked jackknife. We extrapolate each pseudocritical ratio to infinite volume using a leading $L_{\rm box}^{-11/4}$ correction. We repeat the extrapolation with powers $-3$ and $-2$ and also use the largest box alone. The conversion of the bulk ratio and the source to $(F_\kappa,W)$ uses the free square-lattice variance for Wick ordering and includes the two-vertex shifts linear and quadratic in the bare source.

We estimate the response in two ways. For $\kappa>0$ we take a finite difference between simulations with and without a sextic interaction. At $\kappa=0$ we differentiate the Binder condition and the matching relations. Let $W_\kappa(s)$ be the matched sextic coupling at the measured critical point (Appendix~\ref{app:source}). The two estimates are
\begin{equation}
 Q_\kappa(s)=\frac{F_\kappa(s)-F_0(s)}{W_\kappa(s)},\qquad
 Q_0(s)=\left.\frac{dF}{dW}\right|_{W=0,\ {\rm critical}} .
 \label{eq:quotient}
\end{equation}
As $s\to0$, both $Q_\kappa(s)$ and $Q_0(s)$ tend to $R_6$. At finite spacing the curvature of the critical line contributes to $Q_\kappa$ for $\kappa>0$.

\begin{figure}[htbp]
\centering
\includegraphics[width=.99\linewidth]{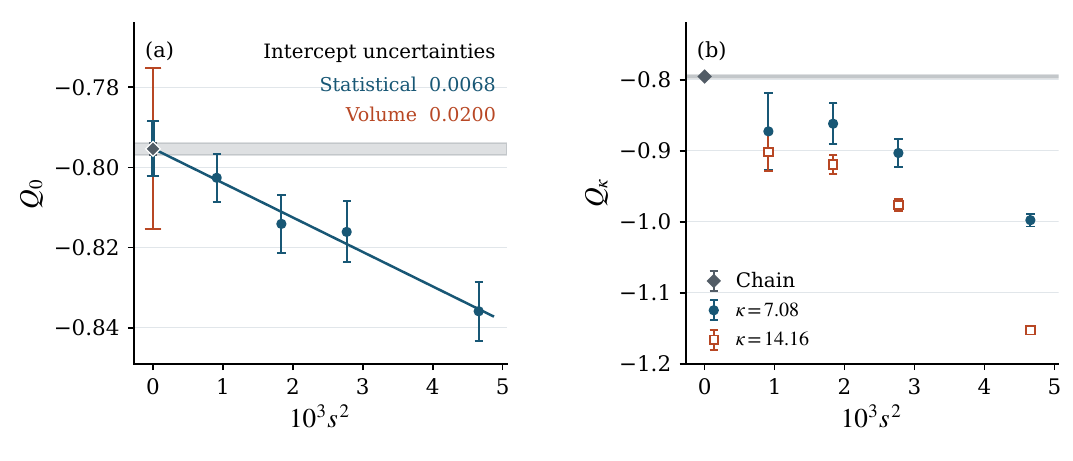}
\caption{Sextic response on the square lattice. The diamond at $s=0$ and the horizontal band give the independent chain estimate and its uncertainty. (a) Derivative of the matched critical ratio at zero source. The line is a fit to a constant plus $s^2$. (b) Finite differences at the two positive sources. At a given spacing we subtract the same $F_0(s)$ from both measured critical ratios, so the two finite differences are correlated. {At $s=0$ in (a), the short blue and long orange bars show the statistical width and the variation with the volume extrapolation of the fitted square-lattice intercept, respectively. Bars at nonzero spacing show statistical uncertainties.} The vertical scales differ.}
\label{fig:source}
\end{figure}

The derivative in Fig.~\ref{fig:source}(a) gives $R_6^{\rm square}=-0.7953(68)(200)$, compared with $-0.7954(15)$ on the chain. {Their difference of $0.0001$ is small compared with the uncertainty from the volume extrapolation. The first uncertainty is statistical.} The second measures the sensitivity to the volume extrapolation, which we chose after observing the volume dependence. Using the largest boxes alone gives $-0.8354(172)$ (Appendix~\ref{app:source-history}).

For the finite differences in Fig.~\ref{fig:source}(b), we extrapolate the two sets of measurements to a common intercept at $s=0$. We obtain $R_6^{\rm square}=-0.941(90)$. The difference from the chain estimate is $-0.1454\pm0.0905$, or $1.61$ combined uncertainties. The finite differences lose precision on fine lattices because we divide the difference of two measured critical ratios by $W\simeq\kappa s^2$. Differentiating the Binder condition avoids this division. Both estimates use the same simulations at zero coupling.

At the coarsest spacing the two finite differences remain distinct even after subtracting the nonlinear response measured on the chain. A common straight line in $s^2$ then gives $\chi^2=31.70$ for six degrees of freedom. This splitting led us to examine the contribution of an induced octic interaction (Appendix~\ref{app:source-splitting}).

\subsection{Does the larger sextic coupling cancel the leading correction?}\label{sec:source-cancellation}
We fit the twelve Monte Carlo estimates of the critical ratio and the four derivatives at zero sextic coupling, leaving $F_0(s)$ free at each spacing (Appendix~\ref{app:source-response}). With the higher-order responses constrained by the chain measurements, we find
\begin{equation}
 S_0-S_{14.16}=11.25(11),\qquad
 -14.16\,R_6^{\rm chain}=11.263(21).
 \label{eq:slopes-measured}
\end{equation}
The uncertainty includes the variation with the volume extrapolation. Removing the chain constraints gives $S_0-S_{14.16}=11.31(38)$. A common shift of the three slopes cancels in the difference.

To determine $S_{14.16}$ itself we fit the Monte Carlo ratios to Eq.~\eqref{eq:source-joint} with a common intercept and a common coefficient of $s^4$. We find $(S_0,S_{7.08},S_{14.16})=(11.784(278),6.119(269),0.797(276))$ and $\fc=11.10001(31)$. Fixing $\fc$ to the chain estimate gives $(12.027(121),6.362(96),1.036(125))$. Both fits fail our quality cut, with $\chi^2/{\rm dof}=17.42/7$ and $18.36/8$, respectively. The uncertainties are statistical. With a free intercept we find $S_{14.16}=0.332(758)$ on the three finest lattices. Adding a common $s^4\ln^2(1/s)$ term and using all four spacings gives $S_{14.16}=-0.20\pm3.11$. The uncertainty of $3.11$ is comparable to the predicted sextic contribution of $3.06$.

We also combined 22 critical ratios from the square-lattice transfer matrix with two Monte Carlo ratios and four derivatives at zero source (Appendix~\ref{app:source-transfer}). Of 120 exploratory fits, 87 pass our cut. Their estimates of $S_{14.16}$ range from $-0.060$ to $-0.002$, small compared with the predicted $S_0=11.26$. Adding fifth-order terms to one fit changes $S_{14.16}$ from $-0.041(19)$ to $-0.005(23)$. The sign remains uncertain.

In these fits the derivative $r$ of the matched critical ratio with respect to the sextic coupling at zero source ranges from $-0.80044$ to $-0.79800$ in these fits. All 87 estimates lie below the chain value $R_6=-0.7954(15)$, including the 21 with a free intercept. The fits share data and constraints on higher derivatives. The difference is sensitive to the extrapolation on the chain as well. Allowing an $s^2$ term there gives $-0.80038(13)$ (Appendix~\ref{sec:prd-methods-sextic}).

\subsection{Comparison with square-lattice determinations}\label{sec:prd-2d-comparison}
The square-lattice Monte Carlo data of D\"urr and Kiel~\cite{DK} allow two tests at zero sextic coupling. We first fit the logarithms in the measured critical ratio. We then ask whether the matched ratios resolve the sextic contribution to the remaining slope.

\textit{Leading logarithms.} Write $\widehat\lambda=\lambda a^2$ and $\ell_\lambda=\ln\widehat\lambda$. At first order the critical ratio contains $\widehat\lambda(a_0+a_1\ell_\lambda+a_2\ell_\lambda^2)$. We fit the seven points at $\widehat\lambda\leq0.25$ in Table~II of Ref.~\cite{DK}. In Eq.~\eqref{eq:prd-critical-ratio-expansion} we vary $\fc$, $a_0$ and the coefficient $b_0$ of $\widehat\lambda^2$, fix the higher logarithms as in Table~\ref{tab:prd-critical-ratio-coefficients} and set the unknown cubic coefficients $u_0,\ldots,u_3$ to zero.

Fixing $a_2=-0.24048$ gives $a_1=1.584(64)$, compared with $1.59034$. Fixing $a_1=1.59034$ gives $a_2=-0.240(12)$, compared with $-0.24048$. Each fit has $\chi^2\simeq2.9$ for three degrees of freedom. The relative widths of $4\%$ and $5\%$ depend on fixing the other coefficient. Fitting both gives $a_1=0.97(75)$ and $a_2=-0.36(14)$ with correlation $0.996$ and $\chi^2=2.22$ for two degrees of freedom. The combination uncorrelated with $a_2$ in this fit is $a_1-5.326a_2=2.865(64)$, compared with $2.871$ from matching. The multiplier is the fitted covariance of $a_1$ and $a_2$ divided by the variance of $a_2$. Thus the two separate fits measure essentially the same combination.

The precision depends on the higher orders. Allowing the nonlogarithmic cubic coefficient $u_0$ to vary gives $1.66(18)$ and $-0.254(28)$ in the separate fits. With both logarithms and $u_0$ free, the same combination becomes $1.92(70)$ with one residual degree of freedom. The combination uncorrelated with $a_2$ changes to $a_1-6.498a_2=3.23(18)$, compared with $3.15$ from matching. Its relative width is about $6\%$.

If instead we fit all eleven points with only $\widehat\lambda^2\ell_\lambda^2$ beyond first order and vary all five coefficients, we find $\fc=11.1093(12)$ with $\chi^2=3.04$ for six degrees of freedom. The fitted coefficients $a_1=1.069(3)$ and $a_2=-0.3870(19)$ are far from their predicted values. The leading logarithms can thus absorb omitted terms while giving an apparently good fit and a higher intercept.

\textit{Residual slope.} We form the matched ratio of Eq.~\eqref{eq:prd-2d-matched-slope} and subtract $\rho_{\rm square}s^2+s^4[c_3\ln^3(1/s)+c_4\ln^4(1/s)]$. With $c_3,c_4$ from Appendix~\ref{sec:prd-square-logs} and a free intercept we obtain $11.0986(13)$ for first-order matching on up to eleven points and $11.0991(13)$ for nonlinear matching on up to eight (Table~\ref{tab:prd-square-fits}). Fitting the slope with nonlinear matching gives $\rho_{\rm square}=9.9(4.8)$ and $\fc=11.0995(34)$.

How much does the chain measurement of $R_6$ affect this extrapolation? At the reference coupling $f\simeq11.10$ the prediction $\rho_{\rm square}=8.1987-3.8503R_6$ gives $11.2613$ for $R_6=-0.7954$. As a sensitivity test we omit only the $R_6$ term in the slope, keep the logarithms fixed and repeat the nonlinear fits to the same data, including fit selection and weighting. The intercept rises by $0.00267$ to $11.1018(14)$. Fixing the slope to $11.2613$ reduces the fit width of $\fc$ by a factor of $2.7$ relative to fitting the slope. The two imposed slopes differ by $3.06$, less than the fitted width of $4.8$. The published Monte Carlo data cannot distinguish the two slopes.

For the six transfer-matrix ratios at zero source the slope depends on the higher orders. With the same remainders as for the Monte Carlo data, the five accepted fits with a free slope give $\rho_{\rm square}$ between $11.65$ and $11.98$. Including the higher logarithms in Eq.~\eqref{eq:source-higher} gives $11.258(68)$ (Appendix~\ref{app:source-transfer}). These logarithms use the sextic response measured on the chain.

\begin{figure}[htbp]
\centering
\includegraphics[width=.86\linewidth]{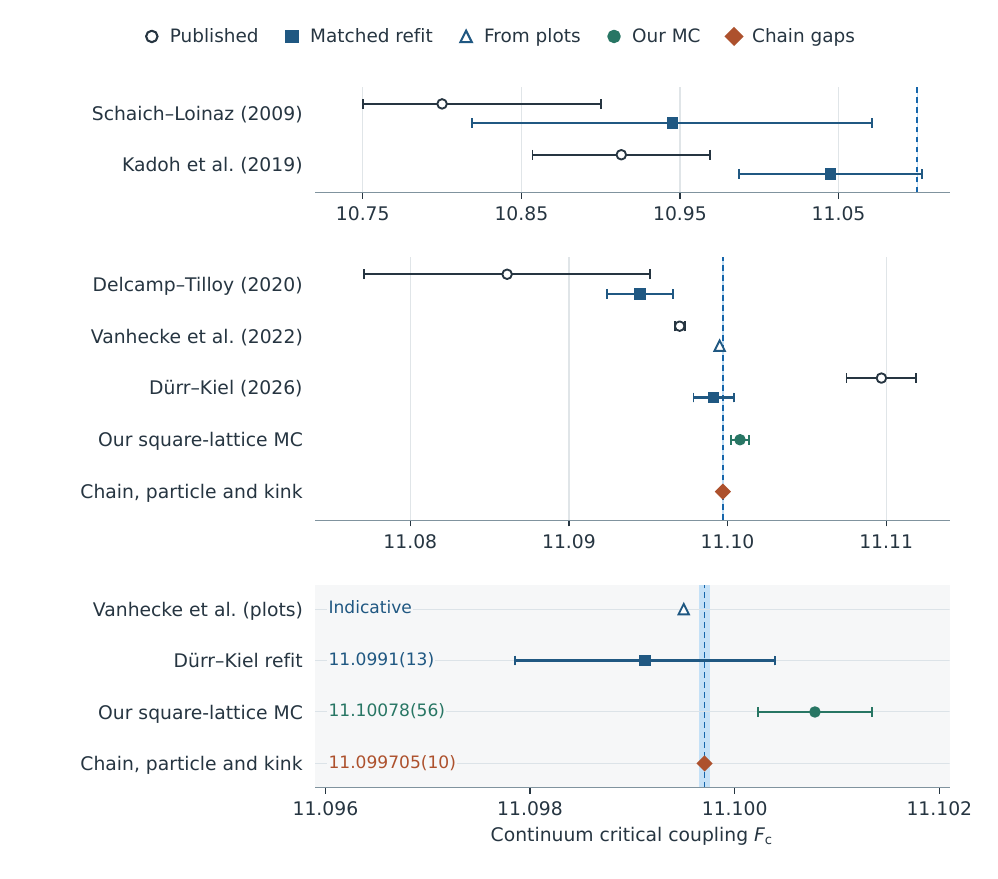}
\caption{Continuum critical coupling in two dimensions. The diamond shows our fit to the particle and kink gaps. The blue band gives our recommendation $\fc=11.099\,70(5)$ (Table~\ref{tab:scope}). The filled circle uses our four square-lattice Monte Carlo measurements. Its width includes the variation with the volume extrapolation. Open circles show published estimates~\cite{DK,VVA,Schaich,Kadoh,DT}. Filled squares show our refits with nonlinear matching. Bars and parentheses on our fits give conditional widths. The width of the gap fit is smaller than the diamond. The triangle indicates a fit to points reconstructed from the plots of Vanhecke \textit{et al.}~\cite{VVA}. We omit its bar because we cannot quantify the reconstruction error or the effect of finite bond dimension. The bottom panel enlarges the region around the chain estimate.}
\label{fig:prd-chain-comparison}
\end{figure}

Refitting the Monte Carlo data of D\"urr and Kiel~\cite{DK} alone reduces the difference from the published tensor-network estimate of Vanhecke \textit{et al.}~\cite{VVA} from $0.01272$ to $0.00214$ [Fig.~\ref{fig:prd-chain-comparison}]. The comparison keeps the published tensor-network value $11.09698(31)$ fixed.

Our fit to points reconstructed from the plots of Ref.~\cite{VVA} gives $11.09950(48)$, with a width conditional on the reconstruction. Only two of the four observables pass the authors' extrapolation check. Even with their form of the critical line, fitting our own splines gives $11.09459$, compared with $11.09713$ inferred from the plotted abscissae (Appendix~\ref{sec:prd-vanhecke-refit}). The reconstructed points are compatible with the chain result. They do not establish why the published tensor-network estimate lies lower.

Our Monte Carlo ratios at zero source exceed those of D\"urr and Kiel at all four common spacings. The weighted mean difference is $0.00145(48)$ before matching and $0.00156(51)$ afterwards. Treating the volume uncertainties as fully correlated gives $0.00158(64)$ after matching. The offset persists on omitting any one spacing, but its size depends on the volume extrapolation (Appendix~\ref{sec:prd-square-fit-checks}). Its origin remains unresolved.

Extrapolating our four Monte Carlo points to the continuum gives $11.10078(56)$, about $1.9$ fit widths above the chain estimate. The width includes the variation with the volume extrapolation and the fit form. Using only statistical errors as inputs gives $11.10074(31)$ after repeating the fit selection. Replacing the four finest points of Ref.~\cite{DK} by ours gives $11.10076(45)$.

To see which points determine the offset, we apply the same four-point Monte Carlo weights to the matched transfer-matrix ratios. This gives $11.10017$, still $0.00046$ above the unrounded chain estimate. With the transfer-matrix widths, none of the four fixed-slope fits to these four points passes our cut. Of the $0.000616$ difference between Monte Carlo and the transfer matrix at common weights, $0.000521$ comes from the finest spacing, $\widehat\lambda=0.01$. Omitting the largest box there gives $11.10065(83)$ from Monte Carlo. We cannot separate a statistical fluctuation from a residual volume effect at this spacing. The transfer-matrix and chain estimates may share a bias because both use gap zeros.

Appendix~\ref{sec:prd-square-fit-checks} gives our refits of the other three data sets~\cite{DT,Schaich,Kadoh} in Fig.~\ref{fig:prd-chain-comparison}.

\FloatBarrier
\section{Conclusions}\label{sec:scalars-conclusions}
In the three-dimensional two-component model, changing the lattice Laplacian at fixed volume tests the difference of the linear corrections to the pseudocritical masses. The measured slope agrees with the three-loop calculation to within a few percent. The finer lattices also reveal the curvature missed by a linear extrapolation of the coarser data. Our result, $10^6r_{\rm c}/u^2=1902(5)$, agrees with the earlier continuum estimate of Pelissetto and Vicari~\cite{PV}.

For the three-dimensional one-component model the two actions give slopes of opposite sign. The lattice corrections and new measurements together reduce the difference between the two extrapolations from $0.592$ to $0.012$. With both volume amplitudes expanded through cubic order, our 31 measurements alone give $\lambda^2/r_{\rm c}=18.46(1)$.

Our ten-loop resummations give $r_{\rm c}/u^2\simeq0.001\,904\,0$ and $\lambda^2/r_{\rm c}\simeq18.455$, respectively, without lattice input. The agreement with the lattice results does not establish an improvement in accuracy over the seven-loop estimates of Pelissetto and Vicari~\cite{PV}.

In two dimensions the particle and kink gaps on the improved chain give $\lambda/\mu^2=11.099\,70(5)$. Including the calculated lattice corrections in the analysis of the Monte Carlo data of D\"urr and Kiel~\cite{DK} reduces the discrepancy with the published tensor-network estimate of Vanhecke \textit{et al.}~\cite{VVA} by a factor of six. The plots of Ref.~\cite{VVA} do not suffice to explain the remaining difference. Our own square-lattice Monte Carlo ratios lie above those of Ref.~\cite{DK} at all four common spacings.

The published Monte Carlo data alone do not resolve the sextic contribution to the leading correction. By varying the sextic coupling on the square lattice we measure a decrease of $11.25(11)$ in the slope, consistent with the prediction $11.263(21)$ from the chain. Our exploratory transfer-matrix fits leave the sign of the residual slope uncertain.

\begin{table}[!htb]
\centering
\caption{Critical couplings from our measurements. The parentheses give the uncertainties we recommend for applications under the assumptions in the last column (Sec.~\ref{sec:prd-fit-average}). The third column gives the conditional fit width. In three dimensions $r_{\rm c}$ is in $\overline{\rm MS}$ at $\bar\mu=u/3$ and $\lambda=u/6$. The two-dimensional result uses the gap zeros on the improved chain.}
\label{tab:scope}
{\small
\setlength{\tabcolsep}{4pt}
\begin{tabular*}{\linewidth}{@{\extracolsep{\fill}}lllp{.365\linewidth}@{}}\toprule
Critical quantity & Recommendation & Fit width & Basis for the uncertainty\\\midrule
3D, $N=2$, $10^6r_{\rm c}/u^2$ & $1902(5)$ & $2.51$ & Monte Carlo chain resampling\\[3pt]
3D, $N=1$, $\lambda^2/r_{\rm c}$ & $18.46(1)$ & $0.0040$ & Volume amplitudes through cubic order. Each of two extra bulk terms is bounded by $|R_{\rm c}|$ at $x=1.5625$\\[3pt]
2D, $N=1$, $\lambda/\mu^2$ & $11.099\,70(5)$ & $0.000010$ & Assumed bias of at most $34\times10^{-6}$ in each gap zero\\\bottomrule
\end{tabular*}}
\end{table}

\Needspace{6\baselineskip}
\noindent
For the two-component model, resampling the Monte Carlo chains gives an RMS displacement of $5.05$ in $10^6r_{\rm c}/u^2$, compared with at most $3.86$ in 48 tests with simulated data (Appendix~\ref{app:prd-o2-fit-details}). The largest RMS errors under the assumptions in Table~\ref{tab:scope} are $0.00962$ for the three-dimensional one-component model and $0.000049$ for the improved chain (Appendices~\ref{app:prd-n1-fit-details} and~\ref{sec:prd-chain-gap}).

We repeated each analysis with equal weights, without the $\chi^2$ cut, omitting each spacing in turn, or omitting the two coarsest spacings together. The largest absolute shifts, in the order of Table~\ref{tab:scope}, were $3.19$, $0.0122$ and $0.0000044$. The shift of $0.0122$ occurs when we omit the two coarsest spacings. The fit width then increases from $0.0040$ to $0.0128$. Depending on the input curve, shifts at least this large in magnitude occur in $21$--$39\%$ of simulated samples (Appendix~\ref{app:prd-n1-fit-details}).

Including fit widths, the wider variations in the appendices span $1895$--$1912$ for $10^6r_{\rm c}/u^2$ (Table~\ref{tab:o2-sensitivity}), $18.442$--$18.542$ for $\lambda^2/r_{\rm c}$ (Table~\ref{tab:n1-sensitivity}) and $11.099\,62$--$11.099\,77$ for the gap analysis (Table~\ref{tab:gap-stability}). A bias common to the matching prescriptions could escape these tests.

We propagate the uncertainties in Table~\ref{tab:scope} about the unrounded central values. For a dilute Bose gas we find $K_\mu=387.99(36)$ for the nonlogarithmic second-order coefficient in the critical chemical potential (Appendix~\ref{app:prd-o2-bose}). At the endpoint of the first-order line in the one-component model we find $r_{\rm c}/u^2=0.001\,504\,79(82)$, $1.32\%$ below the value used by Gould~\cite{Gould}. For the thermal Ising transition in Sachdev's effective theory~\cite{Sachdev}, the critical Ginzburg parameter is $\mathcal G_{\rm c}=6\fc=66.5982(3)$.

Sun~\cite{Sun} used the same 13-site Laplacian for $O(4)$ as for $O(1)$ in three dimensions. Since the integrals in Eq.~\eqref{eq:prd-leading} are independent of $N$, we could test the predicted linear dependence on $a$ against the $O(4)$ data without evaluating new loop integrals. In two dimensions, the $O(2)$ theory describes the Berezinskii--Kosterlitz--Thouless transition of a weakly interacting Bose gas~\cite{PRS}. Applying our method to its critical chemical potential would require separating lattice-spacing effects from logarithmic finite-size corrections.
\FloatBarrier
\Needspace{10\baselineskip}
\vspace{-0.25\baselineskip}
\section*{Data and code}
Version 1.1 of the analysis archive~\cite{AnalysisArchive} includes the 38 two-component and 31 one-component pseudocritical masses used in our three-dimensional bulk fits. The file \texttt{bulk\_inputs.json} gives the unrounded values and their widths. The simulation tables list the lattice sizes, numbers of chains and measurements, thermalization cuts, updates and integrated autocorrelation times for all three Monte Carlo calculations.

The archive script \texttt{reproduce.py} repeats the fits, the chain bootstrap and the uncertainty tests. The option \texttt{-{}-full} also repeats the 48 recovery tests for the two-component model and the ten-loop resummations. The archive contains reweighting sums for each chain used in the bootstrap, 546 signed particle and kink energies and the chain responses at each spacing. It omits Monte Carlo time series and matrix product states.

The ancillary files on arXiv reproduce the comparison in Table~\ref{tab:scope}, the sensitivity tests for the bulk and volume expansions, and the alternative extrapolations in bond dimension. They include the fixed-volume checks in Secs.~\ref{sec:prd-o2-bulk} and~\ref{sec:prd-n1-volume}, the transfer-matrix fits in Appendix~\ref{app:source-transfer} and the script \texttt{comparisons.py} for Figs.~\ref{fig:vols}, \ref{fig:n1}(d) and~\ref{fig:prd-chain-comparison}. Two tables give the individual contributions to each predicted mass in the highest-weight fits of Secs.~\ref{sec:prd-o2-bulk} and~\ref{sec:prd-n1-bulk}. The matching checks reproduce the finite cubic conversion and five subtracted projections from stored sums and regenerate the projections at one regulator mass. The fits start from tabulated matching coefficients. The scripts do not recalculate all the three-dimensional lattice integrals.

\Needspace{9\baselineskip}
\vspace{-0.25\baselineskip}
\section*{Acknowledgments}
I thank Guy Moore for looking through his records and for suggesting a bootstrap check.
I also thank the organizers and participants of the workshop ``Frontiers of Quantum Computing and Classical Tensor Networks for Gauge Theories'' (QCTN-Gauge2026) for discussions.
Computations used the Heian cluster at the Yukawa Institute for Theoretical Physics and an Apple M2 Ultra Mac Studio. I used the Julia packages MPSKit.jl~\cite{MPSKit} and TensorKit.jl~\cite{TensorKit} for the $\phi^4$ chain calculations. This work was supported in part by JST PRESTO Grant Number JPMJPR23F3. Codex (OpenAI) and Claude (Anthropic) assisted with derivations, simulations, data analysis and writing.

\FloatBarrier
\appendix

\section{Matching and extrapolation details for three-dimensional \texorpdfstring{$\phi^4$}{φ⁴} theory}\label{app:prd-coeff}
We derive the coefficients in the spacing expansion of the pseudocritical mass $R_*$ [Eq.~\eqref{eq:prd-expand}]. The fixed-volume difference in Eq.~\eqref{eq:prd-pred} requires only the linear coefficient $M_\sigma$ for each improved action. We suppress the stencil index $\sigma$ when treating one action at a time. The extrapolation of the individual pseudocritical masses also uses {the quadratic term and logarithms at cubic and fourth order.} We then treat the additional dispersion correction for the one-component nearest-neighbor action, describe the bulk fits for that theory, and convert the continuum estimates for both theories to our conventions.

\subsection{Mass matching for the improved actions}
\textit{Linear coefficient.} We match the inverse propagators at zero momentum, subtracting the continuum value from the lattice value. Both calculations use the same positive regulator mass $m$, which we take to zero only after subtraction. For the lattice kinetic operator $K$ defined by the sum over axes in Eq.~\eqref{eq:prd-kinetic}, we use the following loop integrals in lattice units,
\begin{align}
 P_k&=[K(k)+m^2]^{-1},\quad T=\int_k P_k,\quad
 B_k=\int_q P_qP_{k+q},\quad S_k=\int_q P_qB_{k+q},\\
 H&=\int_k P_k^2(S_k-S_0),\qquad J=\int_kP_k B_k^2 .
\end{align}
For physical momentum $p$ the first Brillouin zone is $-\pi/a\le p_i<\pi/a$ in each direction. Thus with $k=ap$ we write $\int_k=\int_{[-\pi,\pi)^3}d^3k/(2\pi)^3$, and similarly for $q$. For the continuum integrals we set $K(k)=k^2$ and use dimensional regularization. We abbreviate the index factors as $t=N+2$ and $w=N+8$. The one-loop constants are $T_0=\Sigma/(4\pi)=T_{\rm lat}(0)$ and $b=\xi/(4\pi)=\lim_{m\to0}(B_{0,\rm lat}-B_{0,\rm cont})$~\cite{AM}.

At three loops a lattice--continuum difference can still contain a contribution in which only some of the loop momenta are small. Expanding the lower-order coupling and mass conversions gives the subtractions needed to form two finite integrals,
\begin{align}
 h_*&=\lim_{m\to0}[H_{\rm lat}-H_{\rm cont}+bS_{0,\rm lat}],\\
 j_*&=\lim_{m\to0}[J_{\rm lat}-J_{\rm cont}-2bS_{0,\rm lat}].
\end{align}
The terms proportional to $bS_{0,\rm lat}$ remove these low-momentum contributions. To see how the integrals enter the bare mass $r_0$, recall that $g/4$ multiplies $(\boldsymbol{\varphi}^2)^2$ for the canonical field in Eq.~\eqref{eq:prd-lattice-action}. At fixed inverse susceptibility the bare mass is
\begin{equation}
 r_0=m^2-tgT+2tg^2S_0-g^3(2t^2H+2twJ)+\cdots .
\end{equation}
The index factors follow from the three pairings at each $O(N)$ quartic vertex. We now express the canonical lattice coupling and mass factor in terms of the matched spacing $x$ using $g=x+wb x^2+h_3 x^3+\cdots$ and $Z=Z_r/Z_\phi=1+tb x+z_2 x^2+\cdots$. The coefficient of $x$ in the resulting expansion of $R_*$ is
\begin{equation}
 M=6t^2b^2 T_0-2t^2 h_*-2tw j_*+tT_0(z_2-h_3).
 \label{eq:prd-leading}
\end{equation}
The two-loop conversion factor $t(z_2-h_3)$ multiplies the linearly divergent tadpole $T_0$. The resulting term contributes to $M$ at the same order as the three-loop integrals. Canonically normalizing the kinetic term divides the quartic coefficient by $Z_\phi^2$ and the quadratic coefficient by $Z_\phi$. With $K_0=4\pi$ and $Z_\phi=1+\zeta_2x^2$ through two loops, Eqs.~(B8)--(B16) of Arnold and Moore~\cite{AM} then give
\begin{align}
 \zeta_2&=2t C_2/K_0^2,\qquad z_2=t^2b^2-6t C_1/K_0^2-\zeta_2,\\
 h_3&=(N^2+6N+20)b^2-4(5N+22)C_1/K_0^2-2\zeta_2 .
\end{align}
Here $C_1$ and $C_2$ are the finite parts of the two-loop four-point vertex and kinetic term, respectively, defined by the subtracted integrals in Appendix~B of Ref.~\cite{AM}. For the original fixed-volume prediction we use their published constants for the 13-site action and evaluate the same integrals with the kinetic operator $K_{19}$ of the 19-site action. Table~\ref{tab:prd-leading-input} lists the lattice integrals and conversion coefficients used to calculate $M$ in Eq.~\eqref{eq:prd-leading}. The three-loop terms alone give the larger slope for the 19-site action. The conversion term reverses the ordering.

\begin{table}[htbp]
\centering
\caption{Lattice integrals and conversion coefficients for the $N=2$ pseudocritical mass difference at fixed volume. The last column follows from the two-loop conversions above.}
\label{tab:prd-leading-input}
\begin{tabular}{lrrrrrrr}\toprule
Sites & $T_0$ & $b$ & $10^4h_*$ & $10^4j_*$ & $C_1$ & $C_2$ & $z_2-h_3$\\\midrule
13 & 0.219\,027\,75 & $-0.006\,656\,42$ & 1.035\,825 & $-0.671\,521$ & 0.055\,061\,2 & 0.033\,441\,6 & 0.037\,070\,64\\
19 & 0.209\,346\,97 & $-0.009\,906\,34$ & 0.757\,668 & $-1.257\,393$ & 0.013\,550\,1 & 0.028\,965\,4 & 0.008\,428\,62\\\bottomrule
\end{tabular}
\end{table}
For the bulk fits we reevaluated $C_1$ and $C_2$ for the 13-site action, obtaining $0.055\,062\,13$ and $0.033\,441\,70$, respectively. This changes $M_{13}$ from $0.035\,467\,2$ in the fixed-volume comparison to $0.035\,467\,7$. Using the original slope instead changes $r_{\rm c}/u^2$ by less than $3\times10^{-9}$. As a check, independent sums at nonzero regulator mass, extrapolated to $m=0$, give $M=0.035\,463$ for the 13-site action and $0.016\,664$ for the 19-site action.

\begin{table}[htbp]
\caption{Spacing expansion of the two-component pseudocritical mass $R_*=36r_*/u^2$ in $x=ua/6$. The first two numerical columns separate the first three terms of Eq.~\eqref{eq:prd-leading} from the conversion term $tT_0(z_2-h_3)$. Their sum gives the predicted $M$ for the fixed-volume test. We calculated $A$, $d$ and $e$ after measuring the pseudocritical mass difference. The coefficient $d$ of the single logarithm is quoted for $uL=144$.}
\label{tab:coeff}
\centering\begin{tabular}{lrrrrrr}\toprule
Stencil & First three terms & $tT_0(z_2-h_3)$ & $M$ & $A$ & $d$ & $e$\\\midrule
13 sites & 0.002\,989\,2 & 0.032\,478\,0 & 0.035\,467\,2 & 0.00807 & 0.01282 & $-0.00223$\\
19 sites & 0.009\,606\,9 & 0.007\,058\,0 & 0.016\,664\,9 & 0.00368 & 0.00527 & $-0.00068$\\\bottomrule
\end{tabular}
\end{table}

\textit{Quadratic coefficient.} To determine $A$ for each action we need the next order of the additive mass matching. We normal order the quartic vertices at a positive regulator mass $m$ in lattice units, removing the tadpole at each vertex. In either regulator the remaining inverse propagator at zero momentum is $m^2-2t g^2 S_0+g^3Y-g^4 X$ through fourth order, with the coupling appropriate to that regulator. Here $Y=2twJ+2t^2(H+B_0S_0)$. The term $B_0S_0$ restores the part of $S_k$ subtracted in the definition of $H$.

There are six four-vertex graphs in $X$. We label each by the number of lines joining each pair of vertices. Thus $I_{abcdef}$ denotes the integral of $G_{12}^aG_{13}^bG_{14}^cG_{23}^dG_{24}^eG_{34}^f$, where $G_{ij}=G(y_i-y_j)$ and $G$ is the position-space propagator obtained by Fourier transformation of $P_k$. One vertex is fixed at the origin and the other three are integrated or summed over. At zero external momentum we obtain
\begin{equation}
 \begin{aligned}
 X={}&4t(5N+22)(I_{012211}+I_{111112})+
 2t(N^2+6N+20) I_{102202}\\
 &+12t^2 I_{201103}+2t^2w I_{110122}+2t^3 I_{002311}.
 \end{aligned}
 \label{eq:prd-four-graphs}
\end{equation}
For $N=1$ the six Wick multiplicities are $324,324,162,108,162,54$. For general $N$ the three Kronecker-delta pairings at each vertex give the factors displayed in Eq.~\eqref{eq:prd-four-graphs}.

To subtract contributions already matched at lower orders, expand the continuum regulator mass squared as $m^2+a_2g^2+a_3g^3+a_4g^4$, and the continuum quartic coupling as $g-wbg^2+u_3g^3$, where $u_3=2w^2b^2-h_3$. Equating the continuum inverse propagator to $(1+\zeta_2g^2)$ times the lattice one gives, with subscripts $c,L$ for the continuum and lattice regulators, respectively, and $S=S_0$,
\begin{align}
 a_2&=2t(S_c-S_L)+\zeta_2m^2,\qquad
 a_3=Y_L-Y_c-4twb S_c,\\
 a_4&=X_c-X_L-2t\zeta_2 S_L+2t(w^2b^2+2u_3)S_c
       +2t a_2\partial_{m^2}S_c+3wbY_c .
\end{align}
All continuum integrals here use the same $\overline{\rm MS}$ subtraction, so $S_c=[\ln(\mu_{\rm reg}/3m)+1/2]/K_0^2$, where $\mu_{\rm reg}$ is the $\overline{\rm MS}$ scale in lattice units. Undoing normal ordering adds the continuum tadpole $t(g-wbg^2+u_3g^3)\sqrt{m^2+a_2g^2+\cdots}/K_0$ to the mass parameter. Thus the finite fourth-order additive matching coefficient is
\begin{equation}
 e_4=\lim_{m\to0}\left[a_4+\frac{t(a_3-wb a_2)}{2mK_0}\right].
\end{equation}
At third order the same expansion gives $e_3=\lim_{m\to0}[a_3+t u_3 m/K_0+t a_2/(2mK_0)+t\alpha_2(T-T_0)]$, where $\alpha_2=t(w+t)b^2-z_2$. Write $k_0=[C_3+\ln(6/\mu_{\rm reg})]/K_0^2$, with $C_3$ the finite part of the lattice sunset in Ref.~\cite{AM}. Expanding the bare mass conversion in $x$ gives the quadratic coefficient for the polynomial conversion,
\begin{equation}
 \begin{aligned}
 A_{\rm polynomial}={}&T_0\{b^3t^3(t-w)+bt^2h_3+bt(w-2t)z_2\}\\
 &+2b^2k_0tw^2-3bwe_3+4k_0h_3t-e_4 .
 \end{aligned}
 \label{eq:prd-quadratic-polynomial}
\end{equation}
The simulation implements the two-loop conversion through separate coefficients of the kinetic, mass, and quartic terms. This distinction matters at the order of $A$. Canonical normalization gives $g=u_0/(6Z_\phi^2)$ and $Z=Z_r/Z_\phi$. For $Z_\phi=1+\zeta_2x^2$, expanding the ratios generates the additional terms $-2wb\zeta_2 x^4$ in $g$ and $-tb\zeta_2 x^3$ in $Z$ relative to the two-loop polynomials. Inverting the mass relation with the tadpole subtraction gives
\begin{equation}
 A_{\rm sim}-A_{\rm polynomial}=tT_0(2w-t)b\zeta_2 .\label{eq:prd-quadratic-conversion}
\end{equation}
For the two-component 13- and 19-site actions the corrections are $-0.000\,158$ and $-0.000\,195$. Varying the regulator-mass extrapolation gives $A=0.008\,012$--$0.008\,078$ and $0.003\,631$--$0.003\,736$, respectively.

\textit{Double logarithm at cubic order.} At order $x^3$ we must also track the mixing of new operators into the mass and quartic terms. The one-loop expansion generates a sextic potential and four-field operators with two derivatives. Let $X$ now denote the Hessian of the scalar potential. We define the one-loop coefficients $c$ and $l$ by the local terms $a^3[c\,{\rm tr}(X^3)/6-l\,{\rm tr}(\partial X)^2/4]$. A field redefinition removes one derivative combination. For $N\ge2$ a term proportional to $(\boldsymbol\phi\cdot\partial\boldsymbol\phi)^2$ remains. With $B=2t/(4\pi)^2$, $G=96(N+4)/(4\pi)^2$, and $g_\beta=4(13N+44)/[3(4\pi)^2]$, the canonically normalized couplings at renormalization scale $Q$ obey
\begin{align}
 \frac{d m_R^2}{d\ln Q}&=B g_R^2+J_v v g_R^2-\tfrac43 B\beta g_R m_R^2+b_2\beta g_R^3,\qquad
 \frac{dg_R}{d\ln Q}=Gv g_R-g_\beta\beta g_R^2 .
 \label{eq:prd-mixing-rg}
\end{align}
Here the potential is $m_R^2\boldsymbol\phi^2/2+g_R(\boldsymbol\phi^2)^2/4+v(\boldsymbol\phi^2)^3$, and $\beta/2$ multiplies $(\boldsymbol\phi\cdot\partial\boldsymbol\phi)^2$. The equations retain the terms needed to first order in $v,\beta$. At $Q=2/a$, $v=H_3 x^3$ and $\lambda\beta=\beta_3 x^3$. At leading order the running mass there is $S=m_R^2/\lambda^2=R_0+B\ln(1/x)$. Inserting it in the one-loop matching polynomials $P_3 S^2$ (mass) and $V_3 S$ (quartic), and integrating Eq.~\eqref{eq:prd-mixing-rg} down to $Q=2\lambda$, gives the double logarithm
\begin{align}
 e&=B^2(-P_3+2V_3)-BG H_3+B(g_\beta-2B/3)\beta_3,\label{eq:prd-double-log}\\
 P_3&=tc,\quad V_3=2wc+8l,\quad H_3=(N+26)c/6+2l,\quad \beta_3=-2tl .
\end{align}
For the 13-site action $(c,l)=(0.002\,181\,406,0.000\,998\,206)$. For the 19-site action the pair is $(0.000\,458\,574,0.000\,583\,985)$.

\textit{Single logarithm at cubic order.} The coefficient of $x^3\ln x$ depends on the box size because changing the quartic coupling at fixed $L$ changes $uL$. Let $R_0$ be the continuum pseudocritical mass in units of $\lambda^2$ at the chosen Binder ratio and $R_0'=dR_0/d\ln(uL)$. The response of the pseudocritical mass to a fractional change of the quartic coupling is $\Omega=2R_0-B+R_0'$. The three terms account for the choice of units, the subtraction scale, and the change in $uL$, respectively.

The single logarithm also depends on finite matching terms. At $2/a$ write the cubic corrections to the dimensionless mass and quartic coupling as $x^3(A_{30}+A_{31}S+P_3 S^2)$ and $x^3(U_{30}+V_3 S)$, with $S$ the running mass in units of $\lambda^2$ at that scale. Evolving to $u/3$ and imposing the Binder condition at fixed volume gives
\begin{equation}
 \begin{aligned}
 d={}&-\Omega(BV_3-GH_3+g_\beta\beta_3)
      +2B R_0(P_3-V_3)-J_vH_3 \\
    &+\tfrac43 B\beta_3 R_0+B(A_{31}-2U_{30})-b_2\beta_3 .
 \end{aligned}
 \label{eq:prd-single-log}
\end{equation}
After subtraction of subdivergences, two triangle integrals contribute to the four-loop coefficients $J_v$ and $b_2$ in Eq.~\eqref{eq:prd-mixing-rg}. The numbers of propagators on their three sides are $(1,2,3)$ and $(2,2,2)$. For one sextic and two quartic vertices the two contributions to $J_v$ are $-288t(N+4)/K_0^4$ and $-3\pi^2t(N+4)w/K_0^4$, respectively. Their sum gives $J_v=-0.562\,147$ at $N=2$.

With one derivative vertex and three quartic vertices, a momentum squared in the numerator can cancel a propagator. The same two triangles give $48(N+2)(N+4)/K_0^4$ and $(N+2)^2(2N+13)/(512\pi^2)$, respectively. Their sum is $b_2$.

For $N=2$ let $r_1=r_0+4gT_0$. Before eliminating derivative operators, normalize the effective field by the kinetic term at $r_1=0$. Denote by $\alpha_3$ and $u_4$ the coefficients of $g^3r_1$ in the matched mass squared and of $g^4$ at $r_1=0$ in the matched quartic coupling, in lattice units. Let $k_1$ be the coefficient of $m^2$ in the small-$m$ expansion of the lattice sunset $S_L$ at zero momentum. Expanding the ratios used in the simulation at $Qa=2$ gives
\[
 A_{31}-2U_{30}=\alpha_3-2u_4+5808b^3+3872bk_1-128b\zeta_2-32Bc(C_3+\ln3).
\]
Matching the two- and four-point functions gives $10^3(\alpha_3,u_4,k_1)=(-1.368,-0.388,-1.179)$ and $(-1.584,-10.012,-0.552)$ for 13 and 19 sites. Matching at $Qa=6$ and evolving back to $Qa=2$ changes $B(A_{31}-2U_{30})$ by less than $10^{-8}$ for either action.

The resulting contribution is $B(A_{31}-2U_{30})=0.001\,453$ and $0.001\,813$ on the 13- and 19-site lattices. Table~\ref{tab:coeff} gives the sums at $uL=144$. At $uL=288$, 576 and 1152 the resulting $d_{13}$ are 0.012\,786, 0.012\,778 and 0.012\,778. The corresponding $d_{19}$ are 0.005\,257, 0.005\,255 and 0.005\,254. The analysis files give the unrounded coefficients and the quantities used to calculate them~\cite{AnalysisArchive}. The constant $c_\sigma$ in Eq.~\eqref{eq:prd-expand} remains a fit parameter.

{
\textit{Fourth-order logarithms in the bulk critical mass of the two-component model.}
For the two improved Laplacians the coefficients in Eq.~\eqref{eq:o2-bulk-fourth} are
\begin{align}
 r_{42,13}&=0.001\,765\,44+0.033\,727\,01\,R_{\rm c},
 &r_{43,13}&=-\frac{8279}{1890}B^3=-0.000\,569\,543\,4,\notag\\
 r_{42,19}&=0.001\,266\,28,
 &r_{43,19}&=0,\qquad B=\frac{8}{(4\pi)^2}.
 \label{eq:o2-fourth-coeff}
\end{align}
Here $R_{\rm c}$ is the continuum critical mass in units of $\lambda^2$. We give the derivation for the infinite-volume critical surface. At finite $L$ the response of a pseudocritical mass can also depend on the box and on the definition of the Binder ratio.

Use units of $\lambda$ and put $\rho=\boldsymbol\phi^2$, $D_\partial=(\boldsymbol\phi\cdot\partial_\mu\boldsymbol\phi)^2$ and $S=R_{\rm c}-BL_x$ with $L_x=\ln x$. The scalar part of the tree-level dispersion correction is $-h a^4(p^2)^3$ with $h=1/210$ or $0$ for the 13-site or 19-site Laplacian. Up to total derivatives and the equation of motion $\Delta\boldsymbol\phi=(S+\rho)\boldsymbol\phi$ with $\Delta=\partial_\mu\partial_\mu$, its contribution after removing $x^4$ is
\begin{equation*}
 -\frac h2(\partial_\mu\Delta\boldsymbol\phi)^2
 \simeq \frac h2\rho(S+\rho)^3-2h\rho D_\partial .
\end{equation*}
In the two-component model, $\rho D_\partial$ is an independent operator. In the fourth-order correction to the Lagrangian write the coefficients of $\rho/2,\rho^2/4,\rho^3,D_\partial/2,\rho^4,\rho D_\partial/2$ as $m_4,u_4,v_4,\beta_4,w_4,\gamma_4$. At $Q=2/a$ the terms needed for two or more logarithms are
\begin{align*}
 m_4&=hS^3+a_m S^2+O(S), &u_4&=6hS^2+a_u S+O(1),\\
 v_4&=3hS/2+a_v,&\beta_4&=a_\beta,\qquad w_4=h/2,\qquad\gamma_4=-4h .
\end{align*}
The omitted terms are polynomials of the indicated maximum degree in $S$.

With $q=\ln(Qa/2)$ and $s_q=S+Bq$, the extension of Eq.~\eqref{eq:prd-mixing-rg} needed here is
\begin{align*}
 \dot v_4&=N_8w_4+V\gamma_4,\qquad \dot\beta_4=D\gamma_4,\\
 \dot u_4&=Gv_4-g_\beta\beta_4+I_8w_4+(H+F_\gamma s_q)\gamma_4,\\
 \dot m_4&=2Bu_4+J_v v_4+(b_2-\tfrac43Bs_q)\beta_4+E s_q\gamma_4+\text{constant}.
\end{align*}
Dots denote derivatives with respect to $q$. The last constant is independent of $S$ and contributes at most one logarithm. The couplings $w_4$ and $\gamma_4$ are constant at this order. With $K_0=4\pi$, the additional mixing coefficients after normalizing the field are
\begin{align*}
 K_0^2(N_8,V,D,F_\gamma)&=(384,-104/3,64/3,-128/3),\\
 K_0^4 I_8&=-110592-5760\pi^2,\\
 K_0^4(H,E)&=(11296+624\pi^2,656+64\pi^2).
\end{align*}
At $q=L_x$ the critical mass shift through the double logarithm is the part of $-m_4+(2R_{\rm c}-B)u_4$ of degree at least two in $L_x$. The responses to the remaining interactions multiply polynomials of degree at most one. Integrating gives
\begin{align}
 r_{43}&=-\frac{8279}{9}h B^3,\notag\\
 r_{42}&=-3r_{43}R_{\rm c}/B+B^2\left[\mathcal A+
 \frac{h}{K_0^2}\left(\frac{164012}{9}+\frac{7415}{3}\pi^2\right)\right],
 \label{eq:o2-log-projection}
\end{align}
where $\mathcal A=-a_m+2a_u-72a_v+11a_\beta$. There is no fourth power of $L_x$. The 19-site action has a nonzero double logarithm even though its tree-level $p^6$ correction vanishes.

For the short-distance part, the two ways of inserting two masses on the three lines of the sunset have different weights. With the subtracted projections $C_{11},C_{02},C_D$ defined below for Eq.~\eqref{eq:n1-log-projection}, we find
\begin{equation*}
 \mathcal A=-6136bc-2752bl+\tfrac{6136}{3}C_s+\tfrac{5848}{3}C_\times
             -200C_{11}+232C_{02}+\tfrac{2752}{3}C_D .
\end{equation*}
For each action let $\mathcal S=P_1*P_2*P_3$, where $*$ denotes momentum convolution and $P_i(k)=[K(k)+X_i]^{-1}$ has its own squared mass $X_i$. The projections $C_s,C_\times$ are the short-distance parts of $\tfrac32\partial_{X_1}^2\mathcal S(0)$ and $3\partial_{X_1}\partial_{X_2}\mathcal S(0)$ at equal masses. The numerical values are
\begin{align*}
 10^6(C_s,C_\times,C_{11},C_{02},C_D)_{13}&\simeq(-92.721,-222.048,72.960,-1.697,-73.229),\\
 10^6(C_s,C_\times,C_{11},C_{02},C_D)_{19}&\simeq(102.281,71.734,-36.509,2.443,101.048).
\end{align*}
For 13 sites the short-distance and dispersion contributions to the constant in $r_{42}$ are $-0.001\,532\,89$ and $+0.003\,298\,33$. Varying the mass range and number of terms in the extrapolation gives $0.00176500$--$0.00176545$ for their sum and $0.00126628$--$0.00126677$ for the 19-site constant. Varying both constants over these intervals changes $10^6r_{\rm c}/u^2$ by less than $0.0005$ in the fit below.
\par}

\subsection{Data selection and sensitivity of the bulk fit}\label{app:prd-o2-fit-details}

\textit{Earlier tests.} We first compared the 7- and 13-site actions at $uL=96$ and $144$. With the four points at $uL=144$ and $x\le0.5$ we fitted
\[
 \frac{r_{*,7}-r_{*,13}}{\lambda^2}
 = Sx+x^2(a_0+a_1\ln x+0.0037214\ln^2x).
\]
We obtained $S=-0.0404(63)$. Fixing $S$ to the predicted difference $-0.04561$ or setting the 7-site slope to zero with the 13-site slope fixed ($S=-0.03547$) gave $\chi^2=1.18$ or $1.13$ for two degrees of freedom. The free single logarithm obscures the 7-site slope over this range. We therefore turned to two improved actions, for which this logarithm is absent. The 7-site runs do not enter the bulk estimate.

We first tried to describe the two improved actions with polynomials in $x$ over four volumes. For each action we used one polynomial across the four volumes, with an intercept common to both actions at each volume. We fitted the higher coefficients separately for each action, with the slopes fixed or free. Table~\ref{tab:old-polynomials} gives the results before the later runs and the relaxation cut.

\begin{table}[htbp]
\centering
\caption{Original four-volume polynomial fits to the two improved actions. The spacings with $ua\le9$ and $ua\le6$ supply 30 and 20 pseudocritical masses, respectively. Here $\chi^2_a$ refers to the fit in lattice spacing. The last two columns give the shift $\delta=10^6 r_{\rm c}/u^2-1920.1$ and the volume $\chi^2$ for a single power $(uL)^{-2.278}$ in all four boxes.}
\label{tab:old-polynomials}
\begin{tabular}{@{}l@{\quad}c@{\quad}c@{\quad}c@{\quad}c@{\quad}c@{}}
\toprule
Polynomial & $(ua)_{\max}$ & Slopes & $\chi^2_a/{\rm dof}$ & $\delta$ & $\chi^2_{\rm vol}/{\rm dof}$\\
\midrule
Cubic     & 9 & Fixed & $39.1/22$ & $-11.0(12)$ & $33.7/2$\\
Cubic     & 9 & Free  & $27.0/20$ & $-28.9(59)$ & $36.1/2$\\
Quadratic & 6 & Fixed & $17.2/14$ & $-12.2(10)$ & $12.5/2$\\
Quadratic & 6 & Free  & $5.7/12$  & $-26.6(46)$ & $13.2/2$\\
\bottomrule
\end{tabular}
\end{table}
Dropping $uL=144$ from the volume fit, adding a second volume power or fitting the exponent gave $\delta$ between $-9.9$ and $-6.8$ for fixed slopes and between $-28.4$ and $-23.9$ for free slopes. Even these variants gave $\chi^2_{\rm vol}\ge3.5$ for one degree of freedom. The sensitivity to the slopes and the poor volume fits motivated the subsequent analysis with logarithms, additional volumes and more statistics. The archive~\cite{AnalysisArchive} gives the results for each polynomial and volume extrapolation.

\textit{Present sample.}
The fixed-volume tests in Sec.~\ref{sec:prd-o2-difference} use the original runs and fit ranges. For the bulk extrapolation we reanalyze the independent chains together at each geometry and jackknife over whole chains. We use $C=1.243$, $uL=144,192,288,384,576,1152$, and $ua\leq9$. We set aside the 13-site run at $(uL,ua)=(144,8)$ used for a separate volume comparison. Including it changes $10^6r_{\rm c}/u^2$ {by $-0.07$}.

At $(uL,ua)=(1152,9)$ we observed a transient in the early part of the chains. For $L/a\geq128$ we discard measurements before step 5500, counting from the start of thermalization, and exclude chains with fewer than 500 measurements left. We chose this rule after inspecting the data. It leaves 38 pseudocritical masses, including the two 13-site points at $ua=8,9$ in the largest box. {Without this additional cut the 41 measurements give $10^6r_{\rm c}/u^2=1901.1(24)$. Moving the cut to step 4000, 7000 or 9000 gives $1902.13$, $1901.94$ or $1901.79$, respectively.}

{We use upper limits of $6$, $7.2$ and $9$ on $ua$. Each action must have at least as many distinct spacings as the number of its free bulk spacing coefficients plus an intercept. With the calculated $d_\sigma(\infty)$ we fit the coefficients of $x^3,x^4,x^4\ln x$. With free $d_\sigma(\infty)$ we fit one more. At $ua\leq6$ the 13-site and 19-site data have six and five spacings, respectively. At this cutoff, fitting $d_{19}(\infty)$ leaves no degrees of freedom to test the spacing dependence of the 19-site data alone. The joint fit still has residual degrees of freedom. We retain all three such fits and also report the effect of excluding them.}

We take $1/\nu=1.4888$ and $1/\nu+\omega=2.278$ for the $XY$ universality class~\cite{HasenbuschXY}. We use three volume fits. Two use all boxes present at the chosen spacing cutoff, with either the two powers of Eq.~\eqref{eq:finite-volume-shift} or a single power with a free exponent. The third imposes a single power $(uL)^{-2.278}$ for $uL\geq288$, leaving the smaller-volume intercepts free. In this last fit the small boxes still constrain the spacing dependence. We count the omitted data points in $N_{\rm cut}$ and the free intercepts in $k$.

{For a separate small-box intercept we set $R_0^\prime=-2.278(R_0-R_{\rm c})$ locally in Eq.~\eqref{eq:volume-log-rev}. This derivative is an assumption. For a fitted power we differentiate the fitted function. The coefficients $(\eta_R,\eta_L)$ from Eq.~\eqref{eq:prd-single-log} are $(0.08815290,0.04651890)$ for 13 sites and $(0.02671970,0.01412602)$ for 19 sites. We determine the intercepts and derivatives in the same fit. Using instead the shifts in $d_\sigma$ tabulated from earlier estimates, interpolated in $\ln(uL)$ where necessary, gives $1901.94$ instead of $1902.13$ in $10^6r_{\rm c}/u^2$.}

{To isolate the volume contribution to $\chi^2$, we freeze the calculated logarithmic coefficients at their joint-fit values. We refit the spacing coefficients, including the analytic volume terms, with a separate continuum intercept for each box. The decrease in $\chi^2$ gives $\chi^2_{\rm vol}$ and the increase in rank gives $\mathrm{dof}_{\rm vol}$. Replacing jackknife widths by bootstrap standard deviations gives $10^6r_{\rm c}/u^2=1902.15\pm2.49$.}

{Two measurements use just eight independent chains. For Gaussian chain means, a width from eight chains has a relative uncertainty of about $1/\sqrt{14}$. Such fluctuations affect both the weights and the fit cut. Repeating the chain bootstrap with the measured widths held fixed gives an RMS displacement of $4.80$ compared with $5.05$ when the widths are recomputed.}

\begin{table}[htbp]
\centering
\caption{{Effect of fixing or fitting the infinite-volume cubic single logarithm. All fits retain its calculated volume dependence. We normalize the weights separately within each group for the last column.}}
\label{tab:weight}
{
\setlength{\tabcolsep}{5pt}\begin{tabular}{@{}llrrr@{}}
\toprule
$d_\sigma(\infty)$ & Upper limits on $ua$ & Retained/tried & Weight & $10^6 r_{\rm c}/u^2$\\
\midrule
Calculated & $6,7.2,9$ & 9/9 & $5.27\%$ & $1904.3\pm2.2$\\
Fitted & $6,7.2,9$ & 9/9 & $94.73\%$ & $1902.0\pm2.5$\\
\bottomrule
\end{tabular}}
\end{table}

{The upper limits $ua=6,7.2,9$ carry $0.08\%$, $2.22\%$ and $97.69\%$ of the weight. With all 38 measurements and two fixed volume powers, matching $d_\sigma(\infty)$ gives $1905.90$ and $\chi^2=27.10$ for 25 degrees of freedom. Fitting the two logarithms yields $1903.18$ and $16.75$ for 23 degrees of freedom, with $d_{13}(\infty)=0.00187(488)$ compared with the calculated $0.01278$. Keeping the calculated logarithms and adding a separate $x^5$ term for each action gives $1903.73$ and $16.99$ for 23 degrees of freedom. Using $x^5\ln x$ instead gives $1903.81$ and $17.12$ for 23 degrees of freedom. Thus the shift can also arise from higher powers.}

\begin{table}[htbp]
\centering
\caption{{Two-component bulk critical mass from our measurements. Each group uses its own normalized weights. The last two rows relax the calculated slopes. The spacing count applies separately to each action.}}
\label{tab:o2-sensitivity}
{
\begin{tabular}{@{}lrr@{}}\toprule
Choice & Retained/tried & $10^6 r_{\rm c}/u^2$\\\midrule
Reference & 18/18 & $1902.1\pm2.5$\\
Extra spacing required & 15/15 & $1902.1\pm2.5$\\
Equal weights & 18/18 & $1904.6\pm5.6$\\
Calculated $d_\sigma(\infty)$ only & 9/9 & $1904.3\pm2.2$\\
Fitted $d_\sigma(\infty)$ only & 9/9 & $1902.0\pm2.5$\\
Omit the three points at $ua\leq1.5$ & 15/15 & $1899.3\pm4.0$\\
$ua\leq6$ & 6/6 & $1905.7\pm5.9$\\
$ua\leq7.2$ & 6/6 & $1903.6\pm3.0$\\
$ua\leq9$ & 6/6 & $1902.1\pm2.5$\\
One fixed power, $uL\geq288$ & 6/6 & $1900.0\pm2.1$\\
Two fixed powers & 6/6 & $1903.3\pm2.6$\\
One fitted power & 6/6 & $1902.3\pm2.2$\\
Analytic correction with $p=2.278$ only & 18/18 & $1903.7\pm2.1$\\
Analytic correction with $p=1.4888$ only & 18/18 & $1902.8\pm2.2$\\
Fit $A_\sigma$, fix $M_\sigma$ & 15/15 & $1901.9\pm3.8$\\\midrule
Fit $M_\sigma$, fix $A_\sigma$ & 15/15 & $1901.5\pm7.6$\\
Fit both $A_\sigma$ and $M_\sigma$ & 9/9 & $1916.7\pm35.4$\\\bottomrule

\end{tabular}}
\end{table}

{
For fixed slopes the range in Table~\ref{tab:o2-sensitivity} extends from $1895.233$ (omitting the three finest points) to $1911.577$ (using only $ua\leq6$), including the conditional widths. We treat fits with free slopes separately.

\textit{Bootstrap check.} We resampled 3\,199 independent chains with replacement 20\,000 times, separately for each geometry, input mass parameter and retained chain length. In each sample we solved $C=1.243$ for all 38 masses, recomputed their jackknife uncertainties and repeated the selection and averaging. At least one fit passes in 18\,186 samples. In units of $10^{-6}$ the mean displacement is $+1.79$, the standard deviation $4.72$ and the RMS displacement $5.05$. Without the fit cut the RMS displacement is $5.14$ over all samples.

In an earlier analysis we required one extra spacing after examining the bootstrap. This excludes the three fits with free $d_\sigma(\infty)$ at $ua\leq6$. With the present volume terms the restriction changes the central value by less than $0.001$ in these units but reduces the RMS to $3.39$. Among the 18\,065 samples accepted by both procedures, the RMS is $4.59$ with all candidates. The three additional fits carry only $0.012\%$ of the weight in the data, yet in 395 common samples they carry more than half. These samples account for $32\%$ of the sum of squared displacements in the common sample. In a further 121 samples only these fits pass. We retain them in estimating the uncertainty.

\textit{Recovery of known limits.} We generated data at the 38 geometries using 32 curves with two fixed powers of the box size and 16 curves with a fitted exponent or independent intercepts for the smaller boxes. We varied the analytic cubic volume terms, tested quartic volume terms and allowed $x^5$, $x^5\ln x$ or both in the bulk expansion. For the fifth-order tests with two fixed powers we included extrema of the bulk intercept at $\Delta\chi^2=1$ in the additional coefficients, refitting the other parameters.

For each curve we added either independent Gaussian fluctuations with the measured jackknife widths or the centered fluctuations obtained by resampling the Monte Carlo chains and recomputing the widths. We repeated all 18 fits on $20\,000$ samples for each curve and each noise model. For the first 32 curves the largest RMS deviations from the known continuum limits were $3.62$ for Gaussian noise and $3.86$ for fluctuations from the Monte Carlo chains. For the remaining 16 curves the corresponding deviations were $2.94$ and $3.00$. These maxima depend on the curves we chose. Bootstrapping the measurements themselves gives a larger RMS deviation, $5.05$.
\par}

\subsection{Comparison at the simulated spacings}\label{app:prd-o2-benchmark}

Table~\ref{tab:bench} compares our 13-site pseudocritical masses with those of Arnold and Moore~\cite{AM} at the 17 geometries of the original comparison. The differences have an inverse-variance weighted mean of $+0.04(29)\times10^{-6}$ and give $\chi^2=22.8$ for 17 points (upper-tail probability $p=0.15$).

The largest standardized difference occurs at $(uL,ua)=(576,9)$. Our first run gave $3356.38(90)\times10^{-6}$, which exceeds the published value by $2.73$ times the combined uncertainty. We subsequently pooled the original and new configurations, counting each once, which increased the sample from 896,000 to 9,856,000 measurements. The resulting $3354.82(28)\times10^{-6}$ exceeds the published value by $2.05$ times the combined uncertainty. Dividing the sample by computer, chain length, or position within a chain reveals no variation beyond the statistical uncertainties.

\begin{table}[htbp]
\caption{Two-component pseudocritical masses $r_*/u^2$ at the Binder crossing on the 13-site lattice. We tune to $C=1.243$. Entries for $r_*/u^2$ and the differences are in units of $10^{-6}$. For the last column we add the uncertainties of the published and our own values in quadrature. The 17 differences give $\chi^2=22.8$ ($p=0.15$).}
\label{tab:bench}
\centering\begin{tabular}{rr rrrr}\toprule
$uL$ & $ua$ & This work & Arnold--Moore~\cite{AM} & Difference & Difference/uncertainty\\\midrule
96&3&2118.88(239)&2103.60(790)& $+15.28\pm8.25$& $+1.85$\\
96&6&2599.09(185)&2598.10(120)& $+0.99\pm2.20$& $+0.45$\\
144&2.25&2154.03(247)&2154.20(240)& $-0.17\pm3.44$& $-0.05$\\
144&3&2277.44(162)&2278.30(160)& $-0.86\pm2.28$& $-0.38$\\
144&4.5&2520.62(98)&2519.90(130)& $+0.72\pm1.63$& $+0.44$\\
144&6&2759.41(28)&2759.22(62)& $+0.19\pm0.68$& $+0.28$\\
144&7.2&2949.66(29)&2950.88(70)& $-1.22\pm0.76$& $-1.61$\\
144&9&3235.63(33)&3234.54(58)& $+1.09\pm0.67$& $+1.63$\\
288&6&2853.35(39)&2853.10(100)& $+0.25\pm1.07$& $+0.23$\\
384&6&2866.58(95)&2868.20(100)& $-1.62\pm1.38$& $-1.17$\\
384&8&3185.94(77)&3187.50(120)& $-1.56\pm1.43$& $-1.09$\\
384&12&3833.81(54)&3835.80(190)& $-1.99\pm1.97$& $-1.01$\\
576&4.5&2637.30(102)&2635.22(80)& $+2.08\pm1.30$& $+1.60$\\
576&6&2875.33(71)&2876.10(110)& $-0.77\pm1.31$& $-0.58$\\
576&7.2&3066.63(83)&3068.43(97)& $-1.80\pm1.28$& $-1.41$\\
576&9&3354.82(28)&3352.50(110)& $+2.32\pm1.14$& $+2.05$\\
1152&6&2879.35(231)&2881.54(80)& $-2.19\pm2.45$& $-0.89$\\\bottomrule
\end{tabular}
\end{table}

\subsection{Dependence on the Binder target}\label{app:prd-o2-binder}

For the 13-site action at $(uL,ua,L/a)=(288,3,96)$ we reweighted the same 224 chains to two Binder targets. Here we solved the reweighting equation directly. At $C=1.243$ this raises $r_*/u^2$ by $0.011\times10^{-6}$ relative to the interpolation used in the bulk fit. The first two arXiv versions of Ref.~\cite{AM} specify $C=1.234$ (\href{https://arxiv.org/pdf/cond-mat/0103227v2#page=10}{version 2}), and the last two specify $C=1.243$ (\href{https://arxiv.org/pdf/cond-mat/0103227v4#page=8}{version 4}). With $C=1.243$, our $r_*/u^2$ exceeds the \href{https://arxiv.org/pdf/cond-mat/0103227v4#page=24}{tabulated value} $0.002\,364\,0(13)$ by $(8.12\pm1.56)\times10^{-6}$, or $5.20$ times the combined uncertainty. With $C=1.234$ the difference is $(1.64\pm1.54)\times10^{-6}$, or $1.06$ times the combined uncertainty.

At each Binder target we estimate $\kappa=\Delta\langle\boldsymbol{\phi}^2\rangle/u$ by $[Z_r\langle\boldsymbol{\phi}^2\rangle_{\rm lat}-\delta\phi^2]/u$, with the subtraction $\delta\phi^2$ of Eqs.~(2.15) and (2.16) in Ref.~\cite{AM}. The differences from the tabulated $-0.000\,429\,9(90)$ are $(-65.14\pm10.48)\times10^{-6}$ and $(-12.79\pm10.42)\times10^{-6}$. Their magnitudes are $6.22$ and $1.23$ times the respective combined uncertainties. For each observable we add the chain-jackknife and published uncertainties in quadrature. We report the discrepancies separately since the two observables are strongly correlated in our data (correlation $-0.964$ at $C=1.243$).

The lattice at $(uL,ua)=(288,6)$ appears in both versions. For this lattice, reweighting 64 chains from $C=1.234$ to $1.243$ changes $r_*/u^2$ and $\kappa$ by $+6.376(21)$ and $-52.43(13)$, respectively, in units of $10^{-6}$. The corresponding changes between the two published tables are $+6.4$ and $-52.0$ in the same units.

For the $96^3$ lattice, the two published observables are consistent with the earlier Binder target. The row first appears in \href{https://arxiv.org/pdf/cond-mat/0103227v3#page=24}{version 3}. Only the original reweighting records could establish which target was used for that row.

\Needspace{5\baselineskip}
\subsection{Refitting the Arnold and Moore data}\label{app:prd-o2-am-refit}

We fit the four pseudocritical masses at $uL=576$ from Sec.~VI B of Ref.~\cite{AM}. The volume correction is the same in all five rows of Table~\ref{tab:am-four}. In Eq.~\eqref{eq:prd-expand} we set $M_{13}=0.035\,467\,7$, $A_{13}=0.008\,068\,5$ and $e_{13}=-0.002\,232\,94$. We keep $c_{13}$ free and either fit $d_{13}$ or set it to $0.012\,778\,1$, its calculated value at $uL=576$. For comparison, using $0.012\,818\,0$ from $uL=144$ in the constrained cubic fit gives $\chi^2=169.7$ for two degrees of freedom.

The last two rows of Table~\ref{tab:am-four} omit the $x^4\ln^2 x$ and $x^4\ln^3 x$ terms. As a sensitivity test we insert their infinite-volume coefficients from Eq.~\eqref{eq:o2-bulk-fourth}, evaluating $R_{\rm c}$ at the fitted bulk intercept and retaining the same volume correction. We find $10^6r_{\rm c}/u^2=1901.5(21)$ and $1906.5(19)$, with $\chi^2=5.75$ and $1.65$ for one degree of freedom, respectively. The first fit fails our cut. At fixed Binder ratio the fourth-order coefficients can depend on the box size, so this substitution gives only an indication of their effect.

\begin{table}[htbp]
\centering
\caption{Extrapolations of the four pseudocritical masses in Fig.~\ref{fig:opening}(a), including the $6.04(26)\times10^{-6}$ volume correction of Ref.~\cite{AM}. Each of the last two fits adds one term to the cubic with $d_{13}$ fixed. The uncertainties refer to the indicated fit form.}
\label{tab:am-four}
\begin{tabular}{lrr}
\toprule
Fit to $r_*/u^2$ & $10^6 r_{\rm c}/u^2$ & $\chi^2/{\rm dof}$\\
\midrule
Straight line & $1920.1\pm2.1$ & $0.32/2$\\
Cubic, $c_{13},d_{13}$ free & $1904.2\pm2.6$ & $1.72/1$\\
Cubic, $d_{13}$ fixed & $1934.81(95)$ & $166.93/2$\\
With $x^4$ & $1910.1\pm2.1$ & $0.07/1$\\
With $x^4\ln x$ & $1914.1\pm1.9$ & $0.35/1$\\
\bottomrule
\end{tabular}
\end{table}

{We apply the same three spacing cuts, two choices for $d_{13}(\infty)$ and three volume forms to the 22 published measurements at $uL\geq144$ and $ua\leq9$. Only the two fits with $ua\leq9$ and independent small-box intercepts pass. They give $\chi^2=21.45$ and $21.12$ for 13 and 12 degrees of freedom. Their average is $10^6r_{\rm c}/u^2=1907.0\pm4.3$. The analytic volume terms largely cancel. For example, with the calculated logarithm their coefficients in units of $10^{-6}$ in $r_*/u^2$ are $-37.70$ and $+39.97$. Removing the fit cut gives $1906.6\pm8.0$.}

{Omitting the $96^3$ entry discussed in Appendix~\ref{app:prd-o2-binder} gives $1904.0\pm6.9$ from 18 accepted fits. We singled it out after seeing the agreement of both observables with reweighting to the earlier target. We do not assume a transcription error. Only our own data enter Table~\ref{tab:scope}.}

{For comparison, our earlier analysis omitted the fourth-order double and triple logarithms and allowed three choices of free fourth-order terms, namely none, $x^4$ alone, or both $x^4$ and $x^4\ln x$. Without the additional spacing requirement, 45 of the resulting 54 fits to the 21 points passed and gave $1904.6\pm4.4$. None passed for all 22 points.}

\subsection{Critical chemical potential of the dilute Bose gas}\label{app:prd-o2-bose}

The bulk critical mass in Eq.~\eqref{eq:prd-rc} enters the critical chemical potential of a homogeneous gas. Write $y=a_s/\lambda_T$ for the ratio of the scattering length to the thermal wavelength $\lambda_T=[2\pi\hbar^2/(m k_BT)]^{1/2}$ of bosons of mass $m$, where $\hbar$ is the reduced Planck constant. At $u=96\pi^2a_s/\lambda_T^2$ and $\bar\mu=u/3$, the expansion through second order~\cite{AT,AMT} reads
\begin{equation}
 \frac{\mu_{\rm c}}{k_BT}=4\zeta(3/2)y+[32\pi\ln y+K_\mu]y^2+o(y^2),
 \qquad K_\mu=32\pi[\ln(32\pi^2)+C_1^{\rm gas}]-2304\pi^3\frac{r_{\rm c}}{u^2}.
\end{equation}
Here $\zeta$ is the Riemann zeta function and $C_1^{\rm gas}\simeq-0.54410$ is the constant $C_1$ of Ref.~\cite{AT}. Replacing the critical mass of Arnold and Moore~\cite{AM} by Eq.~\eqref{eq:prd-rc} raises $K_\mu$ from $386.71(15)$ to $387.99(36)$. At $y=0.01$ the change raises $\mu_{\rm c}/(k_BT)$ by $1.28\times10^{-4}$ through second order.

The Monte Carlo calculation of Kashurnikov, Prokof'ev, and Svistunov~\cite{KPS} determines the interaction shift of the critical density, a different input to the dilute-gas problem. It provides no independent value of $r_{\rm c}$.

\FloatBarrier

\subsection{Mass matching for the one-component theory}\label{app:prd-n1-matching}
All 336 candidate joint fits use the 13-site coefficient $A_{13}=+0.004\,427$, including the coupling conversion for the simulated action. For the 7-site action the tree-level correction to the dispersion generates logarithms one order earlier than for the improved action. The scalar projection of $-\sum_j a^2p_j^4/24$ in the kinetic action is $\kappa a^2(p^2)^2$, with $\kappa=-1/40$ since the angular average of $\sum_j n_j^4$ for $\boldsymbol n=\boldsymbol p/|\boldsymbol p|$ is $3/5$. Eliminating the derivative operator gives $\kappa a^2(r\phi+\lambda\phi^3)^2$ to first order.

Thus the analogues of $P_3,V_3,H_3$ at order $x^2$ are $2\kappa,8\kappa,\kappa$, respectively. The one-component theory has no independent derivative coupling. Substitution in Eq.~\eqref{eq:prd-double-log} with $G=80B$ gives the coefficient of $x^2\ln^2x$,
\begin{equation}
 r_{22}=B^2(-2\kappa+16\kappa)-80\kappa B^2=(33/20)B^2=0.002\,382\,0 .
\end{equation}
The finite part of the sextic response enters the analytic $x^2$ term. The table below distinguishes the matched and fitted terms in the bulk analysis through order $x^4$, with $\ell=\ln x$.
\begin{center}
\begin{tabular}{lcll}\toprule
Sites & Order & Fixed by matching & Fitted terms\\\midrule
7 & $x$ & $M_7=-0.005\,704\,7$ & ---\\
  & $x^2$ & coefficients of $\ell,\ell^2$ & constant\\
  & $x^3$ & coefficients of $\ell,\ell^2$ & constant\\
  & $x^4$ & --- & {constant or constant and $\ell$, if included}\\
13 & $x$ & $M_{13}=0.023\,216\,6$ & ---\\
   & $x^2$ & $A_{13}$ & ---\\
   & $x^3$ & coefficients of $\ell,\ell^2$ & constant\\
   & $x^4$ & {coefficients of $\ell^2,\ell^3$} & constant and $\ell$\\\bottomrule
\end{tabular}
\end{center}
As detailed in Appendix~\ref{app:prd-n1-fit-details}, the bulk fits always include $x^4\ln x$ for the 13-site action and may also include $x^5$. For the 7-site action we allow $x^4\ln x$ when we include $x^4$. In the separate comparison at fixed volume we allow the 7-site coefficient of $x^2\ln x$ to vary. The data cannot determine all logarithmic coefficients at cubic order independently. We therefore vary the truncation order and the range of spacings in estimating the uncertainty in $f_{\rm c}$.

{
\textit{Fourth-order logarithms for the 13-site action.}
For $N=1$ we obtain the following contribution to the infinite-volume mass,
\begin{align}
 \left.R_{\rm c}(x)\right|_{x^4}
 &=x^4\bigl[r_{40}+r_{41}\ell+r_{42}\ell^2+r_{43}\ell^3\bigr],
 \qquad \ell=\ln x,\notag\\
 r_{42}&=0.000\,808\,3+0.024\,810\,22\,R_{\rm c},\qquad
 r_{43}=-\frac{1203}{210}B^3=-0.000\,314\,225\,1 .
 \label{eq:n1-fourth}
\end{align}
Here $B=6/(4\pi)^2$. We keep the dependence on the fitted intercept $R_{\rm c}$ in the double logarithm. The single logarithm requires both a finite four-loop matching coefficient and the response of the continuum critical mass to a sextic interaction. We fit $r_{40}$ and $r_{41}$.

The triple logarithm originates in the $p^6$ term of the inverse propagator. For a single insertion in a bulk scalar observable we can replace $-a^4\sum_i p_i^6/90$ by $-h a^4(p^2)^3$, where the angular average gives $h=(3/7)/90=1/210$. In units of $\lambda$, write the potential as $m\phi^2/2+u_e\phi^4/4+v\phi^6+w_8\phi^8$. At the scale $2/a$ set $S=R_{\rm c}-B\ell$ and $F=S\phi+\phi^3$, with $F'=dF/d\phi$. The equation of motion and integration by parts give
\begin{equation*}
 -\tfrac12 h(\partial\Delta\phi)^2
 \simeq -\tfrac12 h(F')^2(\partial\phi)^2
 \simeq \tfrac12 h F\bigl(S^2\phi+2S\phi^3+\tfrac95\phi^5\bigr)
\end{equation*}
in the action at order $x^4$. Thus even at zero bare sextic coupling we must follow the mixing of an octic interaction into lower powers of the field.

Let $m_4,u_4,v_4,w_4$ denote the coefficients of $x^4$ in the matched couplings, before retuning the mass at this order. Only the following powers of $S$ can contribute to the two highest logarithms,
\begin{align*}
 m_4&=h S^3+a_m S^2+\cdots, &u_4&=6h S^2+a_u S+\cdots,\\
 v_4&=\tfrac{19}{10}h S+a_v, &w_4&=\tfrac9{10}h .
\end{align*}
Here the omitted polynomials in the first line have degree at most one and zero, respectively. After matching through $x^2$, the shifts of the mass and quartic coupling from $S$ and unity start at $x^3$. Products of these shifts therefore drop out at $x^4$. With a dot denoting $d/d\ln Q$, it reads
\begin{equation*}
 \dot m_4=2B u_4+J_v v_4+Q_8 w_4,\quad
 \dot u_4=Gv_4+I_8w_4,\quad
 \dot v_4=N_8 w_4,\quad \dot w_4=0 .
\end{equation*}
We have $G=80B$ and $N_8=56B$. The two four-loop triangles described below Eq.~\eqref{eq:prd-single-log} give
\begin{equation*}
 J_v=-\frac{4320+405\pi^2}{(4\pi)^4},\qquad
 I_8=-\frac{80640+3780\pi^2}{(4\pi)^4}.
\end{equation*}
For the octic insertion the respective contraction factors are $80640$ and $15120$, multiplying the subtracted integrals $1$ and $\pi^2/4$ in these units. The direct mixing $Q_8$ enters only the single logarithm.

We evolve from $2/a$ to $2\lambda$ over an interval $\ell$. At this scale the critical mass in the pure quartic theory is $u_e^2(R_{\rm c}-B\ln u_e)$. The required mass shift is $-m_4+(2R_{\rm c}-B)u_4+\chi_6 v_4+\chi_8 w_4$, where $\chi_6$ and $\chi_8$ are derivatives of the critical mass with respect to $v$ and $w_8$ at fixed $u_e=1$ and $v=w_8=0$. The sextic response contributes $(97B/420)\chi_6$ to $r_{41}$, and the octic response enters only $r_{40}$. Expanding in $\ell$ gives
\begin{align}
 r_{43}&=h B^3(1-12+152-1344),\notag\\
 r_{42}&=-3r_{43}R_{\rm c}/B+B^2(-a_m+2a_u-80a_v)
   -1870hB^3-\tfrac{hB}{10}(233J_v+9I_8).
 \label{eq:n1-log-projection}
\end{align}
No fourth power of $\ell$ occurs. Neither of these coefficients requires the finite four-loop part of the matching.

\textit{Short-distance contribution to the double logarithm.}
Using the one-loop coefficients $b,c,l$ defined above, the combination in Eq.~\eqref{eq:n1-log-projection} is
\begin{equation*}
 -a_m+2a_u-80a_v
 =-6066bc-2592bl+2022C_{20}-198C_{11}+198C_{02}+864C_D .
\end{equation*}
The products include the conversion of the lattice couplings and the two-loop diagram with two tadpoles. To define the remaining terms, let $P(k)=[K_{13}(k)+m_0^2]^{-1}$ with regulator mass $m_0$ in lattice units and let $\Pi=P*P$, $\mathcal S=P*\Pi$ denote momentum convolutions. Put $\mathcal T(q)=\int_k P(k)P(k+q)\Pi(k)$, with measure $d^3k/(2\pi)^3$ over the Brillouin zone. Writing $[p^{2j}]$ for the Taylor coefficient after angular averaging, we define $C_{20},C_{11},C_{02},C_D$ as the respective short-distance parts of
\begin{equation*}
 \left(\tfrac12\partial_{m_0^2}^2\mathcal S(0),\
 \partial_{m_0^2}[p^2]\mathcal S(p),\
 [p^4]\mathcal S(p),\ 3[q^2]\mathcal T(q)\right).
\end{equation*}
The last projection allows momentum to enter at a mass insertion. A uniform background alone would miss this term.

For either Laplacian use its kernel in $P$ and let $D_i$ denote the part to subtract from the projection defining $C_i$, with $m=m_0$, $\mathcal L=\ln[2/(3m)]$, $K_0=4\pi$ and $h=1/210$ or $0$ for 13 or 19 sites, respectively. The continuum graphs including the dispersion correction and the region with one soft line give
\begin{align*}
 D_s&=\frac{1}{6K_0^2m^4}+\frac{3b}{8K_0m^3}+\frac{-6c+9l}{8K_0m}+\frac{h}{K_0^2}(9\mathcal L+13/6),\\
 D_\times&=\frac{1}{12K_0^2m^4}+\frac{3c}{K_0m}-\frac{203h}{12K_0^2},\qquad
 D_{11}=\frac{1}{54K_0^2m^4}-\frac{3l}{2K_0m}+\frac{77h}{27K_0^2},\\
 D_{02}&=\frac{1}{1620K_0^2m^4}+\frac{7h}{1620K_0^2},\\
 D_D&=-\frac{5}{81K_0^2m^4}-\frac{b}{8K_0m^3}+\frac{2c+l}{8K_0m}+\frac{h}{K_0^2}(4\mathcal L+89/162).
\end{align*}
For equal masses $D_{20}=D_s+D_\times$. The momentum derivative and position-space second moment for $[q^2]\mathcal T(q)$ agree within $6\times10^{-13}$ for both actions. For 13 sites the subtracted projections in the limit $m\to0$ give
\begin{equation*}
 10^6(C_{20},C_{11},C_{02},C_D)\simeq(-314.769,\ 72.960,\ -1.697,\ -73.229).
\end{equation*}
The one-component calculation uses 18 masses from $0.045$ to $0.32$. Varying the mass range and terms in the extrapolation changes the constant in $r_{42}$ from $0.00080807$ to $0.00080833$. This changes either the 31-point or the joint estimate of $f_{\rm c}$ by less than $3\times10^{-7}$. We use Eq.~\eqref{eq:n1-fourth} only for the bulk term in Eq.~\eqref{eq:one-volume}. The finite-volume amplitudes have their own spacing dependence.
\par}

\subsection{Bulk fits and checks for the one-component theory}\label{app:prd-n1-fit-details}

\textit{Measurements.} The 126 pseudocritical masses in Sec.~\ref{sec:prd-n1-bulk} comprise 91 from D\"urr and Kiel~\cite{DK3} at $g\leq1$ and $\lambda L\geq16$, four from Sun~\cite{Sun} at $\lambda L=128$, and 31 of our own. The first 11 of our measurements comprise eight at $\lambda L=25$ and one at each of $(x,\lambda L)=(0.5,40)$, $(0.5,50)$, and $(0.25,50)$. We then measured ten pseudocritical masses in two stages and combined the stages by inverse variance at each geometry. The final ten ensembles comprise 672 independent chains. Independent repetitions at the same geometry enter as separate measurements.

For each stage of the two-stage runs and for each of the final ten ensembles we reweight to $C=1.60356$. We jackknife over chains and also over blocks obtained by dividing each chain into eight intervals. We take the larger uncertainty. In the first five ensembles to finish the second stage, the last quarter of each run gave a larger $r_*$ than the full run. For the remaining five, we standardized the difference between the last quarter and the full run using 200 permutations of the blocks within each chain. The sum of these five standardized differences divided by $\sqrt{5}$ was $0.12$. Dropping the first or last quarter of the second stage in all ten ensembles and keeping their uncertainties fixed gives {$f_{\rm c}=18.4591$ or $18.4596$}, respectively, in the joint fit.

\textit{Spacing dependence of the amplitudes.} For the improved action the matching of the field, quartic coupling, and mass source through two loops leaves only volume-independent additive shifts in $R_*$ at orders $x$ and $x^2$. A multiplicative field normalization cancels from the zero-mode Binder ratio. The first new local operators enter at cubic order. To find the logarithm at that order, write $\ell=\lambda L$, $p_j=1/\nu+(1+j)\omega$, and $R_0(6\ell)=R_{\rm c}-\sum_j b_j(25/\ell)^{p_j}$. For $N=1$ we can eliminate the remaining derivative interaction. In this basis the coefficients in Eqs.~\eqref{eq:prd-double-log} and~\eqref{eq:prd-single-log} are
\begin{equation}
 P_3=3c,\qquad V_3=18c+12l,\qquad H_3=9c/2+3l,\qquad \beta_3=0 .
\end{equation}
Here $l$ is the coefficient of the derivative term in the one-loop expansion above Eq.~\eqref{eq:prd-mixing-rg}. The terms in Eq.~\eqref{eq:prd-single-log} that depend on the continuum pseudocritical mass are $\eta_R R_0+\eta_L\,dR_0/d\ln\ell$, with
\begin{equation}
 \eta_L=GH_3-BV_3=0.036\,993\,57,\qquad
 \eta_R=2\eta_L+2B(P_3-V_3)=0.070\,590\,39 .
\end{equation}
Thus the single logarithm in the bulk critical mass has coefficient $0.003\,586\,67+\eta_R R_{\rm c}$. Each power in Eq.~\eqref{eq:one-volume} has a different relative logarithm. Replacing $b_j$ by
\begin{equation}
 b_{j,13}(x)=b_j[1+(\eta_R-p_j\eta_L)x^3\ln x]+b_j^{(3)}x^3+\cdots
 \label{eq:amplitude-13}
\end{equation}
gives $\eta_R-p_j\eta_L=-0.01885$ and $-0.04957$ for $j=0$ and 1. We fit a separate analytic coefficient $b_j^{(3)}$ for each volume power. This derivation assumes a smooth Binder crossing and neglects a possible offset of the target from its fixed-point value. Such an offset would introduce a term proportional to $\ell^{-1/\nu}$.

{\textit{Fit choices.} For the 13-site bulk mass we fix the linear and quadratic terms, the cubic logarithms and the two highest fourth-order logarithms. We fit $x^3$, $x^4$ and $x^4\ln x$, with or without $x^5$. We chose the two orders before the final ten measurements and added the fourth-order double and triple logarithms to both after computing them. Both main fits use all spacings and Eq.~\eqref{eq:amplitude-13} with $j=0,1$. For our 31 measurements they give $18.4491(35)$ without $x^5$ and $18.4596(40)$ with it. Their average combines a within-fit width of $0.00399$ with a spread of $0.000016$. The small spread reflects the Akaike weight of only $2.25\times10^{-6}$ for the first fit. For each fit we also add $x^4$ to $b_{0,13}(x)$, add the third volume power, or restrict $x$ to $1.5$ or less, one change at a time. Of these eight fits, the one with the extra $x^4$ amplitude and no bulk $x^5$ fails our cut ($\chi^2=44.12$ for 22 degrees of freedom). All eight pass when we include Sun's four measurements.}

For the 7-site action we fix the slope and the logarithms through cubic order and fit the analytic quadratic and cubic terms. We stop there, add $x^4$, or add both $x^4$ and $x^4\ln x$. We vary $g_{\max}$ from $0.4$ to 1 in steps of $0.1$. For this action alone we test the two powers in Eq.~\eqref{eq:one-volume}, add a third power, or allow an $x^2$ term in the leading amplitude. All 63 separate fits pass the cuts.

In the joint fits the choice of the third power is common to both actions. We independently allow or omit the 7-site $x^2$ amplitude correction. Combining these choices gives $8\times3\times7\times2=336$ fits. We count omitted measurements of either action in $N_{\rm cut}$. These joint fit choices were made after examining the data. The fits with $g_{\max}=1$ carry $94.3\%$ of the weight. Without the penalty for omitted measurements we obtain {$18.4584(45)$}.

To separate the two extrapolations, we keep two spacing-independent volume powers and change only the spacing terms for the 7-site data (Table~\ref{tab:n1-decomp}). The polynomial fits are diagnostics on the same data. We do not identify them with the fitting procedures of the original authors. The fitted slopes change sign when the logarithms are included. Conversely, keeping the matched spacing terms and sorting the 63 fits by the volume form gives $18.4730(132)$ for two powers, $18.4704(106)$ for three and $18.4718(179)$ for the quadratic correction to the leading amplitude.

\begin{table}[!htbp]
\centering
\caption{Effect of the spacing expansion on the 7-site data of Ref.~\cite{DK3}. All fits use the same two powers of $1/L$ with constant amplitudes. The logarithms include the dependence of their coefficients on the fitted intercept. We give conditional fit uncertainties.}
\label{tab:n1-decomp}
\begin{tabular}{@{}llrrr@{}}\toprule
$g_{\max}$ & Spacing terms & Linear coefficient & $f_{\rm c}$ & $\chi^2/{\rm dof}$\\\midrule
0.7 & Cubic polynomial & $+0.00210(75)$ & $18.595(31)$ & $78.3/64$\\
0.7 & With logarithms & $-0.00589(75)$ & $18.474(31)$ & $68.4/64$\\
0.7 & With logarithms and fixed slope & $-0.005705$ & $18.4816(80)$ & $68.5/65$\\\midrule
1.0 & Cubic polynomial & $+0.00392(27)$ & $18.662(17)$ & $111.2/85$\\
1.0 & With logarithms & $-0.00702(27)$ & $18.427(17)$ & $97.4/85$\\
1.0 & With logarithms and fixed slope & $-0.005705$ & $18.5051(47)$ & $120.7/86$\\
1.0 & Quartic, logarithms and fixed slope & $-0.005705$ & $18.4717(80)$ & $94.3/85$\\\bottomrule
\end{tabular}
\end{table}

\FloatBarrier
\begin{table}[!htbp]
\centering
\caption{Sensitivity of the one-component bulk coupling to the fit choices. The upper block uses only our data. The first four rows of the lower block partition the joint fits by the choice for the improved action. We normalize the weights within each row.}
\label{tab:n1-sensitivity}
\setlength{\tabcolsep}{9pt}
\begin{tabular}{@{}lrr@{}}\toprule
Fit choice & Retained & $f_{\rm c}$\\\midrule
Main fits to our 31 measurements & 2 & {$18.4596(40)$}\\
Main fits with equal weights & 2 & {$18.4544(64)$}\\
Main fits with $A_{13}$ free & 2 & {$18.4709(97)$}\\
Main fits with $M_{13}$ free & 2 & {$18.490(21)$}\\
Main fits with free Binder offset & 2 & {$18.4579(64)$}\\
Main fits with $x\leq1.5$ & 2 & {$18.4579(51)$}\\
Main fits with $x\leq1.05$ & 2 & {$18.472(13)$}\\
{Expanded set} & {7} & {$18.4579(48)$}\\
{Expanded set without the $\chi^2$ cut} & {8} & {$18.4579(48)$}\\
Expanded set with equal weights & {7} & {$18.4546(70)$}\\
Expanded set with free Binder offset & {7} & {$18.458(15)$}\\
Expanded set with $x\leq1.05$ & 6 & {$18.477(29)$}\\
Expanded set with $x\leq0.8$ & 3 & {$18.505(36)$}\\
Wider set for our 13-site measurements & {21} & {$18.4562(70)$}\\\midrule
Two powers, all improved spacings & 82 & {$18.4635(36)$}\\
Additional $x^4$ in the leading amplitude & 82 & {$18.4626(44)$}\\
Third volume power & {82} & {$18.4592(42)$}\\
Two powers, improved spacings $x\leq1.5$ & 84 & {$18.4617(44)$}\\\midrule
All joint fits & {330} & {$18.4597(44)$}\\
No $\chi^2$ cut & 336 & {$18.4597(44)$}\\
Equal weights & {330} & {$18.4585(83)$}\\
Constant amplitudes or a quadratic correction & {40} & {$18.4624(35)$}\\
Binder offset free & {330} & {$18.4555(58)$}\\
Fixed and free offsets pooled & {660} & {$18.4577(56)$}\\
Improved spacings $x\leq1.05$ & 252 & {$18.4629(78)$}\\
Improved spacings $x\leq0.8$ & 252 & {$18.469(12)$}\\
Wider set of joint fits & {1000} & {$18.4594(48)$}\\\bottomrule
\end{tabular}
\end{table}

\Needspace{3\baselineskip}
{We also fit one matched coefficient at a time in the two main forms. Without and with $x^5$ we obtain $A_{13}=0.00598(29)$ and $0.0055(19)$ at fixed $M_{13}$, or $M_{13}=0.02375(10)$ and $0.02349(47)$ at fixed $A_{13}$. Without $x^5$, either coefficient differs from matching by about $5.3$ fit widths. With $x^5$, the widths increase and both differences fall below $0.6$ widths. We recompute the weights for each pair.}

\Needspace{5\baselineskip}
{As in the two-component model, we include only the check in which we vary the quadratic coefficient in the sensitivity range in Sec.~\ref{sec:scalars-conclusions}. Neither check changes the endpoints.}

For the wider sets in Table~\ref{tab:n1-sensitivity} we vary the extra $x^4$ amplitude and third power independently and repeat each choice with all improved spacings, $x\leq1.5$, and $x\leq1.05$. We discard fits with an undetermined intercept or a fit uncertainty in $f_{\rm c}$ of $0.1$ or more. As a further test, dropping the logarithms in Eq.~\eqref{eq:amplitude-13} while keeping the analytic cubic terms gives {$18.4558(43)$} in the joint fit. Varying $A_{13}$ between $0.004\,415\,8$ and $0.004\,431\,9$ shifts the central value by less than $0.0001$.

{Of the six full-range forms, five pass the $\chi^2$ cut, giving $18.4579(47)$. All six pass on each reduced sample. Omitting $x=1.5625$ gives $18.4517(84)$ from 27 points. Omitting $x=1.25$ as well gives $18.477(29)$ from 21 points, or $18.459(19)$ with Sun's data in the same range. At $x\leq0.8$ the three fits that meet the precision requirement give $18.505(36)$ from our 17 points, and the two main forms give $18.504(32)$. The third volume power is poorly constrained, giving $19.0\pm1.0$ if we keep all six.}

{These cuts apply only to the improved action. Counting each range once gives $6\times3\times7\times2=252$ joint fits per cut and $18.4589(62)$ for $x\leq1.5$. With constant amplitudes or a quadratic correction, one of nine improved-action fits survives, giving $18.4611(38)$, and 40 of 189 joint fits survive. For the pooled row we normalize the weights over both Binder offset choices together.}

{\textit{Tests with simulated data.} For each of 13 choices of the mean we generated $50\,000$ samples of 31 independent Gaussian measurements with the measured uncertainties. Seven choices come from the five accepted full-range fits and the two main forms with a free Binder offset. To test the truncation of the bulk expansion we added either $x^5\ln x$ or $x^6$ to the main form containing $x^5$. For each addition we used the best fit and two further fits in which we shifted the new coefficient by one fitted standard uncertainty in either direction and refitted the others. Every sample went through the same selection and weighting of the two main fits. At least $95.7\%$ of samples retained a fit for each choice of the mean. The root mean square deviation from the input $f_{\rm c}$ ranged from $0.00369$ to $0.00946$. The largest value came from increasing the coefficient of $x^5\ln x$. With the eight candidate fits the maximum was $0.00891$. {Using only the dominant form with $x^5$ gives a maximum of $0.00945$.}}

We next added two terms at a time to the fit containing $x^5$. With $x^5\ln x$ and $x^6$ the unrestricted fit gives $f_{\rm c}=18.490(35)$ and $\chi^2=16.54$ for 20 degrees of freedom. At the coarsest spacing the two terms contribute $+20.1R_{\rm c}$ and $-10.8R_{\rm c}$ with $R_{\rm c}$ from this fit. Their coefficients have correlation $-0.999655$. Data generated from this fit give an RMS error of $0.0310$. At one end of the $\Delta\chi^2=1$ interval the two terms contribute $+44.0R_{\rm c}$ and $-23.9R_{\rm c}$ at the coarsest spacing and the RMS error reaches $0.0657$.

For the estimate in Table~\ref{tab:scope} we limit the magnitude of each additional bulk term at $x=1.5625$ to $h|R_{\rm c}|$ with $h=1$, using $R_{\rm c}=1/18.4596$ as a reference. At each pair of coefficients we refit the intercept and all other free parameters. We retain pairs with $\chi^2\leq18.238$, the largest value in the single-term tests. At each extreme of the refitted intercept we generate $50\,000$ samples as above. The second column below gives $f_{\rm c}$ with both coefficients free. The last three columns give the larger RMS error at the two extremes for each $h$.
\begin{center}
\begin{tabular}{@{}l@{\quad}r@{\qquad}r@{\quad}r@{\quad}r@{}}\toprule
 & & \multicolumn{3}{c}{RMS error in $f_{\rm c}$}\\
\cmidrule(l){3-5}
Extra terms & Unrestricted $f_{\rm c}$ & $h=0.5$ & $h=1$ & $h=2$\\\midrule
$x^5\ln x$, $x^6$        & 18.4903 & 0.00891 & 0.00962 & 0.01108\\
$x^6$, $x^7$             & 18.4871 & 0.00822 & 0.00907 & 0.01082\\
$x^5\ln x$, $x^5\ln^2x$ & 18.4923 & 0.00922 & 0.00956 & 0.01026\\
$x^6$, $x^6\ln x$        & 18.4884 & 0.00821 & 0.00864 & 0.00951\\\bottomrule
\end{tabular}
\end{center}
Fixing $f_{\rm c}=18.4596+0.030$ and fitting the other parameters at the same $\chi^2$ cutoff requires $h\geq11.8$ for all four pairs. The bound depends on the basis. Replacing $\ln x$ in the first row by $\ln(2x)$ or $\ln(x/2)$ leaves the unrestricted fit unchanged because $x^5$ is already present. Bounding each extra term over the sampled spacings at $h=1$ then gives RMS errors of $0.00875$ and $0.01080$. If we allow $\chi^2$ to exceed that of the dominant fit by $1$ or $2.30$, the largest RMS error for the original four pairs at $h=1$ becomes $0.01001$ or $0.01245$, respectively.

For each of the 13 original choices of the mean we fitted the same samples over the full range and over a restricted range. Restricting the two main fits to $x\leq1.05$ or $x\leq0.8$ raises the observed average by $0.0122$ or $0.0440$, respectively. Among samples with an accepted fit in both ranges, the fraction with an absolute shift at least as large was $21$--$39\%$ or $17$--$43\%$, respectively, depending on the mean.

\textit{Higher orders in the volume amplitudes.} We combine repeated measurements by inverse variance, leaving 23 geometries at nine spacings. At each spacing we subtract the mass in the smallest box from those in the larger boxes. We fit the 14 differences with their full covariance matrix. With Eq.~\eqref{eq:amplitude-13} truncated at cubic order we find $\chi^2=11.51$ for 10 degrees of freedom. Adding $x^4$ and $x^4\ln x$ to $b_{0,13}(x)$ gives $10.62$ for eight. This small change in $\chi^2$ motivates the cubic truncation.

For the full set of 31 masses we extend the dominant fit by $x^5\ln x$ and $x^6$ in the bulk and by $x^4$ and $x^4\ln x$ in each volume amplitude. We use the respective continuum values to bound the magnitudes of the new terms at $x=1.5625$. The bounds are $|R_{\rm c}|$ in the bulk and by $|b_j|$ in amplitude $j$, with $b_0=0.003802$ and $b_1=-0.001094$ from the dominant fit. We refit the original nine parameters and retain fits with $\chi^2\leq18.238$. At the lower and upper extremes of the refitted $f_{\rm c}$ the recovery test gives RMS errors of $0.01212$ and $0.02681$, respectively.

We then require the refitted $x^3$, $x^4$, $x^4\ln x$ and $x^5$ bulk terms and the analytic $x^3$ term in each amplitude to obey the same bounds. At the two extremes, $f_{\rm c}=18.44888$ and $18.48444$, the RMS errors are $0.01143$ and $0.02519$, respectively. At the upper end the analytic $x^3$ and $x^4$ terms in $b_{0,13}(x)$ nearly cancel, contributing $+0.95b_0$ and $-1.00b_0$ at $x=1.5625$.

We repeated the 7-site measurements at $g=0.4$ for $L/a=112,136,156,176$. As a check on our procedure we also repeated the first two sizes at $g=0.5$, retaining the published values there in all fits. Replacing the four $g=0.4$ crossings by ours gives {$18.4589(43)$}.

For a separate check at $g=0.4$ and $L/a=216,256$, we estimated the crossing uncertainties from their dependence on $\lambda L$, $x$ and the effective number of independent measurements in other published ensembles. Fitting the logarithm of the uncertainty to a linear function of the logarithms of these three variables gives $0.52$ and $2.95$ times the quoted uncertainties, respectively. Changing only these two uncertainties gives {$18.4606(44)$ with the published crossings and $18.4599(44)$} with the four replacements. Raising the minimum $\lambda L$ for the 7-site action to 20 or 25 shifts the joint estimate by less than $0.001$.

\Needspace{12\baselineskip}
\subsection{Continuum estimates in a common convention}\label{app:prd-continuum-comparison}

We express the published continuum results in Figs.~\ref{fig:vols}(b) and~\ref{fig:n1}(d) in $\overline{\rm MS}$ at $\bar\mu=u/3$ [Eq.~\eqref{eq:prd-action}]. For $N=2$ we use $r_{\rm c}/u^2$ directly. For $N=1$ we take $f_{\rm c}=1/(36r_{\rm c}/u^2)$. We propagate the quoted uncertainties to first order.

Kastening~\cite{Kastening3D} quotes $R_N=r_{\rm c}/[(N+2)u^2]$ at $\bar\mu=(N+2)u/12$. His seven-loop estimates in Table~V are $10^4R_1=4.047(51)$ and $10^4R_2=4.804(47)$. In our convention his Eq.~(18) reads
\begin{equation}
 \frac{r_{\rm c}}{u^2}\bigg|_{\bar\mu=u/3}
 =(N+2)\left[R_N+\frac{\ln[4/(N+2)]}{18(4\pi)^2}\right].
 \label{eq:prd-kastening-conversion}
\end{equation}
For $N=2$ the scales coincide. For $N=1$ the logarithm converts the result from $u/4$ to $u/3$.

Pelissetto and Vicari~\cite{PV} quote $\widehat C=0.003\,296(6)$ for $N=1$ and $0.004\,292(5)$ for $N=2$. Their Eqs.~(25)--(27) give
\begin{equation}
 \frac{r_{\rm c}}{u^2}\bigg|_{\bar\mu=u/3}
 =\widehat C+\frac{N+2}{576\pi^2}(1-4\ln 3).
 \label{eq:prd-pv-conversion}
\end{equation}
For $N=1$ this gives $f_{\rm c}=18.461(74)$. For $N=2$ their rounded $\widehat C$ gives $10^6 r_{\rm c}/u^2\simeq1903.6$, {{about $1.5$ above our lattice estimate} in the same units.} Figure~\ref{fig:vols}(b) uses their quoted critical mass ratio, $10^6 r_{\rm c}/u^2=1904(5)$.

Our ten-loop calculation with fixed parameters gives $\widehat C\simeq0.003\,296\,461$ and $0.004\,292\,360$, respectively. Half a unit in the last quoted digit of $\widehat C$ in Ref.~\cite{PV} corresponds to about $0.0061$ in $f_{\rm c}$ for $N=1$ and $0.5$ in $10^6 r_{\rm c}/u^2$ for $N=2$. Converting the printed values of $\widehat C$ in Ref.~\cite{PV} gives differences of only $0.0057$ and $0.36$ from our ten-loop results. The published digits of $\widehat C$ therefore do not establish which resummation is closer to the lattice result.

Sberveglieri, Serone, and Spada~\cite{SSS3D} use a quartic coupling $\lambda_{\rm S}=u/24$. Their Table~1 gives the resummed couplings $g_{\rm c}^{\rm MC}=\lambda_{\rm S}/\sqrt{r_{\rm c}}$ at $\bar\mu=8\lambda_{\rm S}=u/3$. The superscript denotes the convention used to compare with Monte Carlo data. We convert their values $1.08(3)$ for $N=1$ and $0.94(2)$ for $N=2$ using
\begin{equation}
 \frac{r_{\rm c}}{u^2}=\frac{1}{576(g_{\rm c}^{\rm MC})^2},\qquad
 f_{\rm c}=16(g_{\rm c}^{\rm MC})^2 .
 \label{eq:prd-sss-conversion}
\end{equation}

\FloatBarrier

\section{Matching and fit details for two-dimensional \texorpdfstring{$\phi^4$}{φ⁴} theory}\label{app:scalar}
The square lattice and the nearest-neighbor chain have the same continuum critical coupling but different slopes after matching. We first absorb the lattice corrections to the two- and four-point vertices into the mass and quartic coupling. We then calculate the part of the dispersion correction left over after that subtraction. Its scalar projection is twice as large on the square lattice as on the chain, and both slopes involve the same continuum sextic response. Appendix~\ref{sec:prd-methods-sextic} describes how we measure this response on the improved chain.

\textit{Square-lattice conventions.} In Eq.~\eqref{eq:square-lattice-action}, $U(\phi)$ is the on-site potential. Normal ordering at mass $\mu>0$ subtracts contractions of the free field at the same site~\cite{Chang}. On the square lattice this contraction is
\begin{equation}
 C_a(\mu)=\langle\phi_x^2\rangle_{0,\mu}
 =\int_{[-\pi,\pi]^2}\frac{d^2q}{(2\pi)^2}\,
 \frac{1}{s^2+4\sum_{\nu=1}^2\sin^2(q_\nu/2)},
 \label{eq:square-wick-covariance}
\end{equation}
with dimensionless momentum $q$. Writing $C=C_a(\mu)$, the generating function $\noo{e^{t\phi_x}}=\exp(t\phi_x-t^2C/2)$ gives
\begin{equation}
 \noo{\phi_x^2}=\phi_x^2-C,\qquad
 \noo{\phi_x^4}=\phi_x^4-6C\phi_x^2+3C^2.
 \label{eq:wick-polynomials}
\end{equation}
Thus, up to an additive constant, $U(\phi)=\mu_0^2\phi^2/2+\lambda\phi^4/4$ with bare mass parameter $\mu_0^2=\mu^2-3\lambda C_a(\mu)$. In the continuum we use the same Wick prescription with the regulated free continuum covariance at $\mu$.

\textit{Matching the two- and four-point vertices.} We first keep the normal-ordering mass $\mu$ fixed. To reproduce the lattice two- and four-point vertices at zero external momentum through order $\lambda^2$, we add the following terms to the continuum action,
\begin{equation}
 \int d^2x\left[\frac{\delta\mu^2}{2}\noo{\phi^2}
                +\frac{\delta\lambda}{4}\noo{\phi^4}\right].
 \label{eq:scalar-matching-terms}
\end{equation}
Let $\Gamma_r^{(n)}(0)$ be the one-particle-irreducible (1PI) vertex with all $n$ external momenta set to zero. Here $r$ denotes the lattice or continuum regulator. We evaluate the continuum vertex in the unshifted theory of Eq.~\eqref{eq:continuum-scalar-action}, so the difference between the two vertices determines the coefficients in Eq.~\eqref{eq:scalar-matching-terms}. In either regulator, normal ordering with the coincident free propagator $G_r(0)$ removes contractions within a vertex, where $G_r(x)=\langle\phi(x)\phi(0)\rangle_{0,r}$ at mass $\mu$. Our normalization gives a tree-level four-point vertex $4!\lambda/4=6\lambda$.

At order $\lambda^2$ the two-point sunset diagram has one external leg on each quartic vertex. The three interchangeable internal lines give a factor $1/3!$. The four-point bubble diagram has two external legs on each vertex. The three pairings of the external legs and the two interchangeable internal lines give a factor $3/2$. The two-point vertex is the inverse connected propagator. At zero source, $\mathbb Z_2$ symmetry makes the four-point vertex equal to minus the amputated connected four-point function. Thus
\begin{equation}
 \begin{aligned}
 \Gamma_r^{(2)}(0)&=\mu^2-\frac{(6\lambda)^2}{3!}S_r+O(\lambda^3),\\
 \Gamma_r^{(4)}(0)&=6\lambda-\frac{3(6\lambda)^2}{2}B_r+O(\lambda^3).
 \end{aligned}
 \label{eq:scalar-1pi-vertices}
\end{equation}
Here $S_r=\int_r G_r(x)^3$ and $B_r=\int_r G_r(x)^2$, with $\int_r$ denoting $a^2\sum_x$ on the square lattice and $\int d^2x$ in the continuum. In terms of the Fourier transform $\widetilde G_r(p)$, $B_r=\int_p\widetilde G_r(p)^2$. Here $\int_p$ denotes integration with measure $d^2p/(2\pi)^2$ over $[-\pi/a,\pi/a)^2$ on the lattice and $\mathbb R^2$ in the continuum. These integrals can also be read off from the connected free-field correlators
\begin{equation}
 \big\langle\noo{\phi^n(x)}\,\noo{\phi^n(0)}\big\rangle_{0,r,c}
 =n!\,G_r(x)^n,\qquad n=2,3 .
 \label{eq:wick-correlator}
\end{equation}
The subscripts $0$ and $c$ denote the free theory and the connected part, respectively. Taking the lattice value minus the continuum value ($\Delta$) at the same $\mu$ and $\lambda$ cancels the tree terms. Matching the remaining differences through order $\lambda^2$ gives
\begin{equation}
 \begin{aligned}
 \delta\lambda&=\tfrac16\Delta\Gamma^{(4)}(0)
 =-\tfrac92\lambda^2\,\Delta\!\int_r
 \big\langle\noo{\phi^2(x)}\,\noo{\phi^2(0)}\big\rangle_{0,r,c}
 =-9\lambda^2\Delta B,\\
 \delta\mu^2&=\Delta\Gamma^{(2)}(0)
 =-\lambda^2\,\Delta\!\int_r
 \big\langle\noo{\phi^3(x)}\,\noo{\phi^3(0)}\big\rangle_{0,r,c}
 =-6\lambda^2\Delta S .
 \end{aligned}
 \label{eq:scalar-vertex-shifts}
\end{equation}
The shifts in Eq.~\eqref{eq:scalar-vertex-shifts} change both the quartic coupling and the mass used for normal ordering. To account for the change in the normal-ordering mass, we either expand to first order in the shifts or solve for the new mass $\mu'$ without expanding.
For each square-lattice measurement we set $f=f_*(s)$ on the right-hand sides. The two resulting estimates of the corrected ratio are
\begin{align}
 F_{\rm lin}&=f+\delta\lambda/\mu^2-
    f\,\frac{\delta\mu^2/\mu^2}{1+3f/(4\pi)},\label{eq:prd-scalar-map-linear}\\
 F_{\rm nl}&=\frac{\lambda+\delta\lambda}{\mu^2 y},\qquad
 y=1+\frac{\delta\mu^2}{\mu^2}
   -\frac{3(\lambda+\delta\lambda)}{4\pi\mu^2}\ln y .\label{eq:prd-scalar-map-nonlinear}
\end{align}
Here $y=\mu'^2/\mu^2$. The nonlinear prescription implements the change of normal ordering exactly for the displayed vertex shifts and thus retains some terms of order $a^4$ and higher. To order $s^2$ the two prescriptions agree. Both give $F(f_*(s),s)=\fc+\rho s^2+\cdots$. We now determine $\rho$.

\textit{From the lattice dispersion to the residual shift.} The nearest-neighbor chain has a correction $-a^2(\partial_x^2\phi)^2/24$ to its spatial kinetic term~\cite{SteffensUrbach}. The square lattice has the same correction in both Euclidean directions. For the linear shift of a bulk scalar observable we need only the angular average. The spin-zero projections of $k_x^4$ and $k_x^4+k_t^4$ are $3(k^2)^2/8$ and $3(k^2)^2/4$, respectively. Thus the coefficient $e$ of $(\partial^2\phi)^2$ is $-a^2/64$ on the chain and $-a^2/32$ on the square lattice.

To replace this derivative operator by a local potential we apply the Schwinger--Dyson identity twice with a uniform source term $-h\int d^2x\,\phi$. Up to a field-independent trace, this gives
\begin{equation}
 \left\langle\int(\partial^2\phi)^2\right\rangle_h
 =\left\langle\int[U'(\phi)^2-\delta(0)U''(\phi)]\right\rangle_h-h^2{\cal V}.\label{eq:prd-scalar-dispersion}
\end{equation}
Here $\langle\cdot\rangle_h$ denotes the expectation value in this source, $\mathcal V$ is the volume and primes denote derivatives with respect to $\phi$. The term proportional to $\delta(0)$ is needed to cancel the change in the Wick subtraction. To see the cancellation, use a common regulator and write $G=(p^2+\mu^2)^{-1}$, $C=\int_p G$, $B=\int_p G^2=b/\mu^2$, and $J_0=\int_p1=\delta(0)$. The dispersion correction changes $G$ by $-2e(1-2\mu^2G+\mu^4G^2)$, hence $\delta C=-2e(J_0-2\mu^2 C+\mu^4 B)$. The resulting change $-3\lambda\,\delta C$ in the squared mass contains a power divergence. It cancels against the $J_0$ term in $e[(U')^2-J_0 U'']$. The remaining coefficients $d_4^{\rm red}$ and $d_2^{\rm red}$ of $\noo{\phi^4}/4$ and $\noo{\phi^2}/2$ are
\begin{align}
 d_4^{\rm red}/e&=8\mu^2\lambda+36\lambda^2 C,\\
 d_2^{\rm red}/e&=2\mu^4+6\lambda\mu^4 B+36\lambda^2 C^2 .
\end{align}
Part of this correction is already included in the vertex matching. Varying the propagator in the bubble and sunset gives $\delta B=e(-4C+6b)$ and $\delta S=e(-6C^2+10\bar S)$, with $b=1/(4\pi)$ and $\bar S=\mu^2 S_{\rm cont}$. In the sunset we use $\partial_{\mu^2}S_{\rm cont}=-S_{\rm cont}/\mu^2$ to sum the variations of its three lines. To avoid double counting, we subtract $-9\lambda^2\delta B$ and $-6\lambda^2\delta S$ from $d_4^{\rm red}$ and $d_2^{\rm red}$, respectively [Eq.~\eqref{eq:scalar-vertex-shifts}]. This cancels the remaining $C$ and $C^2$ terms.

At fixed field expectation value the source term in Eq.~\eqref{eq:prd-scalar-dispersion} gives $\Gamma_{\rm red}-\Gamma_{\rm lat}=e h^2$ to first order in $e$. Here $\Gamma_{\rm red}$ and $\Gamma_{\rm lat}$ are the effective potentials per unit volume after and before the reduction, respectively, and $h$ is the conjugate source at $e=0$. Matching the zero-momentum two-, four-, and six-point vertices of the reduced theory yields the residual shifts
\begin{align}
 d_2&=e(2\mu^4+6b\lambda\mu^2+60\bar S\lambda^2),&
 d_4&=e(8\lambda\mu^2+54b\lambda^2),&
 v_6&=e\lambda^2 ,\label{eq:prd-scalar-local-shifts}
\end{align}
where $\bar S=\mu^2 S_{\rm cont}=0.014\,842\,97$. The coefficients $d_2,d_4,v_6$ multiply $\noo{\phi^2}/2$, $\noo{\phi^4}/4$, and $\noo{\phi^6}$, respectively. For the chain the dimensionless sextic coupling is $w_{\rm lat}=v_6/\mu^2=-f^2s^2/64$, whose leading value on the critical line is $-\fc^2s^2/64$.

The mass and quartic shifts change the ratio through the same normal-ordering conversion as above. The sextic term changes its critical value. For a perturbation $v\noo{\phi^6}$, let $R_6$ denote the right derivative of the continuum critical ratio with respect to $v/\mu^2$ at $v=0$. After including $d_2$ and $d_4$, the corrected ratio must equal $\fc+R_6 v_6/\mu^2$ to this order. Solving for the slope of $F$ before these residual shifts gives
\begin{equation}
 \rho_{\rm chain}=-\frac{1}{64}\left[f^2R_6-6f-54bf^2+
           \frac{60\bar S f^3}{1+3bf}\right]_{f=\fc},\qquad
 \rho_{\rm square}=2\rho_{\rm chain}.
 \label{eq:residual-slope}
\end{equation}
At the reference coupling $f\simeq11.10$ used in the square-lattice fits~\cite{AnalysisArchive}, this gives $\rho_{\rm square}=8.1987-3.8503R_6$. Using the centered estimate $R_6=-0.7954(15)$ from the improved chain gives $\rho_{\rm square}\simeq11.2613$. The positive-source estimate gives $11.2581$.

We check the field-equation reduction of the dispersion correction independently using the coefficient $\ell_3$ of $(\lambda a^2)^3$ in $a^2\delta\lambda$. The reduction gives $s^2\ell_3\to0.064\,117$ on the chain and $0.128\,235$ on the square lattice. Direct extrapolations of the lattice integrals give $0.064\,118$ and $0.128\,235$, respectively.

\subsection{Logarithmic corrections on the square lattice}\label{sec:prd-square-logs}

The square-lattice extrapolations require the two highest powers of $L_s=\ln(1/s)$ at order $s^4$. We write
\begin{equation}
 F-\rho s^2=\fc+s^4(c_3 L_s^3+c_4 L_s^4+\cdots).
\end{equation}
Two effects determine $c_3$ and $c_4$. Let $n_3(s)$ denote the coefficient of $(\lambda a^2)^3$ in $a^2\delta\mu^2$ and $[n_3]_{L_s^j}$ the coefficient of $s^0L_s^j$ in its small-$s$ expansion. The term with $j=3$ contributes $f^3s^4[n_3]_{L_s^3}L_s^3$ to $\delta\mu^2/\mu^2$. The conversion between normal-ordering prescriptions also generates products of the order-$s^2$ shifts. Under the assumptions of local matching and a smooth critical surface, the mass term is the only source of a new cubic logarithm. The nonlinear prescription already incorporates the products of lower-order shifts, giving $c_3=f^4[n_3]_{L_s^3}/(1+3bf)$ and $c_4=0$.

We obtain $[n_3]_{L_s^3}=99/(256\pi^3)$ below. At the reference coupling used above, $F_{\rm nl}-F_{\rm lin}=s^4(32.995L_s^3+6.543L_s^4+\cdots)$. Hence $(c_3,c_4)=(51.875,0)$ for the nonlinear prescription and $(18.880,-6.543)$ for linear matching.

\textit{Cubic logarithm in the mass shift.} In lattice units the kinetic term is $4\sin^2(p_x/2)+4\sin^2(p_t/2)$. We expand both sine terms before averaging over angles so that the product of the two dispersion corrections is included. Here $G(p)$ is the free momentum-space propagator in lattice units for either regulator, with mass $s$. Setting $B(p)=\int_q G(q)G(q+p)$, we obtain
\begin{align}
 n_3 &=54\Delta I_A+18\Delta I_B-108\Delta B\,S_{\rm cont}
             -18\Delta S\,B_{\rm cont},\\
 I_A&=\int_p G(p)B(p)^2,\qquad
 I_B=-\tfrac12\int_p B(p)\,\partial_{s^2}B(p).
\end{align}
Here $\Delta B$ is evaluated at $p=0$. The highest logarithm comes from three ordered momentum integrations in the shell $s\ll |p|\ll1$. Put $r=|p|$, $z=r^2$, $\ell=\ln(r/s)$, $H=\ln(1/r)$ and $g=r^2G(p)|_{s=0}=1+Az+Ez^2+\cdots$. With $\boldsymbol n=\boldsymbol p/r$, $A=\sum_\nu n_\nu^4/12$ and $E=A^2-\sum_\nu n_\nu^6/360$. The logarithmic parts of $B(p)$ and of the order-$s^0$ term in $-\partial_{s^2} B(p)$ are $(i\ell+hH)/(\pi r^2)$ and $(j\ell+kH)/(\pi r^4)$, respectively. The two soft endpoints of the bubble give the $\ell$ terms. Expanding its lines at loop momentum much larger than $r$ gives the $H$ terms. Writing $\langle\cdot\rangle$ for the angular average and primes for angular derivatives, the required coefficients are
\begin{align}
 i&=g,\qquad h=\langle A\rangle z+\langle E-(A')^2/8\rangle z^2,\\
 j&=g^2+1+\tfrac14 A''z+(E+E''/4)z^2+2\langle A\rangle zg,\qquad
 k=3\langle E+A^2\rangle z^2 .
\end{align}
Only the angular mean of the $z^2$ coefficient of $h$ is needed here. The radial integrals of $\ell^2,H^2,\ell H$ over $dr/r$ give $L_s^3/3,L_s^3/3,L_s^3/6$, respectively. Thus the coefficients of $z^2$ in $\langle g(i^2+ih+h^2)\rangle/6$ and $\langle 2ij+ik+hj+2hk\rangle/24$ give $\pi^3[I_A]_{L_s^3}=17/3072$ and $\pi^3[I_B]_{L_s^3}=5/1024$. Their weighted sum gives $99/256$. Retaining the spatial difference alone gives $9/64$ on the chain.

For the change of mass convention define $D=1+3f/(4\pi)$, $U=\delta\mu^2/\mu^2$ and $V=\delta\lambda/\lambda$. Expanding Eq.~\eqref{eq:prd-scalar-map-nonlinear} to second order in $U,V$ gives
\begin{equation}
 F_{\rm nl}-F_{\rm lin}
 = f\left[\frac{D+1}{2D^3}U^2-\frac{UV}{D^2}\right]
 +O((|U|+|V|)^3).
\end{equation}
Since $U$ starts with $s^2$ times a quadratic polynomial in $L_s$ and $V$ with $s^2$ times a linear polynomial, this term changes the two highest logarithms in the first-order prescription. The angular average fixes the cubic logarithm in the mass shift. The conversion from $F_{\rm nl}$ to $F_{\rm lin}$ then changes its coefficient in the critical coupling and generates the quartic logarithm.

The fit to the data of Vanhecke \textit{et al.}~\cite{VVA} in Appendix~\ref{sec:prd-vanhecke-refit} also uses the coefficient of $s^4L_s^2$. This coefficient requires the subleading part of the three-loop integral. After subtracting the power terms and the cubic logarithm from $n_3$, we fit the remainder to a quadratic in $L_s$ with terms suppressed by $s^2$. On the square lattice the numerical integral gives $[n_3]_{L_s^2}=0.0499(2)$, consistent with the analytic value $(-945/2048+1485\ln2/512)/\pi^3=0.049\,956\,72$, which we use in the fits. Its contribution to the nonlinear critical coupling is $f^4[n_3]_{L_s^2}/(1+3bf)$, by the same mass conversion as for the cubic logarithm.

To see how the lower-order shifts enter, let $G$ denote the dimensionless quartic ratio after matching all local terms and changing the ordering mass, minus $R_6$ times the induced dimensionless sextic coupling. For the double logarithm we may impose $G(f_*,s)=\fc$ because the other critical responses at order $s^4$ carry fewer than two logarithms. Holding $f$ fixed, we expand both $G$ and the two-loop map $F_{\rm nl}$ as $f+s^2G_1+s^4G_2+\cdots$ and $f+s^2F_1+s^4F_2+\cdots$, respectively, with $L_s$ kept in the coefficients. The leading slope is $F_1-G_1=\rho_{\rm square}(f)$ from Eq.~\eqref{eq:residual-slope} before setting $f=\fc$. Since $f_*=\fc-s^2G_1+\cdots$, the coefficient on the critical line is
\begin{equation}
 c_2=\big[F_2-G_2-G_1\,\partial_f\rho_{\rm square}\big]_{L_s^2,\,f=\fc}.\label{eq:prd-square-double-log}
\end{equation}
For the square lattice the $s^4L_s^2$ coefficients in the matched fractional shifts of the squared mass and quartic coupling, before changing the ordering mass, are $0.017\,810\,36 f^2+0.051\,444\,89 f^3$ and $0.099\,738\,04 f^2$, respectively. With the analytic double logarithm, expanding the change of ordering mass gives $c_2=74.402$ at $f=11.099\,705$ and the centered $R_6$. In our refits of the published Monte Carlo data we fix only the cubic and quartic logarithms at this order.

\subsection{Refit of the four scaling curves of Vanhecke \textit{et al.}}\label{sec:prd-vanhecke-refit}

Vanhecke \textit{et al.}~\cite{VVA} obtained $\fc$ by collapsing data from both sides of the transition onto four scaling curves. Our refit changes the critical line used to define the horizontal scaling variable. This requires the coupling and the four observables for each run. We requested the run-level data from the authors. For the analysis reported here we reconstructed the points from their vector figures by reading the marker centers and calibrating each axis against its ticks.

Their Fig.~2 gives $u=\lambda a^2$ and $z=\lambda/\mu_R^2$, where $\mu_R$ is their renormalized mass parameter. Their Fig.~4 shows the rescaled correlation length, magnetization, cubic moment, and entanglement entropy. In all four panels of Fig.~4, markers at the same position in the drawing order have the same horizontal coordinate $X_0$ to within $10^{-4}$.

The two figures have no common run labels. A third plot, \texttt{fitplot.pdf} in the \href{https://arxiv.org/src/2104.10564v3}{authors' arXiv source files}, gives the same correlation-length ordinates in the same order but slightly different abscissae $X_1$. We assumed that the two plots use the same finite-entanglement scale $\Delta$ for a given run and differ in their critical lines $h_0(u)$ and $h_0(u)+d(u)$. Eliminating $\Delta$ gives a relation we can use to pair points,
\begin{equation}
 X_0=\frac{z-h_0(u)}{\Delta},\qquad
 X_1=\frac{z-h_0(u)-d(u)}{\Delta},\qquad
 [z-h_0(u)](X_0-X_1)=X_0\,d(u).
 \label{eq:prd-vva-pair}
\end{equation}
We placed the orange markers of Fig.~2 before the blue ones, preserving the order within each color. In blocks of 64 blue markers we compared the ranks of $z$ and $X_0$ at offsets of up to 16 positions. We kept a block if its highest Spearman rank correlation exceeded 0.90 and was more than 0.40 above the next highest. This gave 1,944 initial pairs. On these pairs we fitted $h_0$ and $d$ using $1,u\ln u,u,u^2\ln^2u,u^2\ln u,u^2$.

We then aligned the two sequences in drawing order, minimizing the mismatch in Eq.~\eqref{eq:prd-vva-pair} with a penalty for skipping a marker. Calibrating on either half of the initial pairs and varying the penalty gave the same 2,072 candidate pairs (2,007 blue and 65 orange). To recover $\Delta$ we refitted both functions on these pairs, omitting $u^2\ln^2u$ from $h_0$ as in the authors' horizontal scaling variable, and used $\Delta=(z-h_0)/X_0$.

For the new fit we kept these scales and the four plotted ordinates. We replaced $X_0$ by $X=[z-h(u)]/\Delta$, where $h(u)$ is the critical coupling at the given $u$. We determined the same line $h$ from all four observables using the nonlinear map in Eq.~\eqref{eq:prd-scalar-map-nonlinear},
\begin{equation}
 F_{\rm nl}(h(u),s)=\fc+\rho_{\rm square}s^2+
 s^4(d_0+d_1L_s+c_2L_s^2+c_3L_s^3),\qquad s^2=u/h(u).
 \label{eq:prd-vva-line}
\end{equation}
We fitted $\fc,d_0,d_1$, evaluating $\rho_{\rm square},c_2,c_3$ at each trial $\fc$ with $R_6=-0.7954$ [Eqs.~\eqref{eq:residual-slope} and \eqref{eq:prd-square-double-log} and the cubic logarithm derived above]. For each observable we fitted a separate cubic B-spline in $\operatorname{arsinh}[(X+7)/2]$, with interior knots $-6+0.45j$ for $j=0,\ldots,26$ and end knots at $\pm15$, each repeated four times. For each trial critical line we alternated least-squares fits of the splines with local perpendicular projections of the points onto the four curves. We minimized the sum of squared distances in the $(X,Y)$ plane, with $Y$ the plotted ordinate for each observable, omitting the entropy marker on the upper edge of its panel.

The fitted intercept increases as we admit coarser lattices. For $u_{\max}=0.03$, $0.05$, and $0.10$ we find $\fc=11.09896$, $11.09956$, and $11.09998$, respectively. Their equal-weight mean is $11.09950$. In an eight-group jackknife we delete all observables for a given run together. Combining the jackknife uncertainty ($0.00024$) and the standard deviation across cuts ($0.00042$) in quadrature gives $0.00048$. This measures sensitivity to the sample of runs and the fit range conditional on the reconstructed coordinates. It excludes uncertainty in the reconstruction and systematic effects of finite bond dimension.

The abscissae give $h_0(0)=11.09713$ for one plotted collapse. Fitting the five terms of $h_0$ freely with our splines gives $11.09459$. Only the cubic moment passes the extrapolation check in this case. The plots do not specify all 268 accepted fits of Ref.~\cite{VVA}.

We repeated the matched fit on the 2,007 blue runs alone. Of the four observables, only the magnetization and cubic moment had a smaller mean distance to the fitted curve on the 65 finest runs than on the training sample. Ref.~\cite{VVA} requires this for all four.

When we let the coefficient of $s^4L_s^2$ vary, the same three cuts give $11.09749$, $11.09845$ and $11.09937$, respectively. Averaging all six fits gives $11.09897\pm0.00088$.

\subsection{Fit ranges and uncertainties for square-lattice critical couplings}\label{sec:prd-square-fit-checks}
We reanalyze the infinite-volume Monte Carlo critical ratios $X$ in Table~II of D\"urr and Kiel~\cite{DK}. For each tabulated $\widehat\lambda=\lambda a^2$, we set $s=\sqrt{\widehat\lambda/X}$ and propagate the quoted uncertainty in $X$ at fixed $\widehat\lambda$. From the corrected ratio $F$ we subtract $11.2613\,s^2+s^4(c_3 L_s^3+c_4 L_s^4)$, with $L_s=\ln(1/s)$ and the cubic and quartic logarithms derived above. We fit the result by weighted least squares to a constant $\fc$ plus a remainder chosen from zero, $d_0s^4$, $s^4(d_0+d_1L_s)$, $s^4(d_0+d_1L_s+d_2L_s^2)$, $d_0s^4+d_6s^6$, or $s^4(d_0+d_1L_s)+d_6s^6$.

We evaluate $c_3$ and $c_4$ at $\fc=11.099\,705$ for each prescription. The intercept in the fit remains free.

For each remainder we vary the largest $\widehat\lambda$, counting each distinct set of points once. We use the cuts and weights of Sec.~\ref{sec:prd-fit-average}, with $N_{\rm cut}$ counting the omitted Monte Carlo points. Table~\ref{tab:prd-square-fits} gives the weighted mean and the two contributions to its uncertainty. The first two rows use $R_6=-0.7954$. In the last row we replace $11.2613$ by $8.1987$ in the subtraction, keeping the nonlinear map and the higher logarithms unchanged.

\begin{table}[htbp]
\centering
\caption{Square-lattice Monte Carlo extrapolations at fixed $\rho_{\rm square}$. The two uncertainty columns give the square root of the mean within-fit variance and the standard deviation of the fitted intercepts, using the same weights. The final column counts retained fits among distinct fits with positive residual degrees of freedom.}
\label{tab:prd-square-fits}
\begin{tabular}{lrrrr}
\toprule
 & & \multicolumn{2}{c}{Uncertainty contributions} &\\
\cmidrule(lr){3-4}
Map and fit range & $\fc$ & Within fits & Between fits & Retained\\
\midrule
First order, up to 11 points & 11.098\,630 & 0.000\,848 & 0.000\,991 & 26/46\\
Nonlinear, up to 8 points & 11.099\,122 & 0.000\,917 & 0.000\,876 & 20/28\\
Same, omitting $R_6$ in the slope & 11.101\,790 & 0.001\,135 & 0.000\,798 & 13/28\\
\bottomrule
\end{tabular}
\end{table}

All 13 fits retained with the smaller slope also pass the cut with the full slope. In each of these fits the intercept rises when we omit the sextic contribution. The increases range from $0.00102$ to $0.00407$. Restricting both averages to the 13 common fits and using the normalized weights from the full slope for both gives an increase of $0.00277$. The shift thus persists at fixed weights. The counts of accepted fits do not give odds for the two slopes.

For a free slope we include an $s^2$ term in each nonlinear fit and repeat the selection and weighting. Of the 24 fits with positive residual degrees of freedom, 22 pass. The weighted estimates are $\rho_{\rm square}=9.9(4.8)$ and $\fc=11.0995(34)$. Giving the 20 retained fits at $\rho_{\rm square}=11.2613$ equal weights gives $11.0993(16)$.

\textit{Replacing the published critical ratios at zero sextic coupling.} We chose $s=\sqrt{\widehat\lambda/X_{\rm pub}}$ from the four published central ratios $X_{\rm pub}$ at $\widehat\lambda=0.05,0.03,0.02,0.01$. At each of our four spacings we vary $X$ at fixed $s$ in the matching map. For the widths we combine statistical and volume uncertainties in quadrature before applying the derivative of the map, treating the four spacings as independent. The matched differences in this order are $0.00118$, $0.00219$, $0.00190$ and $0.00046$. Dropping each spacing in turn and recomputing the weighted mean gives $0.00129$ to $0.00179$. Taking our propagated volume uncertainties $v_i$ as fully correlated instead gives $0.00158(64)$ by generalized least squares, with $v_i v_j$ added to the diagonal statistical covariance. For our alternative volume fits with powers $L_{\rm box}^{-2}$ and $L_{\rm box}^{-3}$ the differences average $0.00087(44)$ and $0.00170(44)$, respectively, using statistical widths alone.

For comparison, at nominal $\widehat\lambda=0.03$ the bare critical ratios from Ref.~\cite{DK}, our Monte Carlo simulations and the transfer matrix are $10.82914(72)$, $10.83118(48)$ and $10.831284(14)$, respectively. At $0.01$ they are $10.9701(14)$, $10.97055(54)$ and $10.969780(12)$.

For the continuum extrapolation we retain the nominal $\widehat\lambda$ of the corresponding published point only to define the cuts. We apply the same six remainders, remove duplicate cuts, require positive residual degrees of freedom and recompute the weights. All four eligible fits to our points pass, as do 22 of 28 fits after substitution in the eight-point sample. Repeating the eight-point analysis using only statistical uncertainties and replacing the volume extrapolation by $L_{\rm box}^{-2}$, $L_{\rm box}^{-3}$ or the largest box alone gives $11.10007(30)$, $11.10086(39)$ or $11.10110(30)$, respectively.

The two prescriptions initially used different ranges because direct iteration of the nonlinear matching equation converged only for the eight rows with $\widehat\lambda\le0.35$. Bracketing the root in $\ln y$ in Eq.~\eqref{eq:prd-scalar-map-nonlinear} lets us compare them on identical data. Restricting the first-order fits to those eight rows gives $11.098\,586\pm0.001\,487$. Extending the nonlinear fits to all eleven gives $11.099\,079\pm0.001\,244$. The nonlinear intercept is higher on both ranges.

Our nonlinear fit to the eleven points digitized from Fig.~3 of Delcamp and Tilloy~\cite{DT} gives $11.0945(21)$. Their interval spans three extrapolations with uncertainties. Ours combines the conditional widths and the weighted spread in the intercepts.

Their point at $\widehat\lambda=0.010$ lies $0.00485$ below the Monte Carlo value for the same action. Omitting it and recomputing the weights raises the intercept to $11.0984(11)$. The number of accepted fits rises from five to nine out of twelve.

Delcamp and Tilloy~\cite{DT} used the result at bond dimension $\chi=110$ with the standard deviation over five bond dimensions, varying the Gilt truncation threshold with $\chi$. A bias common to these settings would not affect this estimate of the uncertainty. The size of this bias at $\widehat\lambda=0.010$ is unknown.

For Fig.~\ref{fig:prd-chain-comparison} we also refit the Monte Carlo data in Table~II of Schaich and Loinaz~\cite{Schaich} and the tensor-network data of Kadoh \textit{et al.}~\cite{Kadoh}. For each of the five couplings in Fig.~7 of Kadoh \textit{et al.}, we used the endpoints in their Table~1 to compute the midpoint and half-width of the plotted interval. Both refits use the nonlinear prescription with the same subtraction, remainders and weights. For the Delcamp--Tilloy, Schaich--Loinaz and Kadoh data we use a diagonal covariance matrix whose entries are the squared half-widths of the uncertainty bars. For the tensor-network data we use the Akaike weights as the averaging prescription described in Sec.~\ref{sec:prd-fit-average}.

Schaich and Loinaz quote $10.8^{+0.10}_{-0.05}$. With the same upper limit $\widehat\lambda\leq0.35$ as for the nonlinear fit to the D\"urr--Kiel data, six of their nine points remain and we obtain $10.95(13)$. Allowing all nine points gives $11.009(94)$. The estimate of Kadoh \textit{et al.} rises from $10.913(56)$ to $11.045(58)$.

\subsection{Gap fits and continuum extrapolation on the improved Hamiltonian chain}\label{sec:prd-chain-gap}
At each spacing in Table~\ref{tab:fd8-estimators} we measure the signed gap of Eq.~\eqref{eq:scalar-signed-gap} at twelve couplings. We take $f=f_0\pm\{0.20,0.35,0.55,0.80,1.10,1.50\}$, with the centers $f_0$ in Table~\ref{tab:gap-input}. The offsets from the fitted zero thus range from about $0.20$ to $1.50$. The particle and kink measurements use separate ground states. We divide the signed energies in lattice units by $s$ to obtain the dimensionless gap.

At each coupling we use the last three bond dimensions $D$ to estimate the remaining change from a fit to $g_\infty+A D^{-p}$, where $g$ denotes the signed gap in units of $\mu$. We extrapolate only if the successive changes have the same sign and the fitted exponent lies in $0.5<p<12$. We take the magnitude of the extrapolation as the uncertainty. Otherwise we use the last measurement and assign the magnitude of the last change as its uncertainty. In both cases the minimum gap uncertainty is $10^{-9}$. This rule gives convergence estimates, with no assumed sampling law.

With $t=f-f_*(s,0)$, we fit $\sum_{k=1}^n a_k t^k$ for $n=3,\ldots,6$, either alone, with $t^3\ln|t|$, or with both $t^3\ln|t|$ and $t^4\ln|t|$. We impose a common limiting slope on both sides. We use all twelve couplings, omit the two outermost, or omit the two or four nearest to the preliminary zero from linear interpolation. We apply Sec.~\ref{sec:prd-fit-average} to the 45 fits with positive residual degrees of freedom at each spacing. The archive lists every retained range, degree and number of logarithms.

\begin{table}[htbp]
\centering
\caption{Reconstruction of the seven gap zeros. $D_{\rm p}$ and $D_{\rm k}$ are the largest bond dimensions for particle and kink. The last five columns are in units of $10^{-6}$ in $f$. The two widths measure propagated gap uncertainties and the spread among fits. The changes relative to Table~\ref{tab:fd8-estimators} use the largest $D$ without extrapolation ($\delta_D$), particles alone ($\delta_{\rm p}$) or kinks alone ($\delta_{\rm k}$).}
\label{tab:gap-input}
\small
\begin{tabular}{@{}rrrrrrrrrr@{}}\toprule
$s$ & $f_0$ & $D_{\rm p}$ & $D_{\rm k}$ & Fits & Propagated & Spread & $\delta_D$ & $\delta_{\rm p}$ & $\delta_{\rm k}$\\\midrule
0.200 & 11.45 & 96 & 96 & 8 & 0.97 & 0.62 & $+0.38$ & $-5.9$ & $-6.2$\\
0.140 & 11.29 & 128 & 96 & 19 & 1.98 & 1.15 & $-0.54$ & $-4.0$ & $-7.5$\\
0.120 & 11.25 & 160 & 128 & 21 & 0.70 & 0.38 & $-0.35$ & $-14.5$ & $-2.9$\\
0.100 & 11.21 & 192 & 128 & 22 & 1.77 & 1.08 & $-0.27$ & $-19.5$ & $-11.0$\\
0.085 & 11.18 & 256 & 128 & 22 & 1.55 & 0.86 & $+0.45$ & $+11.3$ & $-28.4$\\
0.070 & 11.16 & 256 & 128 & 23 & 3.19 & 1.69 & $+1.08$ & $+11.7$ & $-9.7$\\
0.050 & 11.13 & 256--320 & 160--192 & 28 & 4.11 & 2.34 & $-0.41$ & $-11.1$ & $-15.0$\\\bottomrule
\end{tabular}
\end{table}

For the last two columns of Table~\ref{tab:gap-input} we fit each set of six gaps separately to a cubic with a $t^3\ln|t|$ term. Each branch has its own zero and slope. These are extrapolations from one side, with just one residual degree of freedom. A quartic without the logarithm gives a second check. Neither fit is used to select the two-sided forms. At $s=0.05$ the three points closest to the zero on each side use the higher of the two maximum dimensions listed.

The free dispersion agrees with the continuum through order $(ka)^{16}$. We fit the matched ratios using Eq.~\eqref{eq:fd8-continuum-fit}. For the nonlinear and linearized three-loop maps we take $Q=0$, $a_6s^6$, $b_6s^6L$, $s^6(a_6+b_6L)$, or $a_6s^6+a_8s^8$, with $L=\ln(1/s)$. For the nonlinear two-loop map we use $Q=0$, $b_4s^4L$, $s^4(b_4L+c_4L^2)$, or $b_4s^4L+a_6s^6$.

In each fit we invert the map to predict $f_*(s,0)$ at the retained spacings and minimize the sum of squared residuals divided by the corresponding quasiparticle variances in Table~\ref{tab:fd8-estimators}. We successively omit the coarsest spacing. Of the 53 fits with positive residual degrees of freedom, 25 pass the $\chi^2$ cut in Sec.~\ref{sec:prd-fit-average}. We use the weights given there to average the tensor-network estimates, counting the omitted spacings in $N_{\rm cut}$.

For the gap fit, the within-fit and between-fit contributions to the conditional width are $4.92\times10^{-6}$ and $8.72\times10^{-6}$, respectively. {We repeat the selection and averaging after removing each of the seven spacings in turn. The largest change, $2.6\times10^{-6}$, occurs when we omit the coarsest spacing, $s=0.200$, giving $\fc=11.099\,707(10)$. Omitting two spacings at a time gives shifts between $-7.6$ and $+5.8$ in units of $10^{-6}$ over the 21 pairs.}

We repeated the extrapolation in bond dimension at all 84 combinations of spacing and coupling, then refitted the seven zeros and the continuum limit. Omitting the largest $D$ at each coupling shifts $\fc$ by $+0.3\times10^{-6}$ and increases the conditional width to $16.7\times10^{-6}$. Replacing the power law by $g_\infty+A\exp(-kD)$ with $k>0$ shifts $\fc$ by $-3.2\times10^{-6}$. We use the same rule for assigning gap uncertainties and keep the largest-$D$ value when the last three points admit no such fit. Combining the exponential estimates with the original power-law uncertainties on the gaps shifts $\fc$ by $+24\times10^{-6}$. These tests use the same states and cannot exclude a common bias.

To test sensitivity to a common bias, we displace all seven $f_*$ by the same amount before matching. We use $34\times10^{-6}$ in either direction, {the change on omitting the variance extrapolation in the original two-length open-chain calculation at $s=0.070$ below.} The open-chain comparison sets a scale for this test. The bias of the infinite-chain method is unknown. If we shift all seven gap zeros by the same amount, $\fc$ changes by nearly that amount. Increasing the uncertainties of the seven points independently has a different effect (Table~\ref{tab:gap-stability}).

\begin{table}[htbp]
\centering
\caption{Continuum extrapolations of the improved-chain gap zeros. Each row follows the same selection rule unless indicated otherwise. The separate branches use the propagated widths of their individual extrapolations. The last column is the shift from the first row.}
\label{tab:gap-stability}
\begin{tabular}{@{}lrrr@{}}\toprule
Choice & Fits & $\fc$ & $10^6\,\delta\fc$\\\midrule
Reference & 25 & $11.099\,705(10)$ & 0\\
No $\chi^2$ cut & 53 & $11.099\,705(10)$ & $+0.1$\\
Equal weights & 25 & $11.099\,709(11)$ & $+3.9$\\
Without $s=0.200$ & 22 & $11.099\,707(10)$ & $+2.6$\\
Nonlinear three-loop map & 8 & $11.099\,717\,3(59)$ & $+12.7$\\
Linearized three-loop map & 11 & $11.099\,700\,9(45)$ & $-3.7$\\
Largest $D$ without extrapolation & 24 & $11.099\,703(9)$ & $-1.2$\\
Extra $10^{-5}$ in quadrature per zero & 39 & $11.099\,708(17)$ & $+3.9$\\
Extra $2\times10^{-5}$ per zero & 43 & $11.099\,711(27)$ & $+6.7$\\
Common shift $-34\times10^{-6}$ & 25 & $11.099\,671(10)$ & $-33.9$\\
Common shift $+34\times10^{-6}$ & 25 & $11.099\,738(10)$ & $+33.9$\\
Particle only, cubic with logarithm & 41 & $11.099\,718(41)$ & $+13.7$\\
Kink only, cubic with logarithm & 45 & $11.099\,692(67)$ & $-12.3$\\
Particle only, quartic & 41 & $11.099\,704(33)$ & $-0.6$\\
Kink only, quartic & 45 & $11.099\,706(60)$ & $+1.2$\\\bottomrule
\end{tabular}
\end{table}

\FloatBarrier
\begin{samepage}
\leavevmode\phantomsection\label{par:prd-open-chain}%
\textit{Open-chain check.} We set the field to zero outside the $N$ sites of the open chain, preserving the $\mathbb Z_2$ symmetry. Let $E_0$ be the ground-state energy and $E_1,E_2$ the two lowest energies in the odd sector. At the Ising fixed point with free boundaries, the gaps $\Delta_i=E_i-E_0$ correspond to the conformal weights $1/2$ and $3/2$~\cite{CardyBoundary}. We therefore define $f_N$ by $\Delta_2/\Delta_1=3$, or equivalently by the zero of
\begin{equation}
 G(f,N)=\Delta_2-3\Delta_1=E_2-3E_1+2E_0 .
\end{equation}
\end{samepage}

At the infinite-chain critical coupling $f_*(s,0)$, the leading boundary correction shifts the effective length of the chain from $N$ to $N+\delta$ in both gaps~\cite{LiuBoundary}. The common factor $1/(N+\delta)$ cancels in their ratio. Bulk operators of scaling dimension four can shift the gaps by $O(N^{-3})$, leaving an $O(N^{-2})$ correction to the ratio. Its slope with respect to $f$ grows as $N^{1/\nu}=N$ in the Ising universality class. Thus restoring the ratio to three requires a shift of order $N^{-3}$ [Eq.~\eqref{eq:prd-volume-scaling} with $Y_\star=Y_\infty=3$ and $\omega=2$]. We extrapolate $f_N$ linearly in $N^{-3}$ at fixed $s$.

At $s=0.070$ we bracket the zero of $G$ with two couplings for each of $N=384,512$. Of the three states, the second odd state has the largest energy variance, $V_2=\langle H^2\rangle_2-\langle H\rangle_2^2$. At each $(N,f)$ we use bond dimensions $D=128,160$ to extrapolate $G$ linearly in $V_2$ to zero variance. We then interpolate the two extrapolated values of $G$ linearly in $f$ at each length. The resulting zeros, $f_{384}=11.160\,622$ and $f_{512}=11.159\,529$, give $11.158\,731$ at infinite length, compared with $11.158\,697$ using $D=160$ alone.

{We subsequently added $N=640$ and extended all three lengths to $D=192$. Extrapolating in $V_2$ with $D=160,192$ gives $f_{384}=11.160\,622$, $f_{512}=11.159\,529$ and $f_{640}=11.159\,136$. The linear fit in $N^{-3}$ gives $11.158\,728\,2$, compared with $11.158\,712\,8$ at $D=192$ alone.}

The slopes of $G$ versus $V_2$ from $D=128,160$ are $14$--$19\%$ smaller than those from $D=112,128$. {We use the open chains to check the quasiparticle result in Table~\ref{tab:fd8-estimators} and to set the scale of the common and spacing-dependent shifts below. They do not enter the central value of $\fc$.}

At $s=0.200$ we interpolate $G$ quadratically in $f$ at each of $N=128,256$ and extrapolate in length at fixed $D$. The result at $D=96$ is $11.448\,511$, which is $0.000\,084$ higher than at $D=64$.

\Needspace{5\baselineskip}
{
\textit{Tests with shifts of the gap zeros.}
We test the extrapolation from the seven gap zeros using 12 sets of mean values for the seven zeros. Three come from the fits that pass the cut with all seven spacings. For each three-loop map we also take $Q(s)=s^6(a_6+b_6L)+a_8s^8$ in Eq.~\eqref{eq:fd8-continuum-fit}. For the two-loop map we take $Q(s)=s^4(b_4L+c_4L^2)+a_6s^6$. For each of these three extensions we use the best fit and two more fits in which we displace the last coefficient by one fitted width in either direction and refit the others. Each displacement increases $\chi^2$ by one.

For each set of means we generate $10\,000$ samples by adding independent Gaussian shifts with the widths of the seven zeros in Table~\ref{tab:fd8-estimators}. We also try all $2^7$ choices of signs for shifts of exactly one width at each spacing. These tests probe sensitivity to the estimated numerical uncertainties. We have no sampling law for the finite-$D$ corrections.

Before matching, we add a bias $10^{-6}A\,P(s)$ to the bare ratios, with $A=0,\pm15.432,\pm34$. The two nonzero magnitudes come from omitting the variance extrapolation at $s=0.070$ with three and two lengths, respectively. For each sample we repeat all 53 fits, the cut and the weighting. We compare with the continuum limit of the generating fit before adding the bias.

In the first test we normalize each profile to unity at the finest spacing, $s=0.050$. The constant profile tests a common bias. The other two allow the bias to grow on finer lattices while keeping its maximum fixed. The table gives the largest RMS deviation in units of $10^{-6}$ over the generating fits and both signs at $|A|=34$.
\begin{center}
\begin{tabular}{@{}l@{\qquad}r@{\qquad}r@{}}
\toprule
$P(s)$ & Gaussian shifts & All sign choices\\
\midrule
$1$ & 42.19 & 42.09\\
$(0.200-s)/0.150$ & 44.59 & 44.71\\
$0.050/s$ & 48.61 & 49.05\\
\bottomrule
\end{tabular}
\end{center}
For $A=0$ the two maxima are $10.59$ and $10.43$. For $|A|=15.432$ they are $26.71$ and $26.89$ over the three profiles. At least $96.77\%$ of the Gaussian samples and all sign choices retain a fit. The largest RMS deviation, $49.05\times10^{-6}$, comes from the extended two-loop fit with the lower $a_6$ and $A=+34$ for $P(s)=0.050/s$. This test bounds the imposed bias at every spacing.

Alternatively, normalizing $P(s)=0.070/s$ at the spacing of the open-chain calculation gives a shift of $47.6\times10^{-6}$ at $s=0.050$ for $A=+34$. The maximum RMS deviations are then $65.17$ and $65.60$ in units of $10^{-6}$. At least 9457 of the 10\,000 Gaussian samples and 114 of the 128 sign choices retain a fit. This choice allows the bias to grow below $s=0.070$. Neither the growth law nor its normalization is measured for the infinite chain. We use these profiles only over the seven simulated spacings.

We expand the matching maps to first order about the measured zeros. In 75 checks the expansion and the original inverse maps retain fits for the same 73 samples. Their averages agree within $2\times10^{-12}$. For each normalization of the inverse profile we also repeat all 128 sign choices at the maximum with the original maps. The RMS deviations agree within $10^{-10}$.
\par}

\Needspace{8\baselineskip}
\subsection{\texorpdfstring{{Transfer-matrix checks on the Hamiltonian chains}}{Transfer-matrix checks on the Hamiltonian chains}}\label{app:chain-transfer}
{\textit{Improved chain.} We estimate the critical coupling from the transfer matrix of the uniform matrix product state and compare it with the zero of the signed gap. Normalize the largest even eigenvalue to one. Let $\lambda_i$ be the odd eigenvalues in order of decreasing magnitude and set $\epsilon_i=-\ln|\lambda_i|$. In the Schwinger model with staggered fermions, Fujii \textit{et al.}~\cite{Fujii} extrapolated $\epsilon_1$ linearly in $\delta=\epsilon_2-\epsilon_1$ at fixed fermion mass. The bosonized calculation used the same extrapolation variable~\cite{OkudaBosonized}.}

{Here we fit $R_{\rm T}=\epsilon_1/\delta$ at each spacing to a scaling function $F(X)$ calibrated on the Ising chain. We use $F(X)=X+B-(B-F_0)/(1+b_{\rm T}X)$ with $(B,F_0,b_{\rm T})=(0.3333,0.2799,0.898)$. On the scalar chain we fit $X=[p_1(f_*-f)+p_2(f_*-f)^2]/\delta$, varying $f_*,p_1,p_2$ independently at each spacing. We use $D\ge96$ and $-0.2\le X\le1.1$, with ground states closer to criticality than in the gap fits.}

{Matching and extrapolating the first five two-level estimates in Table~\ref{tab:chain-transfer} gives $\fc=11.100\,055(164)$, higher than the gap fit by $0.00035$. The width includes variations of the minimum bond dimension, the scaling function and the corrections to scaling. The difference is already present before matching. At all five spacings the two-level estimate exceeds the gap zero. Treating the widths as independent gives a weighted mean difference of $(109\pm22)\times10^{-6}$ and $\chi^2=34.4$ for the five differences relative to zero. A common bias would correlate the differences.}

\begin{table}[htbp]
\centering
\caption{{Transfer-matrix estimates of $f_*(s,0)$ on the improved chain. Parentheses give conditional fit widths. The last two columns give the transfer-matrix estimate minus the corresponding gap zero in Table~\ref{tab:fd8-estimators}, in units of $10^{-6}$. The last two spacings were added after the five-point extrapolation. The three-level results are exploratory.}}
\label{tab:chain-transfer}

\begin{tabular}{@{}rccc@{}}\toprule
$s$ & Two-level estimate & Two-level difference & Three-level difference\\\midrule
0.200 & $11.448\,584(31)$ & $+71$  & $+15$\\
0.140 & $11.291\,942(63)$ & $+44$  & $+14$\\
0.120 & $11.247\,990(48)$ & $+124$ & $+14$\\
0.100 & $11.208\,605(59)$ & $+183$ & $+21$\\
0.085 & $11.182\,349(77)$ & $+270$ & $+12$\\\midrule
0.070 & $11.159\,084(45)$ & $+354$ & $+56$\\
0.050 & $11.133\,285(69)$ & $+599$ & $+79$\\\bottomrule
\end{tabular}
\end{table}

{At $s=0.085$ we vary the minimum bond dimension $D$ in the transfer-matrix fit. For minima of $64,96,128,160,192,224$ the critical ratios minus $11.182$ in units of $10^{-6}$ are $350(117)$, $349(77)$, $335(55)$, $343(57)$, $311(65)$ and $263(75)$, respectively. The fits overlap and the drift is weak and nonmonotonic. The last fit uses only three bond dimensions and still lies $0.000185$ above the gap zero.}

{\textit{A check with a third odd level.} To test the sensitivity to the choice of levels we set $z=F^{-1}(R_{\rm T})$ and fit $X-z=P_4(z)+\beta\epsilon_3/\delta$ by unweighted least squares on the Ising chain alone. Here $P_4$ is a quartic polynomial and $X=\ln(g)/\delta$ for transverse field $g$ in units of its critical value. We use 122 states with $D\ge128$ and $-0.2\le X\le1.1$. On the same scalar-chain states as before we replace $R_{\rm T}$ by $F(z+P_4(z)+\beta\epsilon_3/\delta)$ and refit all three parameters. The gap zeros play no role in the calibration or the fit.}

{Keeping the original five spacings, matching prescription, fit forms and weights fixed gives $11.099\,770$ with the third level and $11.099\,753$ with the particle and kink zeros. The difference is $0.0000165$ before rounding. The differences grow at the two finest spacings (Table~\ref{tab:chain-transfer}).}

Using all seven three-level estimates in Eq.~\eqref{eq:fd8-continuum-fit} gives $11.099\,797(46)$, with 45 of 53 fits retained. At each spacing we scale the width from the linearized fit by the larger of the RMS residual in the corrected $R_{\rm T}$ and $0.0011$, as in the two-level fit. This conditional width excludes uncertainty in the Ising calibration. The shift from the gap result is $93\times10^{-6}$. Holding the input widths, 25 selected fits and weights of the gap analysis fixed gives $11.099\,784$, a shift of $79\times10^{-6}$.

{We selected the third level after exploring several corrections. The ranges of $\delta$ on the Ising and scalar chains do not overlap. The reduction of the differences and the open-chain check at $s=0.070$ support a residual finite-$D$ bias in the two-level estimates. At $s=0.200$ the open-chain shift of $0.000084$ from $D=64$ to 96 exceeds the difference of $0.000071$ between the two estimators. The change on adding a third level shows that the choice of levels affects the extrapolation. We cannot tell how much of the remaining difference comes from the gap zeros. Both shifts exceed the uncertainty in Table~\ref{tab:scope}. The gap and transfer-matrix calculations use the same states and may share a bias.}

{\textit{Nearest-neighbor chain.} The predicted slope is $\rho_{\rm chain}=\rho_{\rm square}/2\simeq5.63$. We extract the critical ratio from transfer-matrix gaps at eight spacings~\cite{AnalysisArchive}. We used six spacings to predict the bare critical ratios at two additional spacings, $s=0.120$ and $0.045$, for two candidate slopes, $5.620$ from the then available chain response and $6.217$ from earlier nearest-neighbor data. With a transfer-matrix constraint of $11.100055(170)$ on the intercept, the two residuals gave quadratic forms of $1.02$ and $0.22$, respectively, using the sum of prediction and measurement covariances (\texttt{nn\_forecasts\_20261124} in Ref.~\cite{AnalysisArchive}). The two points did not discriminate between the slopes.}

{For all eight points we fit the linearly matched ratio to $\fc+\rho_{\rm chain}s^2+s^4\sum_{i=0}^4 c_i^{\rm chain}\ln^i(1/s)$ with $c_3^{\rm chain}=11.61774$ and $c_4^{\rm chain}=-1.63555$.}

{To test the slope we first constrain the intercept using the conditional width of the improved-chain gap fit. Adding $[(\fc-11.099\,705)/0.000\,010]^2$ to $\chi^2$ gives $\rho_{\rm chain}=6.045(126)$. Fixing the slope to $5.630$ raises $\chi^2$ from 2.16 to 13.00. With the intercept free we obtain $\fc=11.10024(52)$ and $\rho_{\rm chain}=5.59(46)$. Fixing the slope to $5.630$ then gives $\fc=11.10020(14)$ and raises $\chi^2$ from 1.087 to 1.095. Omitting the coarsest point ($s=0.20$) gives slopes $6.118(217)$ and $4.45\pm1.23$ with and without the intercept constraint, respectively. With the intercept free, the seven-point fits give $\fc=11.10016(19)$ when we fix the slope to $5.630$ and $11.1012(11)$ when we fit it. Adding a free $s^6$ term with all eight points and the constraint gives $6.252(337)$. Both the transfer-matrix estimator and higher-order terms could affect this check. The improved-chain gap and response calculations use separate data.}

{As an exploratory check on the nearest-neighbor chain, we replaced the two-level estimates by particle and kink gap zeros at all eight spacings, retaining the original weights and intercept constraint. The slope changes to $5.721(126)$. With widths estimated from the gap analysis, the same form gives a poor fit ($\chi^2=89.18$ for four degrees of freedom). Including an $s^6$ term gives $5.639(16)$ with $\chi^2=0.72$ for three degrees of freedom. Replacing the added term by $s^6\ln^j(1/s)$ for $j=2,4,6$ gives $5.677(13)$, $5.526(28)$ and $5.640(16)$, respectively. All three alternatives pass the fit cut. Three spacings have incomplete convergence checks. These tests show sensitivity to both the estimator and the higher powers. We do not use them to assign a precision to the predicted slope.}

{For comparison, using the earlier transfer-matrix constraint $11.100055(170)$ and evaluating the logarithms at that central value gives $\rho_{\rm chain}=5.73(19)$. Thus the tension in the constrained fit is sensitive to a change in the intercept of only $0.00035$. The eight-point fits with fixed and free slopes give intercepts $0.00049$ and $0.00054$ above the unrounded gap estimate, respectively. A high bias shared by the transfer-matrix estimates on both chains could help explain why the slope test improves when we constrain the intercept with the same method. Omitted terms in the spacing expansion could also affect the slope.}

\subsection{Critical ratio at fixed lattice quartic coupling}\label{sec:prd-critical-ratio-coefficients}

At fixed $\widehat\lambda=\lambda a^2$, tuning the mass parameter to criticality gives the ratio $f_*(\widehat\lambda)=\widehat\lambda/(\mu_{\rm c}a)^2$ directly. Here $\mu_{\rm c}$ is the free-field normal-ordering mass at the transition for the chosen lattice. With $\ell_\lambda=\ln\widehat\lambda$, we write its small-$\widehat\lambda$ expansion as
\begin{equation}
 f_*(\widehat\lambda)=\fc
 +\widehat\lambda\sum_{j=0}^{2}a_j\ell_\lambda^j
 +\widehat\lambda^2\sum_{j=0}^{4}b_j\ell_\lambda^j
 +\widehat\lambda^3\sum_{j=0}^{6}u_j\ell_\lambda^j
 +O(\widehat\lambda^4 \ell_\lambda^8).
 \label{eq:prd-critical-ratio-expansion}
\end{equation}
Table~\ref{tab:prd-critical-ratio-coefficients} gives the matching predictions for the two nearest-neighbor lattices. To obtain $a_j$ and $b_j$ from the critical condition at fixed $s$, we substitute $s^2=\widehat\lambda/f_*$ and $L_s=\tfrac12\ln(f_*/\widehat\lambda)$ and solve order by order. For $b_2$ the coefficient $[n_3]_{L_s^2}$ of the three-loop mass integral is $(-945/2048+1485\ln2/512)/\pi^3$ on the square lattice and $(-3375/8192+81\ln2/64)/\pi^3$ on the chain.

The coefficient $b_1$ depends on the single logarithm in $n_3$ and on the lower-order shifts of the matched couplings. We use numerical single-log integral coefficients $[n_3]_{L_s}=0.043\,175(8)$ on the square lattice and $0.004\,333\,8(10)$ on the chain. The remaining terms follow from matching. The derivation assumes local matching and a smooth critical surface. The square-lattice data of Ref.~\cite{DK} do not resolve $b_1$ separately from higher-order terms.

\begin{table}[!htbp]
\centering
\caption{Coefficients of the critical ratio in Eq.~\eqref{eq:prd-critical-ratio-expansion} for the nearest-neighbor Euclidean square lattice and the nearest-neighbor Hamiltonian chain with continuous time. For this calculation we use the gap fit $\fc=11.099\,705(10)$ with its conditional width and $R_6=-0.7954(15)$. Parentheses on $a_0$ and $b_2$ give the uncertainty from $R_6$ at fixed $\fc$. Those on $b_1$ also include the uncertainty of the numerical three-loop integral, and those on $u_4$ include the uncertainties in both $\fc$ and $R_6$.}
\label{tab:prd-critical-ratio-coefficients}
\begin{tabular}{@{}l@{\hspace{2em}}r@{\hspace{2em}}r@{}}
\toprule
Coefficient & Square lattice & Hamiltonian chain\\
\midrule
$a_0$ & $-0.83877(52)$ & $-0.02639(26)$\\
$a_1$ & $+1.590\,338$ & $+0.721\,377$\\
$a_2$ & $-0.240\,480\,3$ & $-0.120\,240\,2$\\
\midrule
$b_0$ & undetermined & undetermined\\
$b_1$ & $-0.92769(34)$ & $-0.08573(10)$\\
$b_2$ & $+0.638\,582(14)$ & $+0.185\,120(4)$\\
$b_3$ & $-0.091\,312$ & $-0.027\,790$\\
$b_4$ & $+0.003\,318\,8$ & $+0.000\,829\,7$\\
\midrule
$u_0,\ldots,u_3$ & undetermined & undetermined\\
$u_4$ & $-0.042\,174\,79(64)$ & $-0.009\,056\,082(85)$\\
$u_5$ & $+1.955\,118\times10^{-3}$ & $+3.192\,443\times10^{-4}$\\
$u_6$ & $-3.335\,908\times10^{-5}$ & $-4.169\,884\times10^{-6}$\\
\bottomrule
\end{tabular}
\end{table}

For either lattice let $C_a$ be the free variance at the ordering mass. The three highest logarithms at third order follow from the bare critical mass, $\mu_{0,{\rm c}}^2a^2/\widehat\lambda=1/f_*-3C_a(\mu_{\rm c})$. At order $\widehat\lambda^3$ this ratio contains at most four powers of $\ell_\lambda$. Cancellation of the $\ell_\lambda^6$ and $\ell_\lambda^5$ terms therefore fixes $u_6$ and $u_5$ from lower orders. For $u_4$ we also need the coefficient of $[\widehat\lambda\ln(1/\widehat\lambda)/(4\pi)]^4$ in $\mu_{0,{\rm c}}^2a^2$. Iteration of the one-loop flow gives $11853/1024$ on the square lattice and $7479/2048$ on the chain. The Monte Carlo fits in Table~\ref{tab:prd-square-fits} use the matched observable $F-\rho_{\rm square}s^2$ with the coefficients of $s^4L_s^3$ and $s^4L_s^4$ fixed.

\FloatBarrier

\section{Sextic response on the improved scalar chain}\label{sec:prd-methods-sextic}
\textit{Spatial couplings and normal ordering.} In the Hamiltonian of Eq.~\eqref{eq:scalar-chain-hamiltonian} the bond from $j$ to $j+r$ has weight $c_r$. At spatial momentum $k_x$ we use $q=ak_x$ and write the dimensionless kinetic operator as
\begin{equation}
 c_r=\frac{2(-1)^{r+1}(P!)^2}{r^2(P-r)!(P+r)!},\qquad
 K_P(q)=2\sum_{r=1}^P c_r(1-\cos rq),
 \label{eq:scalar-chain-stencil}
\end{equation}
and the squared free frequency in lattice units is $s^2+K_P(q)$. The nearest-neighbor chain has $P=1$, $c_1=1$ and $K_1(q)=q^2-q^4/12+\cdots$. The improved chain has $P=8$ (\texttt{fd8} in our analysis code~\cite{AnalysisArchive}) and $K_8(q)=q^2+O(q^{18})$. In particular, its free dispersion has no $q^4$ term to induce the sextic interaction in Eq.~\eqref{eq:prd-scalar-local-shifts}. On each chain we normal order with its own free variance $C=\int_{-\pi}^{\pi}dq/[4\pi\sqrt{s^2+K_P(q)}]$, using Wick contractions at mass $\mu$.

\textit{Measuring the response to the sextic interaction.}
At each of the five spacings $s=0.085$, $0.10$, $0.12$, $0.14$, and $0.20$ we sample twelve quartic couplings around the critical value. We retain 17 oscillator levels per site and vary the source $w$ in the sextic term $s^2w\sum_j\noo{\phi_j^6}$ in $aH$. At fixed coupling, bond dimension $D$, and phase, we initialize the calculations for both signs of $w$ with the same zero-source state and then optimize each state with its own Hamiltonian. We use $w=\pm0.004$ at $D=32,48,64,96$ and $w=\pm0.002$ at $D=64$. In all 300 calculations with $w<0$, the total occupation probability of the four highest oscillator levels was below $2.31\times10^{-8}$. This checks whether the optimized state accumulates weight near the truncation cutoff. It gives no direct bound on the truncation bias in the slope.

Let $\Delta_{\rm p}$ and $\Delta_{\rm k}$ be the energies of the lowest odd particle and the kink at zero momentum, measured relative to the optimized state in each phase~\cite{Milsted}. We evaluate both gaps with the quasiparticle ansatz~\cite{HaegemanExc}. We define a signed gap
\begin{equation}
 \Delta_{\rm sgn}(f;s,w)=
 \begin{cases}
 +\Delta_{\rm p}/\mu & \text{in the symmetric phase},\\
 -\Delta_{\rm k}/\mu & \text{in the broken phase}.
 \end{cases}
 \label{eq:scalar-signed-gap}
\end{equation}
We locate $f_*(s,w)$ at the zero of this signed gap. To reduce the effect of finite bond dimension on the response, we first subtract the zero-source gap at the same $D$, coupling, and spacing. At $|w|=0.004$ we extrapolate the parts of the difference even and odd in $w$ separately in $D$ and add back the extrapolated zero-source gap. We locate the gap zeros at both signs of $w$ using the interpolation functions, fit ranges, and weights used for the zero-source gap.

As in Appendix~\ref{sec:prd-chain-gap}, we allow nonanalytic corrections to the common linear behavior near the transition. In addition to powers of $t=f-f_*(s,w)$, we include fits with $t^3\ln|t|$ and $t^4\ln|t|$ terms. Both terms leave the slope at $t=0$ unchanged, but the third derivative of $t^3\ln|t|$ diverges logarithmically.

\Needspace{8\baselineskip}
\textit{Matching the source and the critical coupling.} A finite difference of bare critical couplings divided by the bare source increment is not yet the slope needed in Eq.~\eqref{eq:residual-slope}. Both the numerator and the denominator change under matching. Let $v=\mu^2w$ and let $G(x)$ be the free propagator at mass $\mu$. Write $I_k=\int d^2x\,G(x)^k$, replacing the spatial integral by $a$ times a sum on the chain, and let $\Delta I_k=I_{k,\rm lat}-I_{k,\rm cont}$ at fixed $\mu$. Contracting $k$ lines between a quartic and a sextic vertex leaves $10-2k$ fields. Its contribution to the coefficient of that monomial is $-(\lambda v/4) k!\binom4k\binom6k\,\Delta I_k$. For $k=2,3,4$ we thus obtain the following shifts linear in the sextic source in addition to those at zero source,
\begin{equation}
 \delta v=-45\lambda v\,\Delta I_2,\quad
 \delta\lambda=-480\lambda v\,\Delta I_3,\quad
 \delta\mu^2=-180\lambda v\,\Delta I_4 .
 \label{eq:mixed-sextic}
\end{equation}
We include the zero-source vertex shifts through three loops. Restoring the kinetic normalization divides the quartic coefficient by $\sqrt{Z_\tau Z_x}$ and the sextic coefficient by $Z_\tau Z_x$, where $Z_\tau$ and $Z_x$ multiply the time and space kinetic terms, respectively. Denote the resulting potential coefficients by $\mu_e^2,\lambda_e,v_e$ in the original Wick convention. Changing the ordering mass to $\mu_1$ subtracts a further contraction $d=-\ln y/(4\pi)$, with $y=\mu_1^2/\mu^2$. Expanding the Wick polynomials gives
\begin{align}
 \mu_1^2&=\mu_e^2+3d\lambda_e+90d^2v_e,\label{eq:chain-ordering-mass}\\
 f_1&=(\lambda_e+60d v_e)/\mu_1^2,\qquad w_1=v_e/\mu_1^2 .\label{eq:chain-matched-ratio}
\end{align}
For bare sources $\pm h$ the matched points are $(w_{1,\pm},f_{1,\pm})$. The corresponding slope is
\begin{equation}
 R(s,h)=\frac{f_{1,+}-f_{1,-}}{w_{1,+}-w_{1,-}} .
\end{equation}
At $s=0.20$ and $h=0.004$, matching changes the centered difference from $-0.3390$ to $-0.7581$. We cancel the leading $h^2$ term by adding $4[R(s,h/2)-R(s,h)]/3$ to the bond-dimension extrapolation of $R(s,h)$. We evaluate this correction at $D=64$, where both source magnitudes are available. It is at most $7.4\times10^{-5}$.

\textit{Continuum extrapolation.} At each spacing we assign the largest of four quantities as the uncertainty in the response. We compare the uncertainty from interpolating the gaps, the magnitude of the source correction, and the changes obtained by omitting $D=96$ or using $D=96$ alone. We fit the response to a constant plus one term proportional to $s^4L^j$, with $L=\ln(1/s)$ and $j=0,1,2,3$, or to a constant plus both $s^4$ and $s^6$. Each form is fitted to all five spacings and to the finest four.

Seven of the ten fits satisfy $\chi^2/{\rm dof}\le2$. Their Akaike average is \mbox{$R_6=-0.7954(15)$}. The uncertainty combines $0.00059$ within fits and $0.00139$ from the spread of the intercepts in quadrature. Equal weights for the same seven fits give $-0.7944(17)$ with the same treatment of the two variances. Removing the cut changes the mean and the width by less than $10^{-7}$. Using two-loop matching for the zero-source vertices gives $-0.7952(20)$.

The exclusion of an $s^2$ term is a theoretical assumption in this extrapolation. The improved dispersion is accurate through fourth order in momentum, and we have matched the shifts of the lower couplings. The data alone do not require the resulting leading power. A constant plus $s^2$ fits all five points with $\chi^2=1.11$ for three degrees of freedom and gives $-0.80038(13)$. This changes $\rho_{\rm square}$ by $+0.019$, much less than the uncertainty of the direct square-lattice test.

\leavevmode\phantomsection\label{par:prd-positive-sources}%
\textit{Check using positive sources.}
We fit a quadratic through the matched points at bare sources $0,+0.002,+0.004$ and evaluate its derivative at zero. For a comparison at common bond dimension we use the gap changes at $D=64$ for both this derivative and the centered difference with the leading $h^2$ term removed. The largest absolute difference, $5.6\times10^{-4}$, occurs at $s=0.085$.

For the continuum extrapolation with nonnegative sources, we use gap changes at $D=64$ on the three coarsest lattices and $D=96$ on the two finest. At each source the gap change relative to zero source at the same $D$ is added to the high-$D$ estimate of the zero-source gap.

On the two finest lattices we vary the source range using $w=0,+0.001,+0.002$ and compare $D=64$ and 96 on the wider range. On the three coarser lattices we test the source range by comparing the quadratic slope with the secant through $0$ and $+0.002$, and test the dependence on $D$ using the secant through $0$ and $+0.004$.

At each spacing we take the largest of the gap-interpolation, source-range and bond-dimension sensitivities as the uncertainty. The same spacing fits give $-0.7946(27)$, consistent with the estimate from centered differences. The extrapolation uncertainties are conditional on the oscillator basis.

\leavevmode\phantomsection\label{par:chain-nonlinear}%
\textit{Finite sextic couplings and the octic response.}
For the subtraction in Eq.~\eqref{eq:source-subtracted} we need the critical line at target values $W$ of the matched sextic coupling $w_1$ up to $0.065954$, well beyond the range used to measure the derivative. We add a bare term $\mu^2 h_8\noo{\phi^8}$ to the potential. We denote the matched dimensionless octic coupling by $H_8$ and define $R_8$ as the coefficient of $H_8$ in the continuum critical ratio at $W=H_8=0$. As for $R_6$, we use both signs only in the truncated basis.

We extend Eq.~\eqref{eq:mixed-sextic} by contracting $k\geq2$ lines between vertices $g_i\noo{\phi^i}$ and $g_j\noo{\phi^j}$, with $g_4=\lambda/4$, $g_6=\mu^2w$, and $g_8=\mu^2h_8$. Each unordered pair with at least one source vertex contributes
\begin{equation}
 -\frac{g_i g_j}{1+\delta_{ij}}\binom{i}{k}\binom{j}{k}k!\,\Delta I_k
 \quad\text{to the coefficient of }\noo{\phi^{i+j-2k}} .
 \label{eq:chain-octic-pairs}
\end{equation}
We retain powers from two through eight and use the same zero-source matching as above. If $u_8$ is the octic coefficient after kinetic normalization, Wick reordering adds $840d^3u_8$ to the right-hand side of Eq.~\eqref{eq:chain-ordering-mass} and $840d^2u_8$ and $28d u_8$ to the numerators of $f_1$ and $w_1$ in Eq.~\eqref{eq:chain-matched-ratio}. Then $H_8=u_8/\mu_1^2$. For the finite sextic sources we tune $h_8$ to cancel the induced octic term at an estimated critical point. Let $R_6(s)$ and $R_8(s)$ denote the sextic and octic responses at spacing $s$ before continuum extrapolation. At the measured zero we correct the shift in $f_1$ by $-R_6(s)(w_1-W)-R_8(s)H_8$. For the octic response we set $w=0$ and divide the difference in $f_1-R_6(s)w_1$ by the difference in $H_8$ at opposite $h_8$. We remove the leading even power of the step using $|h_8|=0.0003$ and $0.00015$.

At each of the five spacings we measure the change in the signed gap at the two quartic couplings bracketing the zero at vanishing source. We add these changes to the extrapolated zero-source gap curve, then translate and rescale that curve to pass through the two new points. We calibrate the translation at $D=64$ against the twelve-coupling determinations at $w=\pm0.004$. At $s=0.085$ and the largest $W$, repeating the twelve-coupling calculation and extrapolating in $D$ changes the shift by $0.17\%$. We include this fractional difference at all sources and spacings, in quadrature with variations of the interpolation, bond dimension and basis size (17 or 21 levels). The direct comparison covers only this one source and spacing.

We apply the five continuum fit forms above to the shifts and to $R_8(s)$. In order of decreasing spacing, from $s=0.20$ to $0.085$, we find $14.671(25)$, $14.774(29)$, $14.796(30)$, $14.809(31)$ and $14.821(33)$. All ten fits pass the same cut as for $R_6$. Their Akaike average is $R_8=14.829(27)$. A constant plus $s^2$ gives $14.859(25)$. The data alone do not distinguish the leading powers.

Table~\ref{tab:source-splitting} gives $C_{\rm ch}(W)=\mathcal N(W)/W^2$, where $\mathcal N(W)=\fc(W)-\fc(0)-R_6W$. A linear fit $C_{\rm ch}(W)=R_{66}+R_{666}W$ gives $R_{66}=-3.367(105)$ and $R_{666}=-2.32\pm1.66$. In this appendix and Appendix~\ref{app:source}, $R_{66}$ and $R_{666}$ are the coefficients of $W^2$ and $W^3$ in $\fc(W)$. For $q=f$ and $h_6=W$ in Eq.~\eqref{eq:prd-quadratic-response}, the second derivative from the right is $R^{(2)}_{66}=2R_{66}$. The fit propagates the common uncertainty in $R_6$ but treats the extrapolated shifts at different $W$ as independent. The very small $\chi^2$ of $0.001$ for six degrees of freedom suggests that the assigned uncertainties have substantial common components. The quoted widths are conditional on this treatment of correlations.

\section{The square lattice with a sextic source}\label{app:source}
We give the conversion from the bare couplings to the two ratios $F$ and $W$ used in Sec.~\ref{sec:prd-square-sextic-test}. We distinguish the extrapolation of the response, which involves differences at fixed spacing, from the test of cancellation, which requires the critical ratios themselves.

\subsection{From simulation parameters to matched couplings}
Let $C$ be the free square-lattice variance at mass $\mu$ and let $v=\mu^2 w$ multiply $\noo{\phi^6}$. Expanding the Wick products gives the coefficients of $\phi^2/2$, $\phi^4/4$ and $\phi^6$ in the action at a site,
\begin{equation}
 a^2m_0^2=s^2(1-3fC+90wC^2),\qquad
 a^2\lambda_0=s^2(f-60wC),\qquad a^2v=s^2w .
 \label{eq:source-bare}
\end{equation}
At each spacing we choose $w$ so that the matched $W$ equals $\kappa s^2$ on an estimate of the critical line. We then keep $w$ fixed, determine the critical ratio $f_*$ and denote the value of $W$ there by $W_\kappa(s)$. This distinction matters for the finite differences.

Define $\Delta I_k$ as the lattice minus continuum difference of the integral of the $k$th power of the free propagator at mass $\mu$. In physical units the lattice integral is $a^2\sum_x G_{\rm lat}(x)^k$. The local terms obtained by joining two vertices are
\begin{align}
 \delta\mu^2&=-6\lambda^2\Delta I_3-180\lambda v\Delta I_4-4320v^2\Delta I_5,\notag\\
 \delta\lambda&=-9\lambda^2\Delta I_2-480\lambda v\Delta I_3-10800v^2\Delta I_4,\notag\\
 \delta v&=-45\lambda v\Delta I_2-1200v^2\Delta I_3.
 \label{eq:source-map}
\end{align}
For example, joining two sextic vertices by five lines leaves a quadratic term. There are $6^2\,5!$ contractions. The factor $1/2$ in the second cumulant cancels the factor of two in converting the coefficient of $\phi^2$ to a squared mass. Joining the same vertices by two lines gives an octic term $-225v^2\Delta I_2\,\noo{\phi^8}$, which we omit in the conversion. Terms involving more vertices and the product of the source with corrections to the dispersion also contribute beyond the leading response.

Set $y_1=1+\delta\mu^2/\mu^2$, $f_e=(\lambda+\delta\lambda)/\mu^2$ and $w_e=(v+\delta v)/\mu^2$. Reordering at a new mass $\mu\sqrt y$ gives
\begin{equation}
 d=-\frac{\ln y}{4\pi},\qquad y=y_1+3df_e+90d^2w_e,\qquad
 F=\frac{f_e+60dw_e}{y},\qquad W=\frac{w_e}{y}.
 \label{eq:source-reorder}
\end{equation}
At $w=0$ this reduces to the nonlinear prescription in Eq.~\eqref{eq:prd-scalar-map-nonlinear}. In the derivative at zero source we must also differentiate the map. Let $U_{\rm B}=1-\langle M^4\rangle/(3\langle M^2\rangle^2)$ be the Binder cumulant of the spatial average $M$ of the field. Extrapolating $r_w=-\partial_w U_{\rm B}/\partial_f U_{\rm B}$ to infinite volume at each spacing gives the slope of the bare critical line. We use
\begin{equation}
 Q_0=\left.\frac{\partial_w F+r_w\partial_f F}
                      {\partial_w W+r_w\partial_f W}\right|_{w=0}.
\end{equation}
The partial derivatives of $U_{\rm B}$ follow from connected correlations with the corresponding derivatives of the action.

\subsection{Extrapolation of the response}\label{app:source-history}
\textit{Finite-volume effects.} We first simulated boxes with $\mu L_{\rm box}\simeq16,32,64$. For the four series at $\widehat\lambda=0.05,0.03$ and $\kappa=0,14.16$, an $L_{\rm box}^{-11/4}$ correction gave $\chi^2=14.65$ for four degrees of freedom. Fitting a common exponent gave $2.21(13)$. This poor fit led us to replace the smallest box by $\mu L_{\rm box}\simeq128$ and to include a power of two among the alternative extrapolations. We take half the span of the central fit, the alternative powers and the largest box alone as the volume uncertainty. For comparison with Ref.~\cite{DK}, we add it in quadrature to the statistical and published widths.

\textit{Comparison at zero source.} At $\widehat\lambda=0.03$ our initial estimate differed from Ref.~\cite{DK} by $2.78$ combined widths. Using the larger boxes gave $2.64$ with the original alternatives (power three and the largest box). Including the inverse-square fit increased the assigned uncertainty and reduced the discrepancy to $2.41$, just inside the $2.5$-width tolerance used to check the simulations. At $0.05$ the difference was $0.17$ widths. The full sample at $0.03$ gives $2.67$ and $2.36$ widths, respectively, without and with the inverse-square fit. The samples overlap at $\mu L_{\rm box}\simeq32,64$. In the full sample, the four zero-source fits give a total $\chi^2$ of $13.19$ for power two and $3.62$ for power $11/4$, each for four degrees of freedom. We therefore use the inverse-square fit only to assess sensitivity.

\textit{Derivative and finite differences.} The derivative at zero source varied appreciably with volume. We therefore extrapolate it with the same leading power as the critical ratio and then differentiate the matching map. The derivative and the two finite differences share the zero-source measurements.
\par
\begin{table}[!htbp]
\centering
\caption{Matched responses of Eq.~\eqref{eq:quotient} after extrapolation in $L_{\rm box}^{-11/4}$. At nonzero source $W_\kappa$ is the measured matched coupling for the nominal choice $\kappa$. The uncertainties in this table are statistical.}
\label{tab:source}
\begin{tabular}{rrrrrr}
\toprule
 $s$ & $Q_0$ & $W_{7.08}$ & $Q_{7.08}$ & $W_{14.16}$ & $Q_{14.16}$\\
\midrule
 0.06825 & $-0.8359(74)$ & 0.032\,975 & $-0.9977(89)$ & 0.065\,954 & $-1.1528(49)$\\
 0.05263 & $-0.8161(76)$ & 0.019\,614 & $-0.9031(193)$ & 0.039\,228 & $-0.9761(84)$\\
 0.04285 & $-0.8141(73)$ & 0.013\,002 & $-0.8618(286)$ & 0.026\,004 & $-0.9192(130)$\\
 0.03019 & $-0.8026(60)$ & 0.006\,454 & $-0.8726(541)$ & 0.012\,908 & $-0.9016(268)$\\
\bottomrule
\end{tabular}
\end{table}
For the eight finite differences in Table~\ref{tab:source} we include the covariance due to the shared $F_0$ at each spacing. We fit $Q_\kappa=R_6^{\rm square}+R_{66}^{\rm square}W+A s^2$. Here $R_{66}^{\rm square}$ estimates the coefficient of $W^2$ in the continuum critical ratio. We repeat the fit with either $s^2\ln(1/s)$ or $s^4\ln^3(1/s)$ added. We use all four spacings or omit the coarsest. Five of the six fits pass the cut on $\chi^2/{\rm dof}$. The simplest form fails on the full range. The average is $-0.9408$ with uncertainties $0.0884$ from the spacing fits, $0.0008$ from the matching prescription and $0.0194$ from the volume extrapolation. Including the chain uncertainty of $0.0015$ gives a combined width of $0.0905$, above the original precision goal of $0.08$ (about $10\%$ of $|R_6|$). The volume alternatives with powers 3 and 2 and the largest box alone give $-0.9335$, $-0.9722$ and $-0.9362$, respectively.

The fit of $Q_0$ to $R_6^{\rm square}+A s^2$ gives $A=-8.6$ and $\chi^2=0.34$ for two degrees of freedom. Dropping the coarsest point changes the intercept from $-0.7953(68)$ to $-0.7967(95)$ before including the volume uncertainty. Repeating the extrapolation with volume powers three and two gives $-0.7953(66)$ and $-0.7955(76)$. Using only the largest boxes gives $-0.8354(172)$ and sets the volume uncertainty of $0.0200$.

\subsection{Source dependence after subtracting the continuum curvature}\label{app:source-splitting}
Even in the continuum, a finite difference samples the curvature of the critical line. For each of the eight positive $W$ in Table~\ref{tab:source} we measured the shift of the critical coupling on the improved chain. We subtract its nonlinear part,
\begin{equation}
 \mathcal N(W)=\fc(W)-\fc(0)-R_6 W,\qquad
 \widetilde Q_\kappa=Q_\kappa-\frac{\mathcal N(W)}{W}.
 \label{eq:source-subtracted}
\end{equation}
If the continuum curvature accounted for the entire source dependence, the eight $\widetilde Q_\kappa$ would fall on a common line in $s^2$ up to higher orders. Fitting this line gives $\chi^2=31.70$ for six degrees of freedom. On the coarsest lattice we find $\widetilde Q_{14.16}-\widetilde Q_{7.08}=-0.0365(77)$. A common line in $s^2$ misses this splitting.
In Eq.~\eqref{eq:source-subtracted} we use the measured $C_{\rm ch}(W)$ at each source, without fitting its $W$ dependence. We keep the covariance from the shared $F_0$ and take the uncertainties of the eight subtractions $W C_{\rm ch}(W)$ to be fully correlated. The intercept of the common straight line is $-0.7657$ with contributions of $0.0145$ from the fit, $0.0084$ from matching and $0.0030$ from the volume extrapolation. Including the chain uncertainty of $0.0015$ gives a difference of $0.0297\pm0.0171$. The poor fit limits the interpretation of this comparison. Omitting the coarsest spacing moves the intercept to $-0.8396(296)$.

The observed splitting led us to examine a correction that depends on both $s$ and $W$. Joining two sextic vertices by two propagators produces an octic interaction. Our square-lattice matching absorbs the shifts of the mass, quartic and sextic couplings but leaves this interaction in the effective theory. Its contribution to $F_\kappa$ is proportional to $s^2W^2$ up to a logarithm. Division by $W$ in Eq.~\eqref{eq:quotient} leaves a term proportional to $s^2W$. The response of the critical ratio to the octic interaction, measured on the chain, is $R_8=14.829(27)$ (Appendix~\ref{sec:prd-methods-sextic}).

Including the other contributions of order $s^2W$, we estimate a splitting of $-0.0311$ on the coarsest lattice (Table~\ref{tab:source-splitting}). Adding the calculated $s^2W$ term to the straight line with no extra fit parameter gives $\chi^2=7.26$ for six degrees of freedom and an intercept of $-0.7886(145)$. This explanation assumes that two unmeasured responses are negligible. The three finer lattices alone cannot resolve the splitting.

\begin{table}[htbp]
\centering
\caption{Nonlinear response on the chain and the splitting on the square lattice. Each $C_{\rm ch}=\mathcal N(W)/W^2$ is a continuum estimate at the $W$ in Table~\ref{tab:source} for the indicated square-lattice spacing and source. The last two columns compare $\Delta\widetilde Q=\widetilde Q_{14.16}-\widetilde Q_{7.08}$ with the estimate in Eq.~\eqref{eq:source-contrast}. The uncertainties on the differences include the covariance of the two measurements at each spacing.}
\label{tab:source-splitting}
\begin{tabular}{r rr rr}
\toprule
 & \multicolumn{2}{c}{$C_{\rm ch}$} & \multicolumn{2}{c}{$\Delta\widetilde Q$}\\
\cmidrule(lr){2-3}\cmidrule(lr){4-5}
 $s$ & $\kappa=7.08$ & $\kappa=14.16$ & Measured & Estimated\\
\midrule
 0.06825 & $-3.443(79)$ & $-3.519(44)$ & $-0.0365(77)$  & $-0.0311$\\
 0.05263 & $-3.412(128)$ & $-3.457(67)$ & $-0.0043(166)$ & $-0.0119$\\
 0.04285 & $-3.394(189)$ & $-3.427(98)$ & $-0.0124(247)$ & $-0.0056$\\
 0.03019 & $-3.371(374)$ & $-3.395(190)$ & $-0.0069(461)$ & $-0.0015$\\
\bottomrule
\end{tabular}
\end{table}

\textit{Origin of the splitting.}
Write $t=s^2$, $L_s=\ln(1/s)$ and count $W$ as order $t$. Subtracting the continuum nonlinearity removes all pure powers of $W$ beyond the linear term in the critical ratio. Let $P_1$ and $P_{12}$ denote the coefficients of $t$ and $tW_\kappa$ in $\widetilde Q_\kappa$, and $q_j$ the coefficient of $t^2L_s^j$. Then
\begin{equation}
 \widetilde Q_\kappa=R_6+P_1t+P_{12}(L_s)tW_\kappa
            +t^2\sum_{j=0}^4 q_j L_s^j+\cdots .
 \label{eq:source-extended}
\end{equation}
Terms independent of $\kappa$ cancel at fixed $s$, leaving
\begin{equation}
 \Delta\widetilde Q=P_{12}(L_s)t(W_{14.16}-W_{7.08})+\cdots .
 \label{eq:source-contrast}
\end{equation}
In particular the constant $R_6$ used in the subtraction drops out of the difference. The original zero-source measurement still contributes to its variance since the two denominators in Eq.~\eqref{eq:quotient} differ.

To obtain $P_{12}$, let $\Phi(W,H_8,H_{10})$ denote the continuum critical ratio with dimensionless couplings multiplying the normal-ordered powers $\phi^6,\phi^8,\phi^{10}$ in units of $\mu^2$. Assuming a smooth critical surface for the local insertions, we keep the terms
\begin{equation}
 \Phi=\fc+R_6W+R_{66}W^2+R_{666}W^3+
 (R_8+R_{68}W)H_8+R_{10}H_{10}+\cdots .
\end{equation}
We repeat the reduction in Eq.~\eqref{eq:prd-scalar-dispersion} with $U$ the on-site potential including the sextic term. In mass units let $\iota_k=\mu^2\int d^2x\,G_{\rm cont}(x)^k$, so $\iota_2=b=1/(4\pi)$ and $\iota_3=\bar S$ as in Appendix~\ref{app:scalar}. We first subtract all two-vertex shifts through the octic term. As in Eq.~\eqref{eq:prd-scalar-local-shifts}, the powers of the free variance cancel. In units of $\mu^2$, the remaining shifts of the mass squared, quartic and higher couplings are $-t B_j/32$, with
\begin{align}
 B_2 &=2+6bf+60\bar S f^2+2520\iota_4 fW+77760\iota_5 W^2,\notag\\
 B_4 &=8f+54bf^2+120bW+4800\bar S fW+151200\iota_4 W^2,\notag\\
 B_6 &= f^2+12W+270bfW+12000\bar S W^2,\notag\\
 B_8 &=12fW+1350bW^2,\qquad B_{10}=36W^2 .
 \label{eq:source-dispersion}
\end{align}
For example the cross term of $f\phi^3$ and $6W\phi^5$ in $(U')^2$ gives $12fW$ in $B_8$. The square-lattice map in Eq.~\eqref{eq:source-map} omits the octic two-vertex term, so we must restore its contribution separately. Expanding the square-lattice bubble gives $\mu^2\Delta I_2=t[L_s+(5/2)\ln 2-1]/(16\pi)+o(t)$. This is the origin of the logarithm in $P_{12}$.

Set $Y=B_2/(1+3bf)$. Changing the ordering mass as in Eq.~\eqref{eq:source-reorder} replaces $B_4$ and $B_6$ by $B_4-(f+60bW)Y$ and $B_6-WY$. The coefficient of $t$ in $F$ at fixed $W$ is therefore
\begin{align}
 &-\frac{1}{32}\bigl[(B_6-WY)\partial_W\Phi+B_8\partial_{H_8}\Phi
     +B_{10}\partial_{H_{10}}\Phi-B_4+(f+60bW)Y\bigr]\notag\\
 &\hspace{2em}{}-\frac{225}{16\pi}\bigl[L_s+\tfrac52\ln 2-1\bigr]W^2 R_8+O(W^3)
 \label{eq:source-p12-reduction}
\end{align}
through quadratic order in $W$, with the derivatives evaluated at $H_8=H_{10}=0$ and $f=\Phi(W,0,0)$. The constant term recovers Eq.~\eqref{eq:residual-slope}. The linear and quadratic coefficients at $\fc=11.099705$ and $R_6=-0.7954$ are
\begin{align}
 P_1&=13.125-7.700R_{66}-4.162R_8,\notag\\
 P_{12}(L_s)&=6.308-10.964R_{66}-11.550R_{666}-4.162R_{68}
             -1.125R_{10}\notag\\
 &\quad{}-(6.339+4.476L_s)R_8 .
 \label{eq:source-p12}
\end{align}
For the estimates in Table~\ref{tab:source-splitting} we set the unmeasured $R_{68}$ and $R_{10}$ to zero. At the coarsest spacing this gives $P_{12}=-202$, compared with $-238\pm50$ from the measured splitting. The uncertainty of $R_{666}$ alone corresponds to about $19$ in $P_{12}$. The two omitted responses could shift the constant part of $P_{12}$.

\textit{Fits with the mixed term.}
With the response coefficients in Eq.~\eqref{eq:source-p12} fixed, the four differences in Table~\ref{tab:source-splitting} give $\chi^2=22.64$ for zero splitting and $0.80$ for Eq.~\eqref{eq:source-contrast}. Fitting an overall factor multiplying the predicted splitting gives $1.15\pm0.24$, or $0.53\pm1.33$ without the coarsest spacing. These data have little power to distinguish the logarithm from a constant coefficient of $tW$.

We fit the eight values of $\widetilde Q_\kappa$ to $r+A t+xP_{12}(L_s)tW$, where $r$ estimates $R_6$, $A$ is the fitted coefficient of $t$ and $x$ rescales the predicted mixed term. At $x=1$ we obtain $r=-0.7886(145)$, or $-0.8504(296)$ without the coarsest spacing. Letting $x$ vary gives $x=1.22(24)$ and $r=-0.7936(155)$ with $\chi^2=6.43$ for five degrees of freedom. This uses the same measurements as the comparison of splittings. These fits give conditional widths and exclude variations of the matching and volume extrapolation.

\textit{Sensitivity to the terms common to both sources.}
The fitted $A$ can absorb the $t^2$ logarithms in Eq.~\eqref{eq:source-extended}. As a check we expand the matching through order $t^2$ at fixed $W$, retaining the terms linear in $W$. We impose the critical condition on the fully matched couplings and expand the ratio of Eq.~\eqref{eq:source-reorder} on that critical line, as in Eq.~\eqref{eq:prd-square-double-log}. The logarithmic coefficients for this check are
\begin{align}
 q_4&=\frac{25785\,\fc^3}{1024\pi^4(1+3b\fc)}=96.856,\qquad q_3=167.46,\notag\\
 q_2&=-663.03+7.407R_{66}+4.004R_8,\notag\\
 q_1&=-1191.78+65.327R_{66}+70.470R_8 .
 \label{eq:source-qlogs}
\end{align}
The angular average includes products of the anisotropic parts of the dispersion. Averaging each factor separately would give $94.433$ for $q_4$. For $q_3$ the mixed two- and three-vertex mass terms give $0.765$ and $539.761$. Varying the zero-source mass term along the critical line adds $13.860$, the mixed quartic contributes $-384.157$, and converting to fixed $W$ adds $-2.766$. On the coarsest lattice the four logarithms together contribute $+0.060$, compared with $P_1t=-0.106$. Fixing $P_1$, $P_{12}$ and these logarithms and fitting the intercept and $q_0$ gives $-0.7957(98)$ for the intercept, with $\chi^2=5.46$ for six degrees of freedom. It moves to $-0.8264(190)$ on the three finer lattices and to $-0.887(44)$ on all four if $P_1$ is also free. For the first estimate we used the responses measured on the chain both to subtract the nonlinear terms and to evaluate the coefficients. It is not an independent determination of $R_6$.

\subsection{Response from differences at fixed spacing}\label{app:source-response}
We can extract $R_6$ without choosing a function of $s$ for $F_0(s)$. We fit the twelve critical ratios and four zero-source derivatives to
\begin{align}
 F_\kappa(s)&=F_0(s)+W_\kappa Q_0(s)
      +W_\kappa^2\bigl[R_{66}+tP_{12}(L_s)\bigr]+R_{666}W_\kappa^3,\notag\\
 Q_0(s)&=r+P_1t+t^2\sum_{j=0}^4 q_jL_s^j .
 \label{eq:source-free-baselines}
\end{align}
Here $r$ estimates $R_6$. Each spacing has its own free $F_0(s)$, common to the three sources. Thus any shift of all three ratios at one spacing drops out of the estimate of $r$. Fitting the ratios directly accounts for the shared $F_0$ in the two finite differences.

We fit $r$, $q_0$, the constant part of $P_{12}$, $R_{66}$, $R_{666}$ and $R_8$ in addition to the four $F_0(s)$. We retain the dependence of $P_1$ and the logarithms on $R_{66}$ and $R_8$ in Eqs.~\eqref{eq:source-p12} and~\eqref{eq:source-qlogs}. In these coefficients we keep the reference values $\fc=11.099704$ and $R_6=-0.7954$ even when we drop the chain constraints. We impose no constraint on $r$. The three Gaussian constraints from the chain are on $R_{66}$, $R_8$ and $R_{66}+0.065954 R_{666}$, the last from $C_{\rm ch}(0.065954)$ in Table~\ref{tab:source-splitting}. Some of the same chain data enter the determination of $R_6$.

\begin{table}[htbp]
\centering
\caption{Sextic response from Eq.~\eqref{eq:source-free-baselines}. Every fit uses all twelve square-lattice critical ratios. We vary the inclusion of the four derivatives $Q_0$ and the three constraints on higher responses from the chain. The parentheses give conditional fit widths for the $L_{\rm box}^{-11/4}$ extrapolation.}
\label{tab:source-response}
\begin{tabular}{cccc}
\toprule
Derivatives $Q_0$ & Chain constraints & $R_6^{\rm square}$ & $\chi^2/{\rm dof}$\\
\midrule
Yes & Yes & $-0.7944(43)$ & $5.98/9$\\
Yes & No  & $-0.800(14)$  & $5.13/6$\\
No  & Yes & $-0.7957(95)$ & $5.09/5$\\
No  & No  & $-0.880(67)$  & $0.43/2$\\
\bottomrule
\end{tabular}
\end{table}

We use diagonal weights and solve by singular value decomposition after scaling each column of the weighted design matrix to unit norm. We neglect correlations among the three constraints from the chain and between $F_0$ and $Q_0$. For the first fit in Table~\ref{tab:source-response}, assigning a correlation of $-0.5$ or $+0.5$ between $F_0$ and $Q_0$ at each spacing gives $-0.7922$ or $-0.7957$, respectively. Omitting the coarsest spacing gives $-0.7972(59)$. Changing the power in the volume extrapolations of both the critical ratios and the derivatives from $11/4$ to $3$ or $2$ gives $-0.7943$ and $-0.7950$, respectively. Using only the largest box gives $-0.8072(85)$.

For the first fit in Table~\ref{tab:source-response} we obtain
\begin{equation}
 R_6^{\rm square}=-0.7944(43),\qquad
 S_{14.16}-S_0=14.16 R_6^{\rm square}=-11.249(61).
 \label{eq:source-shift-test}
\end{equation}
The predicted change from the chain is $-11.263(21)$. The relative fit width of $0.54\%$ is conditional on the higher-order terms and the volume extrapolation.

{Including the jackknife covariance between each zero-source ratio and its derivative gives a reduction of $11.2485\pm0.0609$ with $\chi^2=6.04$ for nine degrees of freedom. We repeat both volume extrapolations together with powers $11/4$, 3 and 2, and with only the largest volume. The reductions are $11.2485$, $11.2464$, $11.2573$ and $11.4353$. Adding their half-range $0.0944$ in quadrature to $0.0609$ gives $11.25(11)$. Removing the three chain constraints on higher responses gives $11.3144\pm0.1979$ with $\chi^2=5.23$ for six degrees of freedom and a volume half-range of $0.3187$, hence $11.31(38)$. The higher-order coefficients still use the chain reference values. These widths have no assigned coverage probability.}

\subsection{Fits of the three critical lines}\label{app:source-lines}
We use the curvature $R_{66}^{\rm square}=-4.39(59)$ from the finite differences. Our convention is that $R_{66}^{\rm square}$ multiplies $W^2$ without a factor of $1/2$. We fit
\begin{equation}
 F_\kappa-R_{66}^{\rm square}W^2
 =\fc+S_\kappa s^2+51.875\,s^4\ln^3(1/s)+p_4s^4 .
 \label{eq:source-joint}
\end{equation}
We use one coefficient $p_4$ for all three values of $\kappa$ and fit a separate slope $S_\kappa$ for each. We either fit the common intercept or fix it to the zero-source chain result. The curvature in the subtraction comes from the same critical ratios as the slopes. Our initial fit used only the covariance of the ratios and gave $S_{14.16}=0.303(262)$ with $\chi^2=50.20$ for seven degrees of freedom and a free intercept. Propagating the uncertainty of the fitted curvature and its correlations with the ratios changes these values to $0.797(276)$ and $17.42$. Both Monte Carlo fits to Eq.~\eqref{eq:source-joint} in Sec.~\ref{sec:source-cancellation} include these correlations and use all four spacings in Table~\ref{tab:source}.

To see whether the three slopes have a common offset, we take differences within the fit with a free common intercept. We obtain
\begin{align}
 S_0-S_{7.08}&=5.665(72)  &&\text{(chain prediction 5.631)},\notag\\
 S_0-S_{14.16}&=10.986(177) &&\text{(chain prediction 11.263)} .
 \label{eq:source-diffs}
\end{align}
In each case the measured change differs from the prediction by at most 1.6 times the combined uncertainty. All three slopes lie above their predicted values. Any shift common to all three slopes cancels in Eq.~\eqref{eq:source-diffs}.
The statistical uncertainties in Eq.~\eqref{eq:source-diffs} assume the fitted form. As a check on the effect of the poor fit, multiplying them by $\sqrt{17.42/7}$ gives $0.114$ and $0.279$. This rescaling does not correct a bias shared by the slopes. The estimate of $S_0$ exceeds the prediction by about $5\%$. At fixed intercept the excess is $0.77$. Including the known logarithmic terms through $s^6$ at zero sextic coupling reduces the excess to $0.25$ and gives $S_0-S_{14.16}=10.996$. This fit also fails the cut ($\chi^2=21.39$ for eight degrees of freedom).

We subsequently examined how much these comparisons depend on the assumed powers of $L_{\rm box}$ and $s$. For the volume dependence we fit the 36 measurements to twelve separate intercepts and amplitudes with a common exponent $p$ in $L_{\rm box}^{-p}$. The minimum is $\chi^2=11.60$ for 11 degrees of freedom at $p=2.84$. The range $\Delta\chi^2\le4$ gives $2.51\le p\le3.25$. Over that range $S_{14.16}$ varies from $0.765$ to $0.817$ with the intercept free and from $0.921$ to $1.206$ with it fixed.

Changing the functional form of the continuum extrapolation has a larger effect. With the coarsest point removed, $S_{14.16}$ is $0.332(758)$ for a free intercept and $0.835(215)$ for a fixed one. Using all four spacings and adding a common $s^4\ln^2(1/s)$ term gives $-0.204\pm3.113$ and $1.434(473)$, respectively. With only three spacings and a free intercept this last fit is degenerate. The small statistical uncertainty in the fixed-intercept fit of Eq.~\eqref{eq:source-joint} thus fails to capture the dependence of the cancellation test on the fit form.

\textit{Sensitivity to higher orders at zero source.}
We now repeat the first fit in Table~\ref{tab:source-response} with a common spacing expansion for the four zero-source ratios,
\begin{align}
 F_0={}&\fc+\rho t+t^2(51.870L_s^3+74.402L_s^2-136.506L_s+c_0)\notag\\
       &+t^3(-99.789L_s^5-443.171L_s^4+155.25L_s^3+d_2L_s^2).
 \label{eq:source-higher}
\end{align}
Here $\rho$ is the zero-source slope, $c_0$ the constant at order $t^2$ and $d_2$ the coefficient of $t^3L_s^2$. We fit $\rho$ and $c_0$ and extract $S_{14.16}=\rho+14.16r$. We evaluate the logarithmic coefficients at $f=11.099704$ and $R_6=-0.7954$ even when we fit the intercepts. This choice of reference point accounts for the small change from $51.875$ in Eq.~\eqref{eq:source-joint}.

For the two highest powers of $L_s$ at order $t^3$ we convert the expansion of Eq.~\eqref{eq:prd-critical-ratio-expansion} back to fixed $s$. The cubic logarithm at this order also needs the subleading four-loop mass term. Before changing the ordering mass, the coefficient of $t^3 f^4 L_s^3$ in the squared mass in units of $\mu^2$ is $(97191-550800\ln 2)/[4096(2\pi)^4]$ after kinetic normalization and reduction of the derivative terms. Its contribution to the coefficient in Eq.~\eqref{eq:source-higher} is $-2057.92$. The lower-order terms, the mass term at order $f^3$ and the quartic term at order $f^4$ contribute $958.01$, $-52.31$ and $1307.48$, respectively.

When we vary both $\fc$ and $d_2$, the four coefficients $\fc$, $\rho$, $c_0$ and $d_2$ can reproduce any four values of $F_0(s)$. The fit then has the same $\chi^2$ and gives the same $r$ as the first row of Table~\ref{tab:source-response}, even though the uncertainty in $\rho$ is large.

With $\fc=11.099704$ and $d_2=0$ we find $S_{14.16}=0.08(9)$ with $\chi^2=16.26$ for 11 degrees of freedom. Freeing $d_2$ gives $0.98(30)$ and freeing $\fc$ instead gives $-0.71(26)$, with $\chi^2=6.31$ and $6.15$, respectively, for ten degrees of freedom. Varying both gives $S_{14.16}=-0.01\pm1.76$.

\FloatBarrier

\Needspace{12\baselineskip}
\subsection{Exploratory test with square-lattice transfer matrices}\label{app:source-transfer}
We represent the dominant eigenvector of the row transfer matrix by a uniform matrix product state~\cite{VUMPS}. After extrapolating to infinite bond dimension we locate the zero of the signed gap, positive for particles and negative for kinks. Our initial standard-lattice sample comprises six spacings in $0.03019\le s\le0.06825$ at each of $\kappa=0,14.16$, and three at $\kappa=7.08$. We include the Monte Carlo estimates of $F_{7.08}$ at the two finest spacings and all four $Q_0$ in Table~\ref{tab:source}. We neglect correlations. The transfer-matrix widths measure convergence and interpolation effects and may miss a common bias. Earlier results guided our choice of additional measurements and fit forms.

We first fit just the six standard-lattice ratios at zero source. We use nonlinear matching and the six remainders of Appendix~\ref{sec:prd-square-fit-checks} without spacing cuts. With $\rho=11.2613$, two fits pass our cut and give $\fc=11.099\,701(34)$. With $\rho$ free, five pass and give $\fc=11.099\,54(20)$, with slopes from $11.65$ to $11.98$. Fitting $\fc,\rho,c_0,d_2$ in Eq.~\eqref{eq:source-higher} with the logarithmic coefficients as printed gives $\fc=11.099\,702(49)$ and $\rho=11.258(68)$ with $\chi^2=0.27$ for two degrees of freedom. The inferred slope thus depends on how we treat the higher logarithms.

At zero source we also use a nine-point Laplacian at $s=0.0682,0.0600,0.0526$. We replace $K=4-2\cos k_1-2\cos k_2$ by $2K-2+2\cos k_1\cos k_2$ in lattice units, including in the matching. The spin-four coefficient at order $k^4$ quadruples, so its second-order contribution to the coefficient of $t^2$ changes from $H$ to $16H$. We fit separate slopes and a common intercept.

For each Laplacian we extend Eqs.~\eqref{eq:source-free-baselines} and~\eqref{eq:source-higher} with $t^3(d_2L_s^2+d_1L_s+d_0)$. We constrain $(d_2,d_1,d_0)$ with widths $(1000,3000,3000)$ about $(602.8,-4729.3,0)$ for the standard Laplacian and about zero for the nine-point Laplacian. The latter has higher logarithms $t^3(296.699L_s^4-722.320L_s^3)$. For the standard Laplacian we add $R_{6666}W^4+A\,tW^3+B\,t^2W^2$.

We keep the chain constraint on $R_8$ and leave $r$ free. A quartic fit through the origin to the eight shifts in Table~\ref{tab:source-splitting} gives $R_{66}=-3.376(9)$, $R_{666}=-2.08(33)$ and $R_{6666}=-1.6\pm3.9$. We constrain these three coefficients together, estimating their covariance from the spread among extrapolations, fit residuals and bond-dimension dependence.

For these 24 measurements we leave $\fc$ and $H$ free. With $A=B=0$ we find $\chi^2/{\rm dof}=182.06/17$ including the constraints. Varying $A$ or $B$ alone gives $21.59/16$ or $18.81/16$, respectively. Varying both gives $16.72/15$ and $S_{14.16}=-0.042(21)$, with a correlation of $-0.96$ between $A$ and $B$.

Since $tW^3$ and $t^2W^2$ are proportional at fixed $W/t$, we added four transfer-matrix measurements on the standard lattice, one at $W/t=10.62$ and $s=0.06825$, and three at $W\simeq0.065954$ and $s=0.06000,0.05263,0.04750$.

With $\fc$ and $H$ still free, the correction $A\,tW^3$ alone fails to describe the 28 measurements ($\chi^2/{\rm dof}=214.54/20$). Using $B\,t^2W^2$ instead gives $40.43/20$. Omitting the new point at $s=0.06825$ changes these values to $213.98/19$ and $25.44/19$, respectively. Fitting both coefficients to all 28 measurements gives $24.76/19$, with $A=-457(115)$, $B=-20\,138(1462)$ and correlation $-0.53$. We find $\fc=11.099\,691(20)$, $\rho=11.288(18)$ and $S_{14.16}=-0.041(19)$. The fitted response $r=-0.80009(54)$ is more negative than the chain estimate $-0.7954(15)$. Omitting the three measurements with the nine-point Laplacian gives $S_{14.16}=-0.061(43)$.

Other choices of higher-order terms also fit the 28 measurements. Replacing $tW^3$ by $t^2W^3$ gives $\chi^2/{\rm dof}=18.04/19$, while replacing $t^2W^2$ by $tW^3L_s$ gives $28.85/19$. Adding $tW^4$ and $t^2W^3$ to the fit with both $A$ and $B$ gives $15.81/17$, $\fc=11.099\,674(21)$, $\rho=11.295(18)$ and $S_{14.16}=-0.005(23)$. The uncertainties are conditional on the fit form and constraints.

For the 120 fits in Sec.~\ref{sec:source-cancellation} we used all 28 measurements and varied the higher-order terms in 15 ways. Four forms include $t^2W^2L_s^5$ with its calculated coefficient $96.85$. We left $\fc$ free, fixed it at $11.099704$ or constrained it to that value with a width of $0.000015$ or $0.000010$. We either left $H$ free or added $(H/10)^2$ to $\chi^2$. Of the 30 fits with $\fc$ free, 21 pass the cut and give $-0.80037\leq r\leq-0.79800$. The ancillary files specify all 15 forms and give the individual measurements.
\FloatBarrier

\section{From the continuum RG flow to the critical mass}\label{app:resum}
\subsection{The crossover integral and the mass convention}
We use the massive zero-momentum scheme in the symmetric phase. With the coefficient of $p^2$ in the renormalized inverse propagator set to one, its value at $p=0$ defines $m^2$. The zero-momentum four-point vertex with all indices equal defines $m g_R$. We write $g=\kappa_{\rm RG} g_R$ and use the conventions~\cite{PRV,Ribeca}
\begin{equation}
 \kappa_{\rm RG}=\frac{N+8}{48\pi},\qquad
 \beta(g)=m\frac{dg}{dm}\bigg|_u=-g+g^2+\cdots,\qquad
 T(g)=2-\eta(g)+\eta_{\phi^2}(g).
\end{equation}
Here $\eta$ and $\eta_{\phi^2}$ are the anomalous dimensions of the field and the quadratic operator, respectively, in the convention of Ref.~\cite{Ribeca}. The first positive zero $g_*$ of $\beta$ satisfies $\omega=\beta'(g_*)>0$ and $T(g_*)=1/\nu$. Define
\begin{equation}
 H(g)=\exp\!\int_0^g\!dy\left[\frac{T(y)}{\beta(y)}+\frac2y\right],
 \qquad A=\frac{12}{N+8},\qquad B=\frac{8(N+2)}{(N+8)^2}.
\end{equation}
The constant $D_3$ in the weak-coupling expansion of the crossover susceptibility is given by Eq.~(2.13) of Ref.~\cite{PRV},
\begin{equation}
 -\frac{D_3}{\kappa_{\rm RG}^2}=
 \frac1{g_*^2}-\frac A{g_*}+B\ln g_*+
 \int_0^{g_*}\!\frac{dg}{g^2}
 \left[\frac{(2-\eta)H}{\beta}+\frac2g-A-Bg\right].
 \label{eq:resum-integral}
\end{equation}
The three subtractions follow from $g(2-\eta)H/\beta=-2+Ag+Bg^2+O(g^3)$. At the other endpoint $H$ vanishes as $(g_*-g)^p$ with $p=T(g_*)/\omega>0$, so the remaining singularity is integrable.

Comparing the terms of order $\tilde t^{-2}$ in Eq.~(2.12) of Ref.~\cite{PRV} and Eq.~(20) of Ref.~\cite{PV}, where $\tilde t=(r-r_{\rm c})/u^2$, gives the constant $E$ of Ref.~\cite{PV}. Equations~(21) and (25)--(27) of Ref.~\cite{PV} then give
\begin{align}
 E&=D_3+\frac{27N^2+52N-472}{20736\pi^2}
       -\frac{N+2}{288\pi^2}\ln\frac{48\pi}{N+8},\nonumber\\
 \widehat C&=-E+\frac{(N+2)^2}{1152\pi^2},\qquad
 \left.\frac{r_{\rm c}}{u^2}\right|_{\bar\mu=u/3}
 =\widehat C+\frac{N+2}{576\pi^2}(1-4\ln 3).
 \label{eq:resum-conversion}
\end{align}
Thus a shift in $D_3$ gives an equal and opposite shift in $r_{\rm c}/u^2$. For $N=1$ we take the reciprocal of $36r_{\rm c}/u^2$ only after this conversion.

To avoid cancellation near $g=0$, we integrate the derivative $(H/g^2)'=TH/(g^2\beta)$ analytically. Write $H=1+h_1g+h_2g^2+\cdots$ and $G=-(T+\eta-2)H/\beta$. With $G_0=G(0)=-(N+2)/(N+8)$ we obtain
\begin{equation}
 -\frac{D_3}{\kappa_{\rm RG}^2}=-\frac{G_0}{g_*}+B\ln g_*-h_2+
 \int_0^{g_*}\!\frac{G(g)-G_0-Bg}{g^2}\,dg .
 \label{eq:resum-regular}
\end{equation}
We subtract the fixed-point pole in the integrand of $\ln H$ and restore $p\ln(1-g/g_*)$ after integration. We use 40 Gauss--Legendre nodes and set $g/g_*=1-(1-y)^2$ in the outer integral. Direct integration of Eq.~\eqref{eq:resum-integral} with 46-digit arithmetic and a separate quadrature changes $r_{\rm c}/u^2$ by less than $2\times10^{-12}$ for both ten-loop prescriptions in Fig.~\ref{fig:resum}.

\subsection{Resummation at successive orders}
For a series $P(g)=\sum_{k=0}^K p_k g^k$ we use the conformal Borel--Leroy approximation~\cite{Ribeca}
\begin{equation}
 \begin{aligned}
 P_K(g)&=\int_0^\infty dt\,e^{-t}t^b
 \frac{\sum_{j=0}^K d_j w(gt)^j}{[1-w(gt)]^\alpha},\qquad
 w(v)=\frac{\sqrt{1+a_{\rm B}v}-1}{\sqrt{1+a_{\rm B}v}+1},\\
 \sum_{j=0}^K d_j w^j&=\left[(1-w)^\alpha
 \sum_{k=0}^K\frac{p_k}{\Gamma(k+b+1)}
 \left(\frac{4w}{a_{\rm B}(1-w)^2}\right)^k\right]_{\leq K},\qquad
 a_{\rm B}=\frac{48\pi}{(N+8)S_0}.
 \end{aligned}
 \label{eq:resum-map}
\end{equation}
The bracket retains powers through $w^K$, and $\Gamma$ is the gamma function. The Borel--Leroy parameter $b$ and the exponent $\alpha$ specify the resummation. The instanton action $S_0$ fixes the branch point $v=-1/a_{\rm B}$ of the conformal map. We use the ReBar coefficients and their covariance~\cite{Ribeca}. {The input file flags the coefficients from five loops onwards as provisional, starting at order $g^6$ in $\beta$ and $g^5$ in the anomalous dimensions.} For the circles in Fig.~\ref{fig:resum} we take $S_0=113.3835$, $b=3+N/2$, $\alpha=2$ and 64 generalized Gauss--Laguerre nodes. We transform $\beta$, $\eta$ and $T-2$ with the same parameters, so the $\eta$ contributions to $T+\eta$ cancel exactly. At ten loops we find $10^6D_3=2390.350$ and $2203.627$ for $N=1$ and $N=2$, respectively. For the fixed parameters the ten-loop values of $(g_*,\eta,\nu,\omega)$ are $(1.4105,0.0321,0.6300,0.7998)$ and $(1.4034,0.0340,0.6699,0.7882)$ for $N=1$ and $N=2$. The archive tabulates these quantities at each order in \texttt{reference/resummation/first/orders.csv}. The drift of $\eta$ and $\omega$ is a caution against inferring accuracy from the stability of the critical mass alone.

For the diamonds we include the constant in $T$, use $S_0=113.383507815$ and 80 nodes, and vary $b$ from 0 to 12 and $\alpha$ from $-2$ to 10 in steps of $1/2$. We require a simple positive fixed point, $\beta<0$ and $T>0$ along the flow. At each grid point we add the range of $D_3$ over orders $\ell-2,\ell-1,\ell$ to half its range over the $5\times5$ neighborhood at order $\ell$. We minimize this sum over points with complete neighborhoods. At ten loops the minima occur at $(b,\alpha)=(6,8.5)$ and $(10.5,8)$, giving $f_{\rm c}=18.45470$ and $r_{\rm c}/u^2=0.001\,903\,951$, respectively. The extra digits here serve to compare prescriptions.

\subsection{Sensitivity to uncalculated orders}\label{app:resum-sensitivity}
We propagate the covariance of the RG coefficients through both the root and the integral at fixed parameters, checking the linear propagation against 512 Gaussian draws. To probe truncation effects we take the union of the following variations. We chose this set after examining the order dependence.

\textit{Choice of series and parameters.} We vary $b$ by $0,\pm2$ about $3+N/2$ and take $\alpha=0,2,4$ independently for the three series, giving $9^3$ combinations. We also resum $\nu(g)=1/T(g)$ before taking its reciprocal, vary the treatment of the constant terms, and reexpand in $g/(1+\rho g)$ for $\rho=-0.1,0,\ldots,0.5$ before returning to $g$ in the integral.

\textit{Remaining drift.} For each sequence in Fig.~\ref{fig:resum} we continue the increments of $D_3$ geometrically using the ratio of the last two increments. Alternatively we take increments proportional to $\ell^{-q}$ with $q=2,2.5,3.5,4.5$, normalized to the last increment or to the sum of the last two. The known orders do not determine the asymptotic rate of approach. For the one-component model all 18 continuations lower $\lambda^2/r_{\rm c}$, giving $18.4519$--$18.4544$. {These values lie $0.005$--$0.008$ below our lattice estimate of $18.4596$.}

\textit{Endpoint and interior of the flow.} Starting from the parameters selected at ten loops, we shift $g_*$ by $0,\pm0.002$ for $N=1$ or $0,\pm0.0005$ for $N=2$. We vary $(\eta,\nu,\omega)$ over the central values and eight corners of the ranges quoted for the conformal bootstrap in Table~XVI of Ref.~\cite{Ribeca}. The external exponents enter only the sensitivity tests. For $z=g/g_*$ with the shifted root, we add multiples of $z^{11}$ to $\eta$ and $T$, and a linear polynomial in $g$ times $z^{12}$ to $\beta$, fixing the root and its slope. We repeat with $z^j$ replaced by $z^j[1+jz(1-z)]$ or by the integral in Eq.~\eqref{eq:resum-map} with numerator $w^j$, normalized at $g_*$. We also vary the contributions of $\eta$, $T+\eta$ and $\beta$ separately at the original root.

These endpoint tests leave considerable freedom at intermediate coupling. We therefore add to $T$ a term
\begin{equation}
 \delta T=\pm U\,\frac{z^j(1-z)^k}{z_0^j(1-z_0)^k},
 \qquad z_0=\frac{j}{j+k},\qquad j=11,14,\quad k=2,4,6,8 .
\end{equation}
It preserves all known coefficients and the fixed-point exponents. For $U$ we use the largest change in $T+\eta$ along the original flow from eight or nine loops to ten, keeping the ten-loop parameters fixed. This gives $1.06\times10^{-4}$ and $5.66\times10^{-5}$ for $N=1$ and $N=2$. Allowing the peak to occur away from the point of largest observed change tests the sensitivity to its location. Including the unmodified interior gives $3\times3\times9\times17=1377$ joint variations per model.

Over all tests the ranges are $18.45042$--$18.45792$ for $f_{\rm c}$ and $0.001\,903\,659$--$0.001\,904\,124$ for $r_{\rm c}/u^2$. The joint variations give the lower endpoint in each case. Reexpanding the coupling sets the upper endpoint for $N=1$ and varying the three transforms independently sets it for $N=2$. Larger interior corrections or a slower drift could widen these ranges. In particular, the known coefficients and the assumed large-order behavior do not uniquely fix the RG functions at intermediate coupling.

\FloatBarrier

\end{document}